\documentclass[letterpaper]{article} 
\usepackage[]{aaai2027}  
\usepackage[hyphens]{url}  
\usepackage{graphicx} 
\usepackage{natbib}  
\usepackage{caption} 
\usepackage{algorithm}
\usepackage{algorithmic}

\usepackage{newfloat}
\usepackage{listings}
\DeclareCaptionStyle{ruled}{labelfont=normalfont,labelsep=colon,strut=off} 
\floatstyle{ruled}
\newfloat{listing}{tb}{lst}{}
\floatname{listing}{Listing}

\usepackage{booktabs}

\usepackage{enumitem}
\usepackage{makecell}
\usepackage[T1]{fontenc}
\usepackage{amsfonts,amsmath,amssymb,amsthm}
\usepackage{cleveref}
\usepackage{thm-restate}
\usepackage{microtype}
\usepackage{appendix}

\theoremstyle{definition}
\newtheorem{definition}{Definition}
\newtheorem{example}{Example}
\theoremstyle{plain}

\newtheorem{lemma}{Lemma}
\newtheorem{proposition}{Proposition}
\newtheorem{corollary}{Corollary}

\newtheoremstyle{bfnote}
{}{}%
{}{}%
{\bfseries}{.}%
{ }%
{\thmname{#1}\thmnumber{ #2}\thmnote{ (#3)}}
\theoremstyle{bfnote}
\newtheorem{remark}{Remark}

\usepackage{newfloat}
\usepackage{listings}
\DeclareCaptionStyle{ruled}{labelfont=normalfont,labelsep=colon,strut=off} 
\floatstyle{ruled}
\newfloat{listing}{tb}{lst}{}
\floatname{listing}{Listing}
\newcommand{\prefix}{\texttt{Pref}}
\newcommand{\suffix}{\texttt{Suff}}
\renewcommand{\top}{\texttt{T}}
\renewcommand{\bot}{\texttt{B}}

\title{Characterizations of Sequential Scoring Rules in Rank Aggregation}
\author{Patrick Lederer}
\affiliations{ILLC, University of Amsterdam\\p.lederer@uva.nl}

\begin{document}

\nocopyright
\maketitle

\begin{abstract}
In rank aggregation, the goal is to combine multiple input rankings into a single output ranking. In computational social choice, this problem is typically modeled via social preference functions (SPFs), which map profiles of strict and complete input rankings to non-empty sets of output rankings. In this paper, we provide axiomatic characterizations of four sequential SPFs, namely Instant Runoff, Sequential Plurality, and their Veto-based analogues. Our characterizations combine relaxations of the axioms that feature in Young's (1988) influential characterization of the Kemeny rule with novel proportionality and stability properties. These ``Kemeny-style'' characterizations of sequential scoring rules show that they are serious alternatives to the Kemeny rule in rank aggregation, as they share a common normative basis while addressing known stability and proportionality failures of the Kemeny rule.
\end{abstract}

\section{Introduction}

In \emph{rank aggregation}, the task is to combine multiple input rankings into a single output ranking. For example, this problem arises when a hiring committee aggregates the preferences of the committee members over the applicants into a single ranking \citep{KuRu20a}, when computing an overall ranking of AI models with respect to their performance on multiple tasks \citep{LLB+25a,LLK+25a}, or when ranking athletes based on the results of multiple races \citep{KIN23a}. The problem of rank aggregation also lies at the heart of \emph{social choice theory}, as Arrow's (\citeyear{Arro51a}) impossibility theorem was originally stated for this setting. In this field, rank aggregation is formalized via \emph{social preference functions (SPFs)}, which map profiles of strict and complete input rankings over some candidates to non-empty sets of winning rankings.

In social choice theory and many applications of rank aggregation, the predominant SPF is the Kemeny rule, which chooses the ranking that minimizes the total swap distance to the input rankings \citep{Keme59a}.
The status of this SPF is typically justified by its appealing axiomatic properties and characterizations \citep[e.g.,][]{YoLe78a,Youn88a,Youn95a,Lede23a}. 
However, the Kemeny rule has also several drawbacks. For example, it is well-known that computing a Kemeny ranking is NP-hard \citep{BTT89b,HSV05a}. Moreover, \citet{LPW24a} have recently observed that the Kemeny rule is not suitable if a proportional output ranking is desired, and an example by \citet{EbLe26d} shows that a small change in the input profile can almost reverse its output ranking. 

Motivated by such drawbacks, \citet{BBP26a} have studied variants of positional scoring rules for rank aggregation. In particular, these authors found that sequential scoring rules, which either repeatedly top-rank the candidate with maximal total score or bottom-rank the candidate with minimal total score, satisfy similar axiomatic properties as the Kemeny rule. However, while these authors as well as \citet{FBC14a} provide characterization of such sequential scoring rules, these rely on a technical and unconvincing axiom called reinforcement at the bottom (resp. top). Thus, a clean characterization of such sequential scoring rules is missing. This is also acknowledged by \citet[p. 14]{BBP26a} who write that it is an interesting open question ``whether Sequential-Loser rules can be characterized based on a reinforcement-like property instead of reinforcement at the bottom''. 

\paragraph{Contribution.} In this paper, we derive ``Kemeny-style'' characterizations of four sequential scoring rules, namely Instant Runoff, Sequential Plurality, Veto Runoff, and Sequential Veto. Roughly, \emph{Instant Runoff}  (resp. \emph{Sequential Plurality}) repeatedly puts the candidate that is top-ranked by the fewest (resp. most) voters at the lowest (resp. highest) available position of the output ranking, deletes this candidate from the profile, and updates the scores of the remaining candidates. \emph{Veto Runoff} and \emph{Sequential Veto} work analogously but focus on the bottom-ranked candidates of the input rankings. All four of these SPFs belong to the classes of \emph{sequential-loser and sequential-winner scoring rules} by \citet{BBP26a}, which respectively generalize Instant Runoff and Sequential Plurality by allowing for arbitrary positional score functions instead of the Plurality score. 

For our characterizations, we observe that all our SPFs satisfy three basic properties called anonymity, neutrality, and continuity. Henceforth, we will refer to the conjunction of these axioms by standardness. Moreover, a result by \citet{BBP26a} shows that Sequential Plurality and Sequential Veto satisfy \emph{independence at the top (top IIA)}, whereas Instant Runoff and Veto Runoff satisfy \emph{independence at the bottom (bottom IIA)}. Roughly, these axioms require that, if we delete the top-ranked (resp. bottom-ranked) candidate of a winning ranking from the profile, the truncated winning ranking remains chosen for the reduced profile. For example, bottom IIA is desirable for evaluating AI models with respect to different benchmarks, because it ensures that introducing bad models does not affect the order of the top-ranked ones. Lastly, we prove in \Cref{prop:ssr} that all sequential-winner and sequential-loser scoring rules satisfy a population consistency axiom called quasi-reinforcement but fail the more common notion of reinforcement \citep[e.g.,][]{Smit73a,Youn75a}. Intuitively, \emph{reinforcement} requires that, if an SPF chooses some common rankings for two disjoint profiles, it should select precisely these common rankings for the joint profile. \emph{Quasi-reinforcement}, by contrast, has the same consequence but only applies if the rankings chosen for one profile are a subset of those chosen for the other profile. 

Based on these axioms, we establish the following results (see also \Cref{tab:summary} for a concise overview of our contribution).
\begin{enumerate}[label=(\arabic*)]
    \item {Instant Runoff} is the only SPF that satisfies standardness, quasi-reinforcement, bottom IIA, and minority protection (\Cref{thm:IR}). The last axiom is a mild proportionality condition which requires that, if more than $\frac{1}{m}$ of the voters top-rank a candidate, this candidate should not be bottom-ranked in an output ranking. Here, $m$ is the number of candidates in the considered profile.
    \item {Sequential Plurality} is the only SPF that satisfies standardness, quasi-reinforcement, top IIA, faithfulness, and prefix-stability (\Cref{thm:seqPL}). Here, faithfulness refers to a basic condition, requiring that, if there is a single voter, her input ranking is chosen as the output ranking. Prefix-stability, on the other hand, demands that the prefixes of the chosen rankings are resilient to small changes: if a voter swaps two candidates that she ranks below all the candidates in the considered prefix, we still need to choose a ranking with the same prefix. 
    \item Our characterizations of {Sequential Veto} and Veto Runoff are dual to our results on Instant Runoff and Sequential Plurality, because these SPFs are, in a formal sense, reverse to each other. Using this duality, we derive that Sequential Veto is the only SPF that satisfies standardness, quasi-reinforcement, top IIA, and that candidates that are bottom-ranked by more than $\frac{1}{m}$ of the voters are never top-ranked in an output ranking. Further, Veto Runoff is the only SPF that satisfies standardness, quasi-reinforcement, bottom IIA, faithfulness, and suffix-stability (\Cref{corr:veto}).
\end{enumerate}

Our results can be directly compared to a variant of Young's (\citeyear{Youn88a}) characterization of the Kemeny rule by \citet{Lede23a}, who has shown that the Kemeny rule is the only SPF satisfying standardness, faithfulness, reinforcement, and top and bottom IIA. In comparison, our results slightly weaken reinforcement and only retain one direction of IIA and instead add proportionality and stability axioms. Thus, this paper demonstrates that sequential scoring rules share a common normative basis with the Kemeny rule while addressing its drawbacks regarding proportionality and stability notions.

\begin{table}[t]
\centering
\renewcommand{\arraystretch}{1.1} 
\setlength{\tabcolsep}{5pt}       
\begin{tabular}{cccc}
\toprule
\textbf{Rule} 
& \textbf{Reinf.}
& \textbf{IIA} 
& \textbf{Extra conditions} \\
\midrule
\makecell{Kemeny\\\citep{Lede23a}}
& Full 
& \makecell{Top and\\bottom} 
& Faithfulness \\
\midrule
\makecell{Instant Runoff\\(\Cref{thm:IR})}
& Quasi
& Bottom
& \makecell{Minority\\protection} \\
\midrule
\makecell{Veto Runoff\\(\Cref{corr:veto})}
& Quasi
& Bottom
& \makecell{Faithfulness\\ Suffix-stability}\\
\midrule
\makecell{Seq. Plurality\\(\Cref{thm:seqPL})}
& Quasi
& Top
& \makecell{Faithfulness\\ Prefix-stability}\\
\midrule
\makecell{Seq. Veto\\(\Cref{corr:veto})}
& Quasi
& Top
& Minority rejection \\
\bottomrule
\end{tabular}
\caption{Summary of our results. Each SPF is characterized by the given axioms and standardness. In the ``Reinf.'' column, ``Full'' refers to the classical reinforcement notion, while ``Quasi'' refers to quasi-reinforcement. In the ``IIA'' column, ``Top'' and ``Bottom'' indicate top and bottom IIA, respectively.
}
\label{tab:summary}
\end{table}

\paragraph{Related work.} For an overview of rank aggregation in computational social choice, we refer to the books by \citet{ASS11a} and \citet{BCE+14a}. In the social choice literature, our paper is related to the characterizations of positional scoring rules by \citet{Smit73a} and \citet{Youn75a} as well as characterizations of the Kemeny rule \citep{YoLe78a,Youn88a,Youn95a,Lede23a}, which are also driven by reinforcement and IIA axioms. Furthermore, analogous to our work, these classic papers inspired numerous characterizations in modern voting settings \citep[e.g.,][]{LaSk18b,SFS19a,DoLe22a,DoLe23a,LPW24a}.

The closest papers to ours are due to \citet{FBC14a} and \citet{BBP26a}. These authors also characterize sequential scoring rules, but their results rely on axioms called reinforcement at the top and bottom, respectively. For example, reinforcement at the bottom requires that, when some common candidates are bottom-ranked by the output rankings for two disjoint profiles, precisely these candidates are bottom-ranked by the output rankings for the joint profile. However, we see little normative appeal in these conditions, since they focus on particular parts of the rankings instead of the ranking as a whole. Yet, some of the existing characterizations of sequential scoring rules use solely these axioms to distinguish them from the Kemeny rule, thus giving a weak argument for sequential scoring rules. In a similar vein, \citet{BBP26a} pose characterizations of their rules based on a global reinforcement property as an open problem.

Finally, our work relates to two topics that have recently gained attention. Firstly, motivated by novel applications, there is a growing body of works that study rank aggregation through the lens of computational social choice \citep[e.g.,][]{LPW24a,ALP+25b}. Secondly, our paper contributes to the body of works that reason in favor of Instant Runoff \citep[e.g.,][]{TUK23a,TUK24a,DePe24a,Dura25a}.

\section{Preliminaries}\label{sec:preliminaries}

In this paper, we will define SPFs for variable electorates and agendas. Hence, let $\mathbb{N}=\{1,2,\dots\}$ denote the infinite set of all possible voters and let $C=\{x_1,\dots,x_m\}$ denote the finite set of $m\geq 3$ possible candidates. An \emph{electorate} is a finite and non-empty subset of $\mathbb{N}$ and an \emph{agenda} is a finite and non-empty subset of $C$. Less formally, an electorate is the set of voters who actually vote and the agenda is the set of candidates that are available. Let $\mathcal{F}(X)=\{Y\subseteq X\colon Y\text{ is finite and non-empty}\}$ denote the set of all finite and non-empty subsets of a given set $X$. Then, the set of all electorates is $\mathcal{F}(\mathbb{N})$ and the set of all agendas is $\mathcal{F}(C)$. 

Given an electorate $N\in\mathcal{F}(\mathbb{N})$ and agenda $X\in\mathcal{F}(C)$, we assume that every voter $i\in N$ reports a \emph{ranking} $\succ_i$ over the candidates in $X$. Formally, a ranking is a strict linear order over the given agenda. We define the set of all rankings over an agenda $X\in\mathcal{F}(C)$ by $\mathcal{R}(X)$. We write rankings as sequences of candidates; for example, ${\succ}=x_1x_2x_3$ is the ranking where $x_1$ is preferred to $x_2$ and $x_2$ to $x_3$. For all agendas $X,Y\in\mathcal{F}(C)$ with $Y\subseteq X$ and rankings ${{\succ}\in\mathcal{R}(X)}$, we denote by ${\succ}|_Y={\succ}\cap Y^2$ the restriction of $\succ$ to~$Y$.

A \emph{(ranking) profile} $R=(\succ_i)_{i\in N}$ for an electorate $N\in\mathcal{F}(\mathbb{N})$ and agenda $X\in\mathcal{F}(C)$ assigns every voter $i\in N$ to a ranking ${\succ_i}\in \mathcal{R}(X)$. Consequently, the set of all ranking profiles for an electorate $N$ and agenda $X$ is $\mathcal{R}(X)^N$ and the set of all ranking profiles is $\mathcal{R}^*=\bigcup_{N\in\mathcal{F}(\mathbb{N})}\bigcup_{X\in\mathcal{F}(C)} \mathcal{R}(X)^N$. Given a profile $R\in\mathcal{R}^*$, we let $N_R$ denote the set of voters that report a ranking in $R$ and $C_R$ the set of candidates that the voters rank. Further, $R|_X=({\succ_i}|_X)_{i\in N_R}$ is the restriction of $R$ to the candidates in $X\subseteq C_R$. Finally, given two profiles $R,R'$ with $N_R\cap N_{R'}=\emptyset$ and $C_R=C_{R'}$, we define by $R''=R+R'$ the profile on $N_{R''}=N_R\cup N_{R'}$ such that ${\succ''_i}={\succ_i}$ for all $i\in N_R$ and ${\succ''_i}={\succ_i}'$ for all $i\in N_{R'}$.

For deciding which ranking(s) to choose for a given profile, we use \emph{social preference functions (SPFs)}. These functions map every profile $R\in\mathcal{R}^*$ to a non-empty set of rankings $W\subseteq \mathcal{R}(C_R)$. We emphasize that SPFs may choose multiple tied winning rankings, which is necessary to, e.g., allow for fair outcomes in symmetric profiles. Further, to improve readability, we use the convention that $\succ$ refers to input rankings and $\rhd$ to output rankings. 

\subsection{Sequential Scoring Rules}

In this paper, we will focus on four SPFs called {Instant Runoff}, {Sequential Plurality}, {Sequential Veto}, and {Veto Runoff}. To define these SPFs, we will introduce the classes of \emph{sequential-winner scoring rules} and \emph{sequential-loser scoring rules} due to \citet{BBP26a}. Intuitively, these rules compute the winning ranking sequentially, either top-down or bottom-up, by repeatedly selecting the candidate that maximizes or minimizes a score function. 

To formalize this, we define the rank of a candidate $x\in X$ with respect to a ranking ${\succ}\in\mathcal{R}(X)$ by $r({\succ},x)=1+|\{y\in X\setminus \{x\}\colon y\succ x\}|$. Further, we let $t({\succ})$ and $b({\succ})$ respectively denote the top-ranked and bottom-ranked candidates in a ranking $\succ$. For example, if ${\succ}=x_1x_2x_3x_4$, then $t({\succ})=x_1$, $b({\succ})=x_4$, and $r(\succ,x_2)=2$. 
Next, we call a function $s:\{1,\dots, |C|\}\times \{1,\dots, |C|\}\rightarrow \mathbb{R}$ a \emph{score function} if $s(1,k)\geq s(2,k)\geq \dots \geq s(k,k)$ and $s(1,k)>s(k,k)$ for all $k\in \{2,\dots, |C|\}$. Intuitively, $s(i,k)$ is the score a voter assigns to her $i$-th ranked candidate if there are $k$ candidates in the agenda. The total score of a candidate $x$ in a profile $R$ is given by $s(R,x)=\sum_{i\in N_R} s(r(\succ_i,x), |C_R|)$. Lastly, we define the sets of candidates that respectively maximize and minimize the total score in a profile $R$ by $g_s^+(R)=\arg\max_{x\in C_R} s(R,x)$ and $g_s^-(R)=\arg\min_{x\in C_R} s(R,x)$.

Now, both sequential-winner and sequential-loser scoring rules are defined by a score function and repeatedly top-rank (resp. bottom-rank) the candidate with maximal (resp. minimal) total score and delete this candidate from the profile.

\begin{definition}
An SPF $f$ is a \emph{sequential-winner scoring rule} if there is a score function~$s$ such that, for all profiles $R\in\mathcal{R}^*$, it holds that $\rhd\in f(R)$ if and only if $t(\rhd)\in g_s^+(R)$ and ${\rhd}|_{C_R\setminus\{t(\rhd)\}}\in f(R|_{C_R\setminus\{t(\rhd)\}})$ when $|C_R|>1$.
\end{definition}

\begin{definition}
An SPF $f$ is a \emph{sequential-loser scoring rule} if there is a score function~$s$ such that, for all profiles $R\in\mathcal{R}^*$, it holds that $\rhd\in f(R)$ if and only if $b(\rhd)\in g_s^-(R)$ and ${\rhd}|_{C_R\setminus\{b(\rhd)\}}\in f(R|_{C_R\setminus\{b(\rhd)\}})$ when $|C_R|>1$.
\end{definition}
    
Finally, \emph{Instant Runoff} and \emph{Sequential Plurality} are the sequential-loser and sequential-winner scoring rules defined by the Plurality score function $s_\mathtt{PL}$, given by $s_\mathtt{PL}(1,k)=1$ and $s_\mathtt{PL}(i,k)=0$ for all $k\in \{1,\dots, |C|\}$, $i\in \{2,\dots, k\}$. On the other hand, \emph{Veto Runoff} (which is also known as Coombs rule \citep{Coom64a}) and \emph{Sequential Veto} are the sequential-loser and sequential-winner scoring rules defined by the {Veto score function} $s_\mathtt{V}$, given by $s_\mathtt{V}(i,k)=1$ and $s_\mathtt{V}(k,k)=0$ for all $k\in \{1,\dots, |C|\}$, $i\in \{1,\dots, k-1\}$.

\begin{example}
    To illustrate our SPFs, consider the following profile with $3$ candidates and $12$ voters. 
    \begin{center}
    \begin{tabular}{ccc}
         $5$: $x_1x_3x_2$ & $4$: $x_2x_3x_1$ & $3$: $x_3x_2x_1$
    \end{tabular}
    \end{center}
    For this profile, Sequential Plurality selects the ranking $x_1x_3x_2$ because $x_1$ is top-ranked by the most voters and, after deleting this candidate, $x_3$ is top-ranked by more voters than $x_2$. By contrast, Instant Runoff selects the ranking $x_2x_1x_3$ because $x_3$ is top-ranked by the fewest voters and, after deleting $x_3$, $x_2$ is top-ranked by $7$ voters but $x_1$ only by $5$ voters. It can be further verified that Sequential Veto and Veto Runoff both select $x_3x_2x_1$ for this profile.
\end{example}

\subsection{Axioms}

We will next introduce the axioms that form the basis of our characterizations. We note that all of the conditions below are well-known in the literature \citep[e.g.,][]{Smit73a,Youn75a,Lede23a,BBP26a}.

\paragraph{Standardness.} First, we will introduce three basic axioms called anonymity, neutrality, and continuity. Since these properties are satisfied by all commonly studied SPFs, we refer to their conjunction as standardness. In more detail, we say an SPF is \emph{standard} if it satisfies the following three conditions:
\begin{itemize}[leftmargin=*]
    \item An SPF $f$ is \emph{anonymous} if $f(R)=f(\pi(R))$ for all profiles $R\in\mathcal{R}^*$ and permutations $\pi:{\mathbb{N}\rightarrow\mathbb{N}}$. Here, $R'=\pi(R)$ is the profile given by ${\succ'_{\pi(i)}}={\succ_i}$ for all $i\in N_R$. Intuitively, this axiom states that all voters should be treated equally.
    \item An SPF $f$ is \emph{neutral} if $f(\tau(R))=\{\tau(\rhd)\colon \rhd\in f(R)\}$ for all profiles $R\in\mathcal{R}^*$ and permutations $\tau:C_R\rightarrow C_R$. Here,  ${\succ'}=\tau({\succ})$ is the ranking given by $\tau(x)\succ'\tau(y)$ if and only if $x\succ y$ for all $x,y\in C_R$, and $\tau(R)$ is the profile defined by $\tau(R)=(\tau(\succ_i))_{i\in N_R}$. Less formally, this condition demands that all candidates are treated equally.
    \item An SPF $f$ is \emph{continuous} if for all profiles $R,R'\in\mathcal{R}^*$ with $C_R=C_{R'}$, there is $\lambda\in\mathbb{N}$ such that $f(\lambda R+R')\subseteq f(R)$. Here, $\lambda R$ is a profile that consists of $\lambda$ copies of $R$ and is voter-disjoint from $R'$. Intuitively, this axiom means that we can always marginalize the influence of a group of voters by cloning another electorate sufficiently often.
\end{itemize}

\paragraph{Reinforcement and Quasi-reinforcement.} Reinforcement is a well-known population consistency condition that features in many prominent results in social choice theory \citep[e.g.,][]{Smit73a,Youn75a,Fish78d,LaSk18b,DoLe23a}. 
This axiom requires that when combining two profiles with common winning rankings, precisely these common winning rankings are chosen for the joint profile. More formally, an SPF $f$ is \emph{reinforcing} if $f(R+R')=f(R)\cap f(R')$ for all profiles $R,R'\in\mathcal{R}^*$ such that $N_R\cap N_{R'}=\emptyset$, $C_R=C_{R'}$, and $f(R)\cap f(R')\neq\emptyset$. Intuitively, this condition states that, if some ranking is considered optimal for two disjoint profiles, then it should also be considered optimal in the joint profile.

As we will show in \Cref{prop:ssr}, all sequential-winner and sequential-loser scoring rules fail reinforcement. However, they satisfy a variant of this condition that we call quasi-reinforcement. This axiom weakens reinforcement by requiring that the set of winning rankings for one profile is contained in the set of winning rankings for the other profile. Hence, an SPF $f$ satisfies \emph{quasi-reinforcement} if $f(R+R')=f(R)$ for all profiles $R,R'\in\mathcal{R}^*$ such that $N_R\cap N_{R'}=\emptyset$, $C_R= C_{R'}$, and $f(R)\subseteq f(R')$. 
In practice, the difference between quasi-reinforcement and reinforcement seems minor, because these axioms coincide when $f$ chooses a single output ranking for $R$ or $R'$.

\paragraph{Top and Bottom IIA.} Top IIA and Bottom IIA (aka independence at the top and bottom) are variants of Arrow's independence of irrelevant alternatives \citep{Arro51a} and have been considered before by, e.g., \citet{FBC14a} and \citet{BBP26a}. These conditions require that, when deleting the top-ranked (resp. bottom-ranked) candidate of a winning ranking from the input profile, the truncated winning ranking should remain chosen. Formally, we say an SPF $f$ satisfies 
\begin{itemize}
    \item \emph{top IIA} if $\rhd\in f(R)$ implies that $\rhd|_{C_R\setminus \{t(\rhd)\}}\in f(R|_{C_R\setminus \{t(\rhd)\}})$ for all profiles $R\in\mathcal{R}^*$ with $|C_R|>1$.
    \item \emph{bottom IIA} if $\rhd\in f(R)$ implies that $\rhd|_{C_R\setminus \{b(\rhd)\}}\in f(R|_{C_R\setminus \{b(\rhd)\}})$ for all profiles $R\in\mathcal{R}^*$ with $|C_R|>1$. 
\end{itemize}

We note that the conjunction of top and bottom IIA is sometimes called \emph{local IIA} \citep{Youn88a,Lede23a}. Further, both conditions seem important in practice: bottom IIA ensures that introducing bad candidates does not affect the order of the top-ranked candidates, whereas top IIA is useful for dynamic settings (e.g., hiring committees) where the top-ranked candidate may not be available in the end.

\section{Results}

We are now ready to present our results. Specifically, in \Cref{subsec:ssr}, we first recall some known properties of sequential-winner and sequential-loser scoring rules and show that they satisfy quasi-reinforcement. After this, we prove our characterizations of Instant Runoff, Sequential Plurality, and the Veto-based rules in \Cref{subsec:IR,subsec:seqPL,subsec:Veto}, respectively. To enhance readability, we defer the full proofs of all results to the appendix and discuss proof sketches instead. 

\subsection{Properties of Sequential Scoring Rules}\label{subsec:ssr}

For proving our characterizations, we first recall some of the properties of sequential-winner and sequential-loser scoring rules. In particular, in Claim (1) of \Cref{prop:ssr}, we merely restate insights of \citet{BBP26a}. By contrast, in Claim (2), we show that all sequential-winner and sequential-loser scoring rules satisfy quasi-reinforcement but fail reinforcement.\footnote{In an unpublished manuscript, \citet{Merl96b} also observed that sequential-loser scoring rules are quasi-reinforcing.} This result clarifies an ambiguity by Boehmer et al. who incorrectly claim in their conference paper that their rules satisfy reinforcement, but later report in the journal version without explanation that the rules fail this axiom  \citep{BBP23a,BBP26a}. The full proof of the following result can be found in Appendix~\ref{app:ssr}.

\begin{restatable}{proposition}{ssr}\label{prop:ssr}
    The following claims are true.
    \begin{enumerate}[label=(\arabic*)]
        \item All sequential-winner scoring rules are standard and satisfy top IIA. Further, all sequential-loser scoring rules are standard and satisfy bottom IIA.
        \item All sequential-winner and sequential-loser scoring rules satisfy quasi-reinforcement but fail reinforcement.
    \end{enumerate}
\end{restatable}
\begin{proof}[Proof Sketch]
    Since Claim (1) was shown by \citet{BBP26a}, we focus on Claim (2). Further, we restrict attention to sequential-winner scoring rules as the arguments for sequential-loser scoring rules are symmetric. Hence, let $s$ denote a score function and let $f$ be the induced sequential-winner scoring rule. To show that $f$ fails reinforcement, we construct two profiles $R$ and $R'$ such that \emph{(i)} $f(R)$ and $f(R')$ intersect in a single ranking $\rhd^*$ and \emph{(ii)} there are rankings $\rhd\in f(R)$ and $\rhd'\in f(R')$ with $t(\rhd)=t(\rhd')$ and $t(\rhd)\neq t(\rhd^*)$. For these profiles, reinforcement requires that $f(R+R')=\{\rhd^*\}$. However, the candidate $t(\rhd)$ maximizes the total score $s(R+R',t(\rhd))=s(R,t(\rhd))+s(R',t(\rhd))$, so a ranking that top-ranks this candidate must be in $f(R+R')$. 

    Next, to show that $f$ satisfies quasi-reinforcement, let $R$ and $R'$ be profiles such that $N_R\cap N_{R'}=\emptyset$, $C_R=C_{R'}$, and $f(R)\subseteq f(R')$. First, let $\rhd=x_1\dots x_k$ be a ranking in $f(R)\subseteq f(R')$ and set $C_i=\{x_i,\dots,x_k\}$ for all $i\in \{1,\dots, k\}$. By definition, $x_i$ maximizes the scores $s(R|_{C_i},x_i)$ and $s(R'|_{C_i},x_i)$ for all $i\in \{1,\dots, k\}$. Hence, it also maximizes $s((R+R')|_{C_i},x_i)$ for all $i\in \{1,\dots, k\}$, which implies that $\rhd\in f(R+R')$. Next, let $\rhd'=y_1\dots y_k$ be a ranking that is not in $f(R)$. Further, let $\rhd=x_1\dots x_k$ denote the ranking in $f(R)$ that has the longest matching prefix to $\rhd'$, i.e., $\rhd$ maximizes the integer $j$ with $x_i=y_i$ for all $i\in \{1,\dots,j-1\}$. Defining $C_i$ as before, this means that $s(R|_{C_j}, x_j)>s(R|_{C_j}, y_j)$. Indeed, $x_j$ maximizes this score by definition and, if $y_j$ was also a maximizer, there would be a ranking in $f(R)$ with longer matching prefix. Because $f(R)\subseteq f(R')$, it holds also that $\rhd\in f(R')$ and thus $s(R'|_{C_j}, x_j)\geq s(R'|_{C_j}, y_j)$. Combining our insights shows that $\rhd'\not\in f(R+R')$ since $s((R+R')|_{C_j}, x_j)>s((R+R')|_{C_j}, y_j)$. This proves that $f(R+R')=f(R)$. 
\end{proof}
    
\begin{remark}
    One may think that the axioms in \Cref{prop:ssr} are close to characterizing sequential-winner and sequential-loser scoring rules. Unfortunately, this is not the case since there is a large class of SPFs that satisfy these conditions and even full reinforcement. To introduce these, we define the top-score $s_t(R,\rhd)$ of a ranking $\rhd=x_1\dots x_k$ in a profile $R$ by $s_t(R,\rhd)=\sum_{i=1}^k s(R|_{\{x_i,\dots, x_k\}},x_i)$, where $s$ is an arbitrary score function. Every rule that picks all rankings that maximize the top score for a given score function satisfy our axioms. Since the Kemeny score is the top score of the Borda score function, this class contains the Kemeny rule and many variants of it. We hence believe that it is of independent interest. Moreover, one can define an analogous bottom score and the rules that choose the rankings minimizing this score satisfy standardness, reinforcement, and bottom IIA.
\end{remark}

\subsection{Characterization of Instant Runoff}\label{subsec:IR}

We now turn to our first main result, the characterization of Instant Runoff. Additionally to the axioms discussed so far, we need one more condition for this result, which we call minority protection. The idea of this axiom is that a candidate that is top-ranked by more than a $\frac{1}{|C_R|}$ share of voters in a profile $R$ should not be bottom-ranked by the output ranking. 

\paragraph{Minority Protection} An SPF $f$ satisfies \emph{minority protection} if $b(\rhd)\neq x$ for all profiles $R\in\mathcal{R}^*$, candidates $x\in C_R$, and rankings $\rhd\in f(R)$ such that $|C_R|>1$ and $|\{i\in N_R\colon t({\succ_i})=x\}|>\frac{|N_R|}{|C_R|}$.\medskip

Minority protection is a weakening of a recently suggested axiom called rank-PSC \citep{ALP+25b}, which adapts proportionality for solid coalitions (PSC), a well-known proportionality condition for committee voting \citep{Dumm84a,AzLe21a}, to rank aggregation. Hence, our characterization establishes that, axiomatically, Instant Runoff can be seen as a more proportional variant of the Kemeny rule. Moreover, it fits in with a recent trend of analyzing proportional representation in rank aggregation \citep[e.g.,][]{LPW24a,ALP+25b,Lede25b}. The full proof of \Cref{thm:IR} can be found in Appendix~\ref{app:IR}.

\begin{restatable}{theorem}{IR}\label{thm:IR}
    Instant Runoff is the only SPF that satisfies standardness, quasi-reinforcement, bottom IIA, and minority protection.
\end{restatable}
\begin{proof}[Proof Sketch]
For the direction from left to right, we note that Instant Runoff satisfies standardness, quasi-reinforcement, and bottom IIA since it is a sequential-loser scoring rule. Further, this SPF satisfies minority protection, because, by the pigeon hole principle, there is in every profile $R$ a candidate that is top-ranked by at most $\frac{|N_R|}{|C_R|}$ voters. Hence, if a candidate $x$ is top-ranked by strictly more than $\frac{|N_R|}{|C_R|}$ voters in a profile~$R$, it cannot have the minimal Plurality score, so it is not bottom-ranked by Instant Runoff.

For the other direction, let $f$ denote an SPF that satisfies all given axioms. As a first step, we show that quasi-reinforcement suffices to apply a hyperplane argument as first demonstrated by \citet{Youn75a}. Specifically, we prove that, for every agenda $X\in\mathcal{F}(C)$, $f$ can be extended to a function $\hat g:\mathbb{Q}^{|X|!}\rightarrow\mathcal{F}(\mathcal{R}(X))$, which intuitively computes $f$ (for profiles over $X$) only based on how often each ranking in $\mathcal{R}(X)$ is reported. Based on this function, we define by $D_\rhd=\{v\in\mathbb{Q}^{|X|!}\colon \rhd\in \hat g(v)\}$ the preimage of every ranking $\rhd\in\mathcal{R}(X)$. Further, $\bar D_{\rhd}$ is the closure of this set with respect to $\mathbb{R}^{|X|!}$. By quasi-reinforcement, these sets are convex cones, and we show that they have disjoint interiors. Hence, we can use the separating hyperplane theorem to find non-zero vectors $u^{\rhd,\rhd'}$ for all distinct $\rhd,\rhd'\in\mathcal{R}(X)$ such that $vu^{\rhd,\rhd'}\geq 0$ for all $v\in \bar D_{\rhd}$ and $vu^{\rhd,\rhd'}\leq 0$ for all $v\in \bar D_{\rhd'}$ (where $vu^{\rhd,\rhd'}$ denotes the standard scalar product between two vectors). Further, these vectors fully describe the sets $\bar D_{\rhd}$ because $\bar D_{\rhd}=\{v\in\mathbb{R}^{|X|!}\colon \forall \rhd'\in\mathcal{R}(X)\setminus \{\rhd\}\colon vu^{\rhd,\rhd'}\geq 0\}$. 

We next analyze the vectors $u^{\rhd,\rhd'}$ in more detail. To this end, we note that minority protection and continuity almost immediately imply that $f$ coincides with Instant Runoff when $|X|=2$. Hence, we let $X$ be an agenda with $|X|\geq 3$ and we inductively assume that $f$ is Instant Runoff for every agenda $X'\subsetneq X$. In this case, we say two rankings $\rhd,\rhd'\in\mathcal{R}(X)$ are {prefix-consistent} if, whenever $\rhd$ and $\rhd'$ agree on the best $k\in \{2,\dots, m-1\}$ candidates, they also agree on the order of these candidates. We use minority protection and our induction hypothesis to construct for every pair of prefix-consistent rankings $\rhd,\rhd'\in\mathcal{R}(X)$ a profile $R$ such that \emph{(i)} $\{\rhd,\rhd'\}\subseteq f(R)$, \emph{(ii)} no ranking $\rhd''\in f(R)\setminus \{\rhd,\rhd'\}$ bottom-ranks $b(\rhd)$ or $b(\rhd')$, and \emph{(iii)} every candidate is bottom-ranked by some ranking in $f(R)$. This profile is of interest because its corresponding vector $v$ belongs to both $\bar D_{\rhd}$ and $\bar D_{\rhd'}$, so $vu^{\rhd,\rhd'}=0$. By analyzing this profile and variants thereof, we derive that $u^{\rhd,\rhd'}_i$ is $-1$ if the corresponding input ranking $\succ_i$ top-ranks $b(\rhd)$, $+1$ if $\succ_i$ top-ranks $b(\rhd')$, and $0$ otherwise. 
Less formally, this means that $\rhd$ can only be chosen for a profile if there is no prefix-consistent ranking $\rhd'$ whose bottom-ranked candidate $b(\rhd')$ is top-ranked by less voters than $b(\rhd)$. Thus, for every ranking $\rhd\in f(R)$, the bottom-ranked candidate $b(\rhd)$ must have the minimal Plurality score. By combining this insight with bottom IIA and our induction hypothesis, it follows that $f$ is Instant Runoff.
\end{proof} 

\begin{remark} Most of the axioms of \Cref{thm:IR} are necessary for the characterization. When only omitting minority protection, the Kemeny rule satisfies all remaining axioms. The reverse sequential rules by \citet{ALP+25b}, such as reverse sequential STV, satisfy all axioms of \Cref{thm:IR} except quasi-reinforcement. The Plurality rule (which ranks all candidates in decreasing order of their Plurality scores in the original profile) only fails bottom IIA. Without standardness---or, more specifically, continuity---we can refine Instant Runoff as follows: in each round, we eliminate only those Plurality losers whose Veto score among the remaining candidates is the lowest. By contrast, we show in \Cref{app:anonymity} that anonymity is implied by the other axioms of \Cref{thm:IR}, so it is not necessary for our result. Lastly, we leave it open whether neutrality is required for our characterization. 
\end{remark}

\begin{remark}
    Minority protection is a weak proportionality axiom, which makes the ``only if'' part of \Cref{thm:IR} stronger. On the other hand, Instant Runoff satisfies a more demanding proportionality condition: for all profiles $R$, sets of voters $S\subseteq N_R$, integers $k$, and sets of candidates $Y\subseteq C_R$ such that $|S|>\frac{|N_R|}{k}$ and all voters in $S$ prefer all candidates in $Y$ to all candidates in $C_R\setminus Y$, every ranking $\rhd$ chosen by Instant Runoff places a candidate $y\in Y$ among the top $k-1$ candidates of the output ranking.
\end{remark}

\begin{remark}
    Instant Runoff has recently attracted significant attention. For example, \citet{TUK24a} have shown that Instant Runoff has a moderating effect and \citet{Dura23a,Dura25a} that it is very resilient to coalitional manipulations. Moreover, \citet{TUK23a} have analyzed the effect of ballot length for this SPF, while \citet{DePe24a} study the effect of weak input rankings. \Cref{thm:IR} thus relates to a significant amount of recent works and provides another strong argument in favor of Instant Runoff.
\end{remark}

\subsection{Characterization of Sequential Plurality}\label{subsec:seqPL}

We next turn to our second main result, our characterization of Sequential Plurality. For this result, we will use two more axioms, namely faithfulness and prefix-stability.

\paragraph{Faithfulness.} Faithfulness is a mild condition and requires that, if there is a single voter, the SPF should simply return the input ranking of the voter. Formally, an SPF $f$ is faithful if $f(R)=\{\succ_i\}$ for all profiles $R\in\mathcal{R}^*$ that consist only of a single voter $i$ with ranking $\succ_i$.

\paragraph{Prefix-stability.} The idea of prefix-stability is that the prefix of the chosen ranking should be independent of voters' ordering of the candidates that are ranked below all candidates in the prefix. To formalize this, we define by $\prefix(\rhd, \ell)$ the length-$\ell$ prefix of a ranking $\rhd$. Further, given a ranking $\succ$ and a length-$\ell$ prefix $\prefix(\rhd,\ell)$ of some ranking~$\rhd$, we define the covering prefix $\texttt{CP}(\succ,\prefix(\rhd,\ell))$ of $\succ$ regarding $\prefix(\rhd,\ell)$ as the shortest prefix of $\succ$ that contains all candidates in $\prefix(\rhd,\ell)$. For example, if ${\rhd}=x_1x_2x_3x_4$ and ${\succ}=x_2x_3x_1x_4$, then $\prefix({\rhd},2)=x_1x_2$ and $\texttt{CP}({\succ},\prefix(\rhd,2))=x_2x_3x_1$. Now, an SPF is \emph{prefix-stable} if $\rhd\in f(R)$ implies that there is a ranking $\rhd'\in f(R')$ with $\prefix(\rhd,\ell)=\prefix(\rhd',\ell)$ for all profiles $R,R'\in\mathcal{R}^*$, rankings $\rhd\in\mathcal{R}(C_R)$, and integers $\ell\in \{1,\dots |C_R|\}$ such that $N_R=N_{R'}$, $C_R=C_{R'}$, and $\texttt{CP}(\succ_i,\prefix(\rhd,\ell))=\texttt{CP}(\succ_i',\prefix(\rhd,\ell))$ for all $i\in N_R$.\medskip

Prefix-stability is desirable whenever the top-ranked candidates are of particular interest. For example, in the hiring committee example, it seems useful that the top-ranked candidate $x$ does not change if a voter swaps two other candidates at the bottom of her ranking. However, a recent example by \citet[][proof of Theorem 3]{EbLe26d} shows that the Kemeny rule severely fails this axiom because a single swap at the bottom of an input ranking can almost reverse the output ranking of the Kemeny rule. By contrast, we will characterize Sequential Plurality based on prefix-stability.

\begin{restatable}{theorem}{SeqPL}\label{thm:seqPL}
    Sequential Plurality is the only SPF that satisfies standardness, quasi-reinforcement, top IIA, faithfulness, and prefix-stability.  
\end{restatable}
\begin{proof}[Proof Sketch]
For the direction from left to right, we observe that Sequential Plurality is a sequential-winner scoring rule, so it satisfies standardness, quasi-reinforcement, and top IIA by \Cref{prop:ssr}. Further, it is easy to see that Sequential Plurality is faithful. Finally, for prefix-stability, let $R$ and $R'$ be two profiles, $\rhd\in\mathcal{R}(C_R)$ a ranking, and $\ell\in \{1,\dots, |C_R|\}$ an integer such that $\rhd\in f(R)$ and all preconditions of prefix-stability are satisfied. Since $R$ and $R'$ only differ on the order of candidates that the voters rank below all candidates in $\prefix(\rhd,\ell)$, it holds for all sets $Y\subseteq C_R$ that contain at least one candidate in $\prefix(\rhd,\ell)$ that $s_\mathit{PL}(R|_Y,y)=s_\mathit{PL}(R'|_Y,y)$ for all $y\in Y$. Hence, the execution of Sequential Plurality is the identical for $R$ and $R'$ until all candidates in ${\prefix(\rhd,\ell)}$ have been chosen. This proves that there is a ranking $\rhd'\in f(R')$ with $\prefix(\rhd,\ell)=\prefix(\rhd',\ell)$, so prefix-stability is satisfied.

For the other direction, assume that $f$ is an SPF that satisfies all given axioms. 
First, we can use the same hyperplane techniques as for \Cref{thm:IR}. In more detail, for every agenda $X$ with $k=|X|\geq 3$, there is a function $\hat g$ that extends $f$ from profiles to $\mathbb{Q}^{k!}$. Further, for every $\rhd\in\mathcal{R}(X)$, we denote by $D_{\rhd}=\{v\in\mathbb{Q}^{k!}\colon  \rhd \in \hat g(v)\}$ the preimage of $\hat g$ with respect to $\rhd$ and by $\bar D_{\rhd}$ the closure of these sets. Now, the central insight of our proof is that $f$ satisfies the following condition: for all voter-disjoint profiles $R$ and $R'$ with $C_R=C_{R'}$ and candidates $x\in C_R$, if both $f(R)$ and $f(R')$ contain a ranking that top-ranks $x$, then $f(R+R')$ also contains a ranking that top-ranks $x$. Motivated by this insight, we define by $D_x=\bigcup_{\rhd\in\mathcal{R}(X)\colon t(\rhd)=x} D_{\rhd}$ the domain where $\hat g$ selects a ranking that top-ranks $x$. Further, we let $\bar D_x$ denote the closure of $D_x$ with respect to $\mathbb{R}^{k!}$ and note that $\bar D_x$ is a convex set. Since $\bar D_x=\bigcup_{\rhd\in\mathcal{R}(X)\colon t(\rhd)=x} \bar D_{\rhd}$, we derive that the interiors of $\bar D_x$ and $\bar D_y$ are disjoint for any two distinct $x,y\in X$. From this point on, we can mirror the proof of \citet{Youn75a} to show that there is a score function $s$ such that a candidate $x$ is top-ranked by a ranking in $f(R)$ if and only if $x$ maximizes the total scores $s(R,x)$. Next, by prefix-stability, we infer that $s$ can be represented by the Plurality score function. By combining this insight with top IIA, it follows that $f$ is the Sequential Plurality rule.
\end{proof}

\begin{remark}
All the axioms are necessary for \Cref{thm:seqPL}. Without prefix-stability, the Kemeny rule satisfies all given axioms. The trivial rule, which always returns all rankings over the given agenda, satisfies all axioms but faithfulness. The following variant of Sequential Plurality satisfies all conditions but top IIA: in each step, we choose the candidate that maximizes the total Plurality score over all previous rounds. That is, if the candidates $x_1,\dots, x_i$ were chosen in the first $i$ rounds, we select next the candidate maximizing $\sum_{j=0}^{i} s_\mathit{PL}(R|_{C_R\setminus \{x_1,\dots,x_j\}}, y)$. Without quasi-reinforcement, the following sequential SPF $f_1$ satisfies all conditions: let $g(R)$ denote the set of candidates that are top-ranked by at least $\frac{|N_R|}{|C_R|}$ voters in the profile $R$. Then, $f_1$ chooses all rankings that concatenate a candidate $x\in g(R)$ with a ranking in $f_1(R|_{C_R\setminus \{x\}})$. Without anonymity, we can count the ``even'' voters $i\in\{2,4,6,\dots\}$ twice during the execution of Sequential Plurality. Similarly, without neutrality, we can double the Plurality score of a fixed candidate and compute Sequential Plurality. 
Finally, the following variant $f_2$ of Sequential Plurality violates only continuity: Given a profile $R$ with $C_R=\{x_1,\dots, x_k\}$, $f_2$ selects a ranking ${\rhd}=x_1\dots x_k$ if and only if (i) every candidate $x_i$ is a Plurality winner in $R|_{\{x_i,\dots, x_k\}}$ and (ii), for every $i\in \{2,\dots, k\}$, $x_i$ maximizes the Plurality score in $R|_{\{x_{i-1}, \dots, x_k\}}$ among all Plurality winners in $R|_{\{x_i,\dots, x_k\}}$. Put differently,  $f_2$ refines Sequential Plurality by breaking ties from the second round onward using the Plurality scores from one round earlier.
\end{remark}

\begin{remark}
    We do not need full prefix-stability for the proof of \Cref{thm:seqPL}. Instead, it suffices to use prefix-stability for prefixes of length $1$, i.e., for the top-ranked candidate. Further, we note that Instant Runoff is also prefix-stable.
\end{remark}

\subsection{Characterizations of Veto-based SPFs}\label{subsec:Veto}

Lastly, we will present our characterizations of Sequential Veto and Veto Runoff. To this end, we note that these rules can be seen as the reverse of Instant Runoff and Sequential Plurality. More formally, let $\mathit{rev}({\succ})$ denote the reverse ranking of $\succ$, i.e., if ${\succ}=x_1\dots x_k$, then $\mathit{rev}({\succ})=x_k\dots x_1$. Further, $\mathit{rev}(R)=(\mathit{rev}(\succ_i))_{i\in N_R}$ is the reverse profile of $R$. Then, the reverse SPF $f^r$ of an SPF $f$ returns the reverse of every ranking that $f$ chooses for the reverse profile, i.e., $f^r(R)=\{\mathit{rev}(\rhd)\colon \rhd\in f(\mathit{rev}(R))\}$. Now, \citet[Lemma 3.5]{BBP26a} have observed that the reverse SPF of Instant Runoff is Sequential Veto and that the reverse SPF of Sequential Plurality is Veto Runoff. Moreover, these authors show that, if the original rule satisfies standardness, quasi-reinforcement, and faithfulness, its reverse SPF satisfies these conditions, too. Further, if the original rule satisfies top IIA (resp. bottom IIA), the reverse rule satisfies bottom IIA (resp. top IIA). Hence, we only need the ``reverse'' properties of minority protection and prefix-stability to characterize our veto-based SPFs, which we present next.

\paragraph{Minority rejection.} Minority rejection requires that a candidate that is bottom-ranked by more than $\frac{|N_R|}{|C_R|}$ voters cannot be top-ranked by an output ranking. Hence, an SPF $f$ satisfies \emph{minority rejection} if $t(\rhd)\neq x$ for all profiles $R$, candidates $x\in C_R$, and rankings $\rhd\in f(R)$ such that $|\{i\in N_R\colon b({\succ_i})=x\}|>\frac{|N_R|}{|C_R|}$. 

\paragraph{Suffix-stability.} Suffix-stability is the reverse property of prefix-stability. It requires that, if voters only reorder candidates that they rank ahead of all candidates in a suffix of an output ranking, we still need to choose a ranking with the same suffix. To formalize this, we define by $\suffix(\rhd, \ell)$ the length-$\ell$ suffix of a ranking $\rhd$ and by $\texttt{CS}(\succ,\suffix(\rhd,\ell))$ the shortest suffix of $\succ$ that contains all candidates in $\suffix(\rhd,\ell)$. Then, an SPF is \emph{suffix-stable} if $\rhd\in f(R)$ implies that there is $\rhd'\in f(R')$ with $\suffix(\rhd,\ell)=\suffix(\rhd',\ell)$ for all profiles ${R,R'\in\mathcal{R}^*}$, rankings $\rhd\in\mathcal{R}(C_R)$, and $\ell\in \{1,\dots |C_R|\}$ such that $N_R=N_{R'}$, $C_R=C_{R'}$, and $\texttt{CS}(\succ_i,\suffix(\rhd,\ell))\!=\!\texttt{CS}({\succ_i'},\suffix(\rhd,\ell))$ for all $i\in N_R$.\medskip

Based on the relation between our Plurality-based and Veto-based SPFs, we derive the following results. We note that the reverse SPFs of those given in Remarks 2 and 5 show that most axioms are necessary for the claims in \Cref{corr:veto}.

\begin{corollary}\label{corr:veto}
The following claims are true.
\begin{enumerate}[label=(\arabic*)]
    \item Sequential Veto is the only SPF that satisfies standardness, quasi-reinforcement, top IIA, and minority rejection.
    \item Veto Runoff is the only SPF that satisfies standardness, quasi-reinforcement, bottom IIA, faithfulness, and suffix-stability.
\end{enumerate}
\end{corollary}
\begin{proof}
    The central insight for this corollary is that Sequential Plurality and Veto Runoff (resp. Instant Runoff and Sequential Veto) are the reverse of each other. To see this, we note that, in each step, Veto Runoff bottom-ranks the candidate that is bottom-ranked by the most voters. After reversing the profile, these candidates are the one that are top-ranked by the most voters, which are precisely the candidates that Sequential Plurality top-ranks. Hence, after reversing the output rankings of Sequential Plurality on the reversed profile, we get the output rankings of Veto Runoff. An analogous argument also applies to Instant Runoff and Sequential Veto. 

    Based on this insight, one merely needs to verify that, after reversing an SPF $f$ that satisfies the axioms in Claim (1) or (2), respectively, we obtain an SPF that meets all conditions of \Cref{thm:IR,thm:seqPL}. Since this follows almost directly by the definitions of the axioms, we leave this task to the reader. 
\end{proof}

\section{Conclusion}

In this paper, we provide ``Kemeny-style'' characterizations of four sequential SPFs, namely Instant Runoff, Sequential Plurality, Veto Runoff, and Sequential Veto. In more detail, we characterize these SPFs by combining relaxations of the axioms that characterize the Kemeny rule \citep{Youn88a,Lede23a} with novel but natural proportionality and stability conditions. Specifically, for our result on Instant Runoff, we combine the relaxed axioms of the Kemeny characterization with a mild proportionality condition, which requires that a candidate should not be bottom-ranked if it is top-ranked by more than a $\frac{1}{|C_R|}$ fraction of all voters. By contrast, for our characterization of Sequential Plurality, we combine our base axioms with a stability notion for the prefixes of the output ranking. Furthermore, our characterizations of Sequential Veto and Veto Runoff use dual properties since these are the reverse SPFs of Instant Runoff and Sequential~Plurality.

An immediate follow-up question to our work is to characterize the classes of sequential-winner and sequential-loser scoring rules. We are, however, skeptical that such a characterization is possible without technical auxiliary properties, since we found a large class of SPFs that satisfy similar properties to sequential-winner and sequential-loser scoring rules. Thus, it may be interesting to study this novel class of SPFs in more depth. Finally, our results may also be helpful for characterizations of related rules such as Single Transferable Vote \citep{Tide95a,DePe24a}.

\section*{Personal and Funding Acknowledgements}

We thank Felix Brandt, Th\'eo Delemazure, Ulle Endriss, and Dominik Peters for helpful and encouraging feedback. This project was supported by the European Research Council (ERC) via the ERC Synergy Grant on "Advancing Digital Democracy Innovation" (\url{doi.org/10.3030/101166894}). 

Funded by the European Union. Views and opinions expressed are however those of the authors only and do not necessarily reflect those of the European Union or the European Research Council Executive Agency. Neither the European Union nor the granting authority can be held responsible for them.

\section*{AI Acknowledgements}

LLMs were only used to polish this manuscript, including finding typos, index errors, and similar mistakes. In particular, all proofs in this paper have been obtained by hand.

\cleardoublepage
\appendix

\section{Omitted proofs}

In this appendix, we provide the proofs of \Cref{prop:ssr} and \Cref{thm:IR,thm:seqPL}. To this end, we first recall the required notation and introduce new concepts in \Cref{app:notation}. In \Cref{app:ssr}, we then prove \Cref{prop:ssr} by formalizing the ideas mentioned in the main body. Next, we discuss in \Cref{app:Young} the hyperplane framework that drives the proofs of \Cref{thm:IR,thm:seqPL}. Based on this insight, we prove \Cref{thm:seqPL} in \Cref{app:seqPL} and \Cref{thm:IR} in \Cref{app:IR}. We note that we first prove the characterization for Sequential Plurality because it is significantly easier and thus serves as warm-up for the characterization of Instant Runoff.

\subsection{Overview of notation}\label{app:notation}

Before discussing our proofs, we will recall old notation and introduce new one. To this end, fix an agenda $X\in\mathcal{F}(C)$. 
\begin{itemize}
    \item The {rank} of a candidate $x\in X$ in a ranking ${\succ}\in\mathcal{R}(X)$ is $r(\succ,x)=1+|\{y\in X\colon y\succ x\}|$.
    \item The top-ranked candidate of a ranking ${\succ}\in\mathcal{R}(X)$ is denoted by $t(\succ)$. Formally, $t(\succ)$ is the candidate in $X$ such that $t(\succ)\succ x$ for all $x\in X\setminus \{t(\succ)\}$. 
    \item The bottom-ranked candidate of a ranking ${\succ}\in\mathcal{R}(X)$ is denoted by $b(\succ)$. Formally, $b(\succ)$ is the candidate in $X$ such that $x\succ b(\succ)$ for all $x\in X\setminus \{b(\succ)\}$. 
    \item The set of the top-$\ell$ candidates of a ranking ${\succ}\in\mathcal{R}(X)$ is given by $\top(\succ,\ell)=\{x\in X\colon r(\succ,x)\leq \ell\}$. Note that $\top(\succ,1)=\{t(\succ)\}$.
    \item The set of the bottom-$\ell$ candidates of a ranking ${\succ}\in\mathcal{R}(X)$ is $\bot(\succ,\ell)=\{x\in X\colon r(\succ,x)\geq |X|+1-\ell\}$. Note that $\bot(\succ,1)=\{b(\succ)\}$.
    \item The length-$\ell$ prefix of a ranking ${\succ}\in\mathcal{R}(X)$ is defined by $\prefix(\succ,\ell)={{\succ}|_{\top(\succ,\ell)}}$.
    \item The length-$\ell$ suffix of a ranking ${\succ}\in\mathcal{R}(X)$ is defined by $\suffix(\succ,\ell)={{\succ}|_{\bot(\succ,\ell)}}$.
\end{itemize}

\subsection{Proof of \Cref{prop:ssr}}\label{app:ssr}

\ssr*
\begin{proof}
    We will only prove Claim (2) and, moreover, restrict attention to sequential-winner scoring rules as the arguments for sequential-loser scoring rules are symmetric. In particular, to show that sequential-loser scoring rules satisfy quasi-reinforcement, we can simply apply the following argument bottom-up instead of top-down. Further, to show that every such SPF fails reinforcement, it suffices to reverse the profiles we use to show that sequential-winner scoring rules fail this condition. Now, we fix a sequential-winner scoring rule $f$ and let $s$ be its corresponding score function. We will prove that $f$ satisfies quasi-reinforcement but fails reinforcement.\medskip

    \textbf{$f$ is quasi-reinforcing.} For proving this claim, we fix two profiles $R$ and $R'$ such that $N_R\cap N_{R'}=\emptyset$, $C_R=C_{R'}$, and $f(R)\subseteq f(R')$. Further, we set $R''=R+R'$ and $k=|C_R|$. Our goal is to show that $f(R'')=f(R)$. To this end, we first fix a ranking ${\rhd}=x_1\dots x_k$ in $f(R)$ and let $C_i=\{x_i,\dots, x_k\}$. Because $f(R)\subseteq f(R')$, we also have ${\rhd}\in f(R')$. By the definition of $f$, it follows that, for all $i\in \{1,\dots, k\}$, $x_i$ maximizes the scores $s(R|_{C_i}, x)$ and $s(R'|_{C_i}, x)$. This implies that $x_i$ also maximizes $s(R''|_{C_i}, x_i)=s(R|_{C_i}, x_i) + s(R'|_{C_i}, x_i)$ for all $i\in \{1,\dots, k\}$, so ${\rhd}\in f(R'')$. Since $\rhd$ was chosen arbitrarily, this means that $f(R)\subseteq f(R'')$. 

    Next, let ${\rhd'}=y_1\dots y_k$ denote a ranking that is not in $f(R)$. Further, let ${\rhd}=x_1\dots x_k$ denote a ranking in $f(R)$ that maximizes the integer $\ell\in \{1,\dots, k\}$ such that $x_j=y_j$ for all $j\in \{1,\dots, \ell-1\}$. Less formally, $\rhd$ is the ranking in $f(R)$ that has the longest matching prefix with $\rhd'$ (where a prefix of length $0$ is possible). Since $\rhd\in f(R)\subseteq f(R')$, we again know that, for all $i\in \{1,\dots, k\}$, $x_i$ maximizes both $s(R|_{C_i}, x)$ and $s(R'|_{C_i}, x)$ among all candidates $x\in C_i$, where $C_i$ is again $\{x_i,\dots, x_k\}$. On the other hand, because ${\rhd'}\not\in f(R)$ and $\rhd$ has the longest matching prefix to $\rhd'$ among the rankings in $f(R)$, we derive that $s(R|_{C_\ell}, x_\ell)>s(R|_{C_\ell}, y_\ell)$. Indeed, if $s(R|_{C_\ell}, x_\ell)=s(R|_{C_\ell}, y_\ell)$, there would be a ranking $\rhd''\in f(R)$ and an integer $\ell'>\ell$ such that $\prefix(\rhd',\ell'-1)=\prefix(\rhd'',\ell'-1)$, which contradicts the definition of $\ell$. By combining our insights, we now derive that $s(R''|_{C_{\ell}},x_\ell)=s(R|_{C_{\ell}},x_\ell)+s(R'|_{C_{\ell}},x_\ell)>s(R|_{C_{\ell}},y_\ell)+s(R'|_{C_{\ell}},y_\ell)=s(R''|_{C_{\ell}},y_\ell)$. This proves that $\rhd'\not\in f(R'')$, so $f(R'')\subseteq f(R)$. In combination with the insights of the previous paragraph, this proves that $f(R'')=f(R)$, as desired.\medskip

    \textbf{$f$ fails reinforcement.} To prove this claim, we fix an agenda $X=\{x_1,\dots,x_{k}\}$ of size $k\geq 3$. We consider two profiles $R^1$ and $R^2$. In $R^1$, there are $k$ voters who report the rankings $x_i\dots x_kx_1\dots x_{i-1}$ for $i\in \{1,\dots, k\}$. Further, to define $R^2$, we let $R^x$ denote the profile on $(k-1)!$ voters where every ranking in $\mathcal{R}(X)$ that top-ranks $x$ is reported once. Then, $R^2$, consists of $k-1$ copies of $R^{x_1}$ and $k+1-i$ copies of $R^{x_i}$ for each $i\in \{2,\dots, k\}$. We will now analyze the behavior of $f$ on these two profiles. 

    First, in $R^1$, every alternative appears at every rank $r\in \{1,\dots, k\}$ exactly once, so $s(R^1,x)=s(R^1,y)$ for all $x,y\in X$. This means that, for every candidate $x\in X$, there is a ranking in $f(R^1)$ that top-ranks $x$. Let us consider the case that candidate $x_{1}$ is picked first. After deleting this candidate from $R^1$, we obtain the profile where the ranking $x_{2}\dots x_{k}$ is reported twice (namely by the voters who originally reported $x_1x_2\dots x_{k}$ and $x_{2}\dots x_{k} x_1$), whereas each ranking $x_i\dots, x_{k} x_2\dots x_{i-1}$ is reported once. Hence, the score of each candidate $x_i$ is $s(R^1|_{X\setminus \{x_1\}}, x_i)=s(i-1, k-1)+\sum_{j=1}^{k-1} s(j, k-1)$. Since $s$ is non-increasing in the first argument and $s(1,x)>s(x,x)$ for all $x\in\{2,\dots, k\}$, $s(R^1|_{X\setminus \{x_1\}}, x_2)$ is maximal and strictly larger than $s(R^1|_{X\setminus \{x_1\}}, x_{k})$. This means that there is a ranking ${\rhd}\in f(R^1)$ with prefix $x_1x_2$ but no ranking with prefix $x_1x_{k}$. Next, we consider the situation where $x_1$ and $x_2$ have been removed from $R^1$. In this case, the ranking $x_3\dots x_{k}$ is reported by three voters (namely the two voters reporting $x_2\dots x_k$ in $R^1|_{X\setminus \{x_1\}}$ and the one reporting $x_3\dots x_{k} x_2$), whereas every ranking $x_i\dots x_{k}x_3\dots x_{i-1}$ for $i\in \{3,\dots, k\}$ is reported once. Hence, $x_3$ maximizes the total score, possibly among other candidates. By repeating this reasoning, we infer that the ranking $x_1\dots x_{k}$ is in $f(R^1)$. Further, as observed before, no ranking $\rhd$ with $\prefix(\rhd,2)=x_{1}x_{k}$ is in $f(R^1)$. By symmetry, this further means that $\rhd\not\in f(R^1)$ for all rankings $\rhd$ with $\prefix(\rhd,2)=x_{2}x_{1}$.

    Next, for $R^2$, we first note that, in every profile $R^x$, the total score of $x$ is $z_1 = (k-1)!\cdot s(1,k)$ and the score of every other candidate is $z_2=(k-2)!\sum_{j=2}^{k} s(j, k)$. Further, it holds that $z_1>z_2$ because $s(1,k)>s(k,k)$. Next, we let $t=(k-1)+\sum_{j=1}^{k-1} j$ denote the total number of copies of profiles $R^x$ for all candidates $x\in X$ in $R^2$. We have that $s(R^2,x_1)=(k-1)z_1+(t-(k-1)) z_2$ and $s(R^2,x_i)=(k+1-i)z_1+(t-(k+1-i)) z_2$ for all $i\in \{2,\dots, k\}$. Hence, we conclude that $s(R^2,x_1)=s(R^2,x_2)>s(R^2,x_3)>\dots > s(R^2,x_{k})$, so every ranking in $f(R^2)$ has to top-rank $x_1$ or $x_2$. Next, we note that, for every set $Y\subseteq X$ and candidate $x\not\in Y$, it holds that $R^x|_Y$ contains every ranking in $\mathcal{R}(Y)$ equally often and thus $s(R^x|_Y, y)=s(R^x|_Y, z)$ for all $y,z\in Y$. On the other hand, if $x\in Y$, then it is still top-ranked by all voters, whereas all other candidates are fully symmetric to each other. This means that $s(R^x|_Y,x)>s(R^x|_Y, y)=s(R^x|_Y, z)$ for all $y,z\in Y\setminus \{x\}$. These insights imply that $f$ picks the candidates in decreasing order of the number of copies of $R^{x_i}$ in $R^2$. Thus, $f(R^2)=\{x_1x_2x_3\dots x_{k},\, x_2x_1x_3\dots x_{k}\}$. 

    Lastly, we note that $f(R^1)\cap f(R^2)=\{x_1x_2\dots x_{k}\}$ because $f(R^1)$ contains no ranking with prefix $x_2 x_1$. Hence, reinforcement requires that $f(R^1+R^2)=\{x_1x_2\dots x_{k}\}$. However, it holds that $s(R^1+R^2, x_1)=s(R^1, x_1)+s(R^2,x_1)=s(R^1, x_2)+s(R^2,x_2)=s(R^1 +R^2,x_2)$. This means that, if $f(R^1+R^2)$ contains a ranking that top-ranks $x_1$, it also contain one that top-ranks $x_2$. Thus, $f$ fails reinforcement.
\end{proof}

\subsection{Hyperplanes and the Young framework}\label{app:Young}

In this appendix, we will provide the basic setup of the proofs of \Cref{thm:IR,thm:seqPL}. Specifically, we will establish that quasi-reinforcement, paired with mild side conditions, is enough to replicate Young's hyperplane framework for analyzing voting rules \citep{Youn75a}. To this end, we will fix an agenda $X\in\mathcal{F}(C)$ with $|X|\geq 2$ throughout this section and consider only profiles defined over the agenda $X$. Further, we set $k=|X|$. In this section, $f$ will denote an SPF that is standard, quasi-reinforcing, and non-imposing. The last condition requires that for every agenda $Y\in\mathcal{F}(C)$ and $\rhd\in\mathcal{R}(Y)$, there is a profile $R\in\mathcal{R}^*$ such that $f(R)=\{\rhd\}$. Of course, since we only focus on the agenda $X$ in this section, it is technically enough if $f$ is only non-imposing for $X$.

We aim to show that $f$ allows for hyperplane arguments similar to the ones originally used by \citet{Youn75a}. Moreover, we will also mirror some of the technical insights of more recent works \citep[e.g.,][]{Lede23a,LPW24a}, which will be helpful for our proofs. Towards these hyperplane arguments, we first prove that $f$ satisfies another variant of reinforcement: it holds that $f(R)\cap f(R')\subseteq f(R+R')$ for all profiles $R,R'\in\mathcal{R}^*$ with $N_R\cap N_{R'}=\emptyset$. We call this property inclusion-reinforcement. 

\begin{lemma}\label{lem:increinforcement}
    $f$ satisfies inclusion-reinforcement.
\end{lemma}
\begin{proof}
    Fix two voter-disjoint profiles $R$ and $R'$. If $f(R)\cap  f(R')=\emptyset$, there is nothing to show. Hence, suppose that $f(R)\cap f(R')\neq\emptyset$ and let $\rhd$ denote a ranking in this intersection. Assume for contradiction that ${\rhd}\not\in f(R+R')$. Let $R^*$ denote a profile such that $f(R^*)=\{\rhd\}$; such a profile exists by non-imposition. By continuity, there exists $\lambda\in\mathbb{N}$ such that $f(\lambda (R+R')+R^*)\subseteq f(R+R')$, so $\rhd\not\in f(\lambda (R+R')+R^*)$. On the other hand, quasi-reinforcement implies that $f(\lambda R)=f(R)$ and $f(\lambda R')=f(R')$, so ${\rhd}\in f(\lambda R)$ and ${\rhd}\in f(\lambda R')$. This means that $f(R^*)=\{\rhd\}\subseteq f(\lambda R)$, so $f(\lambda R+R^*)=\{\rhd\}$ by quasi-reinforcement. Moreover, this proves that $f(\lambda R+R^*)\subseteq f(\lambda R')$, so $f(\lambda R+\lambda R'+R^*)=\{\rhd\}$. This contradicts our previous observation that $\rhd\not\in f(\lambda R+\lambda R'+R^*)$, so our assumption that $\rhd\not\in f(R+R')$ must have been wrong. 
\end{proof}

We next aim to move from profiles to a numerical space. To this end, we let ${\succ_1},\dots,{\succ_{k!}}$ denote an arbitrary enumeration of all rankings in $\mathcal{R}(X)$. Since $f$ is standard and thus anonymous, we can compute $f$ only based on the number of voters that report a given ranking. Hence, let $v=v(R)$ denote the vector such that $v_\ell$ states the number of voters reporting $\succ_\ell$ in a profile $R$. By anonymity, there is a function $g:\mathbb{N}^{k!}_{0}\setminus\{0\}\rightarrow \mathcal{F}(\mathcal{R}(X))$ such that $f(R)=g(v(R))$ for all $R\in\mathcal{R}^*$. Moreover, since $g$ is merely a more compact representation of $f$, it satisfies the following properties:
\begin{itemize}
    \item Neutrality: $g(\tau(v))=\{\tau(\rhd)\colon \rhd\in g(v)\}$ for all vectors $v\in\mathbb{N}_0^{k!}\setminus \{0\}$ and permutations $\tau:X\rightarrow X$.
    Here, we denote by $v'=\tau(v)$ the vector such that, for all $i\in \{1,\dots, k!\}$, $v'_i=v_j$, where $j$ is chosen such that ${\succ_i}=\tau(\succ_j)$. Put differently, this means that $\tau(v(R))=v(\tau(R))$ for every profile $R$. 
    \item Quasi-reinforcement: $g(v+v')=g(v)$ for all vectors $v,v'\in\mathbb{N}_0^{k!}\setminus \{0\}$ such that $g(v)\subseteq g(v')$. 
    \item Inclusion-reinforcement: $g(v)\cap g(v')\subseteq g(v+v')$ for all vectors $v,v'\in\mathbb{N}_0^{k!}\setminus \{0\}$.
\end{itemize}

We will next show that we can extend $g$ to the domain $\mathbb{Q}^{k!}$ while preserving these properties.

\begin{lemma}\label{lem:domainextension}
    There is a function $\hat g:\mathbb{Q}^{k!} \rightarrow \mathcal{F}(\mathcal{R}(X))$ such that (i) $\hat g(v(R))=f(R)$ for all $R\in\mathcal{R}^*$ and (ii) $\hat g$ is neutral, quasi-reinforcing, and inclusion-reinforcing.
\end{lemma}
\begin{proof}
    Let $g$ denote the function defined before the lemma such that $f(R)=g(v(R))$ for all $R\in\mathcal{R}^*$. We will extend $g$ first to $\mathbb{Z}^{k!}$ and then to $\mathbb{Q}^{k!}$.\medskip

    \textbf{Step 1: Extension to $\mathbb{Z}^{k!}$.} 
    Let $R^*$ denote the profile where every ranking ${\succ}\in\mathcal{R}(X)$ is reported by one voter and let $v^*=v(R^*)$ be the corresponding vector. By anonymity and neutrality, it follows that $g(v^*)=f(R^*)=\mathcal{R}(X)$ because every permutation maps $v^*$ back to itself. Based on $v^*$, we define $\bar g$, the extension of $g$ to $\mathbb{Z}^{k!}$, as follows: given a vector $v\in\mathbb{Z}^{k!}$, we let $\bar g(v)=g(v+\lambda v^*)$, where $\lambda\in\mathbb{N}_0$ is an arbitrary scalar such that $v+\lambda v^*\in\mathbb{N}_{0}^{k!}\setminus\{0\}$.

    We first show that $\bar g$ is well-defined despite not fully specifying $\lambda$. To this end, fix a vector $v\in\mathbb{Z}^{k!}$ and two distinct scalars $\lambda$ and $\lambda'$ such that $v+\lambda v^*\in\mathbb{N}_{0}^{k!}\setminus\{0\}$ and $v+\lambda' v^*\in\mathbb{N}_{0}^{k!}\setminus\{0\}$. Without loss of generality, we suppose that $\lambda<\lambda'$. This means that $g(v+\lambda' v^*)=g(v+\lambda v^*+(\lambda'-\lambda)v^*)=g(v+\lambda v^*)$. Here, the last equality follows from quasi-reinforcement since $g((\lambda'-\lambda)v^*)=g(v^*)=\mathcal{R}(X)$. This proves that $\bar g$ is invariant under the exact choice of $\lambda$ and thus well-defined. Moreover, we infer from this that, for all profiles $R$, $\bar g(v(R))=g(v(R)+0v^*)=f(R)$. 

    Next, we will show that $\bar g$ satisfies neutrality, quasi-reinforcement, and inclusion-reinforcement. To this end, fix a vector $v\in\mathbb{Z}^{k!}$ and let $\lambda\in\mathbb{N}_0$ denote a scalar such that $v+\lambda v^*\in\mathbb{N}^{k!}_0\setminus\{0\}$. 
    \begin{itemize}
        \item To see that $\bar g$ is neutral, let $\tau:X\rightarrow X$ be a permutation. Since $\tau(v^*)=v^*$, it holds that $\bar g(\tau(v))=g(\tau(v)+\lambda v^*)=g(\tau(v+\lambda v^*))=\{\tau(\rhd)\colon \rhd\in g(v+\lambda v^*)\}=\{\tau(\rhd)\colon\rhd\in \bar g(v)\}$.
        \item For quasi-reinforcement, we fix a second vector $v'\in\mathbb{Z}^{k!}$ with corresponding scalar $\lambda'$ such that $\bar g(v)\subseteq \bar g(v')$. This means that $g(v+\lambda v^*)\subseteq g(v'+\lambda' v^*)$. Since $v+v'+(\lambda+\lambda')v^*\in\mathbb{N}^{k!}_0\setminus\{0\}$, we infer that $\bar g(v+v')=g(v+v'+(\lambda+\lambda')v^*)=g(v+\lambda v^*)=\bar g(v)$, where the second equality uses the quasi-reinforcement of $g$. 
        \item For inclusion-reinforcement, we again fix a second vector $v'\in\mathbb{Z}^{k!}$ with corresponding scalar $\lambda'$. Analogously to quasi-reinforcement, it holds that $\bar g(v)\cap \bar g(v')=g(v+\lambda v^*)\cap g(v'+\lambda'v^*)\subseteq g(v+v'+(\lambda+\lambda')v^*)=\bar g(v+v')$.
    \end{itemize}

    \textbf{Step 2: Extension to $\mathbb{Q}^{k!}$.} 
    Next, we extend $\bar g$ to a function $\hat g$ on $\mathbb{Q}^{k!}$. Specifically, we let $\hat g(v)=\bar g(\eta v)$ for all $v\in\mathbb{Q}^{k!}$, where $\eta\in\mathbb{N}$ is an arbitrary scalar such that $\eta v\in\mathbb{Z}^{k!}$. 

    Just as for $\bar g$, we show that $\hat g$ is well-defined despite not fully specifying $\eta$. To this end, fix a vector $v\in\mathbb{Q}^{k!}$ and two distinct scalars $\eta,\eta'\in\mathbb{N}$ such that $\eta v\in\mathbb{Z}^{k!}$ and $\eta'v\in\mathbb{Z}^{k!}$. This implies that $\eta\cdot\eta'\cdot v\in\mathbb{Z}^{k!}$. By the quasi-reinforcement of $\bar g$, we conclude that $\bar g(\eta v)=\bar g(\eta\cdot \eta'\cdot v)=\bar g(\eta' v)$. This shows that $\hat g$ is independent of the exact choice of $\eta$ and thus well-defined.
    Further, this insight implies that $\hat g(v(R))=\bar g (1\cdot v(R))=f(R)$ for all profiles $R\in\mathcal{R}^*$, thus verifying Condition (i) of the lemma. 

    Next, we show that $\hat g$ satisfies neutrality, quasi-reinforcement, and inclusion-reinforcement, which completes the proof of this lemma. To this end, fix a vector $v\in\mathbb{Q}^{k!}$ and let $\eta\in\mathbb{N}$ such that $\eta v\in\mathbb{Z}^{k!}$.
    \begin{itemize}
        \item For neutrality, we fix a permutation $\tau:X\rightarrow X$. Since $\eta \tau(v)=\tau(\eta v)$, it follows that $\hat g(\tau(v))=\bar g(\eta \tau(v))=\bar g(\tau(\eta v))=\{\tau(\rhd)\colon{\rhd}\in \bar g(\eta v)\}=\{\tau(\rhd)\colon{\rhd}\in \hat g(v)\}$. Here, the third equality holds as $\bar g$ is neutral.
        \item To show that $\hat g$ is quasi-reinforcing, we fix a second vector $v'\in\mathbb{Q}^{k!}$ with corresponding scalar $\eta'\in\mathbb{N}$ such that $\hat g(v)\subseteq \hat g(v')$. We observe that $\eta\cdot\eta'\cdot v\in\mathbb{Z}^{k!}$ and $\eta\cdot\eta'\cdot v'\in\mathbb{Z}^{k!}$, so $\hat g(v)=\bar g(\eta v)=\bar g(\eta\cdot\eta'\cdot v)$ and $\hat g(v')=\bar g(\eta' v')=\bar g(\eta\cdot\eta'\cdot v')$ by the quasi-reinforcement of $\bar g$. Since this means that $\bar g(\eta\cdot\eta'\cdot v)\subseteq \bar g(\eta\cdot\eta'\cdot v')$, we derive that $\hat g(v+v')=\bar g(\eta\cdot\eta'\cdot (v+v'))=\bar g(\eta\cdot\eta'\cdot v)=\hat g(v)$. 
        \item Lastly, for inclusion-reinforcement, we fix again a second vector $v'\in\mathbb{Q}^{k!}$ with corresponding scalar $\eta'\in\mathbb{N}$. Analogous to the argument for quasi-reinforcement, we have that $\hat g(v)\cap \hat g(v')=\bar g(\eta\cdot\eta'\cdot v)\cap \bar g(\eta\cdot\eta'\cdot v')\subseteq \bar g(\eta\cdot\eta'\cdot(v+v'))=\hat g(v+v')$.\qedhere
    \end{itemize}

\end{proof}

Following \citet{Youn75a}, we next define by $D_{\rhd}=\{v\in\mathbb{Q}^{k!}\colon \rhd\in \hat g(v)\}$ the subdomain of $\mathbb{Q}^{k!}$ where $\hat g$ picks the ranking $\rhd\in\mathcal{R}(X)$. Since $\hat g$ is neutral, these sets are symmetric to each other. That is, for every permutation $\tau:X\rightarrow X$ and ranking $\rhd$, it holds that $v\in D_{\rhd}$ implies that $\tau(v)\in D_{\tau(\rhd)}$. Further, since $\hat g$ satisfies quasi-reinforcement and inclusion-reinforcement, the sets $D_{\rhd}$ are $\mathbb{Q}$-convex (i.e., for every $v_1,v_2\in D_\rhd$ and $\lambda\in (0,1)\cap \mathbb{Q}$, it holds that $\lambda v_1+(1-\lambda)v_2\in {D}_\rhd)$. To see this, we note that, by definition, $\hat g$ is invariant under scaling the input vector, so $\hat g(\lambda v_1)=\hat g(v_1)$ and $\hat g((1-\lambda) v_2)=\hat g(v_2)$. In turn, inclusion-reinforcement implies that $\rhd\in \hat g(\lambda v_1+(1-\lambda)v_2)$ and thus $\lambda v_1+(1-\lambda)v_2\in D_{\rhd}$ if $\rhd\in \hat g(v_1)$ and $\rhd\in \hat g(v_2)$. Further, we observe that $\bigcup_{\rhd\in\mathcal{R}(X)} D_{\rhd}=\mathbb{Q}^{k!}$ since the domain of $\hat g$ is $\mathbb{Q}^{k!}$. Next, for every $\rhd\in\mathcal{R}(X)$, let $\bar D_{\rhd}$ denote the closure of $D_{\rhd}$ with respect to $\mathbb{R}^{k!}$. By Lemma 2 of \citet{Youn75a}, the sets $\bar D_{\rhd}$ are convex. Further, it holds that $\bigcup_{\rhd\in\mathcal{R}(X)}\bar D_{\rhd}=\mathbb{R}^{k!}$. Lastly, since all sets $\bar D_{\rhd}$ are symmetric to each other and there are only finitely many such sets, they must have non-empty interiors. 

Based on these insights, we next show that there is a hyperplane separating $\bar D_{\rhd}$ from $\bar D_{\rhd'}$ for all distinct rankings $\rhd,\rhd'\in\mathcal{R}(X)$. Given two vectors $u,v\in\mathbb{R}^{k!}$, we subsequently write $uv=\sum_{i=1}^{k!} u_iv_i$ for the standard scalar product between two vectors.

\begin{lemma}\label{lem:hyperplanes}
    For all distinct $\rhd,\rhd'\in\mathcal{R}(X)$, there is a non-zero vector $u^{\rhd,\rhd'}\in\mathbb{R}^{k!}$ such that $vu^{\rhd,\rhd'}\geq 0$ for all $v\in \bar D_{\rhd}$ and $vu^{\rhd,\rhd'}\leq 0$ for all $v\in\bar D_{\rhd'}$.
\end{lemma}
\begin{proof}
    Fix two distinct rankings $\rhd,\rhd'\in\mathcal{R}(X)$. To prove this claim, we aim to show that the interiors of $\bar D_{\rhd}$ and $\bar D_{\rhd'}$ are disjoint, i.e., $\text{int } \bar D_{\rhd}\cap \text{int } \bar D_{\rhd'}=\emptyset$. Since the interior of convex sets is also convex, this allows us to apply the separating hyperplane theorem \citep[see, e.g.,][]{Rocka70a}, from which the theorem then follows. For proving our auxiliary claim, we first recall that the interiors $\text{int } \bar D_{\rhd}$ and $\text{int } \bar D_{\rhd'}$ are non-empty as otherwise $\bigcup_{\rhd''\in\mathcal{R}(X)} \bar D_{\rhd''}\neq\mathbb{R}^{k!}$.

    Now, assume for contradiction that $\text{int } \bar D_{\rhd}\cap \text{int } \bar D_{\rhd'}\neq \emptyset$. Since both $\text{int } \bar D_{\rhd}$ and $\text{int } \bar D_{\rhd'}$ are open sets, their intersection is also open. Hence, we can find a vector $v\in \text{int } \bar D_{\rhd}\cap \text{int } \bar D_{\rhd'}\cap\, \mathbb{Q}^{k!}$. Next, by Lemma 1 of \citet{Youn75a}, it holds that $D_\rhd=\text{cvx } D_\rhd \cap \mathbb{Q}^{k!}$, where $\text{cvx } D_\rhd $ denotes the convex hull of $D_\rhd$. This implies that $\bar D_{\rhd}=\overline{\text{cvx } D_\rhd\cap \mathbb{Q}^{k!}}=\overline{\text{cvx } D_\rhd}$. Since the interior of the closure of any convex sets $Z$ is a subset of $Z$, we get that $\text{int } \bar D_{\rhd}=\text{int } \overline{\text{cvx } D_{\rhd}}\subseteq \text{cvx } D_{\rhd}$. Finally, we have by assumption that $v\in\mathbb{Q}^{k!}\cap\text{int } \bar D_{\rhd}$, so $v\in \mathbb{Q}^{k!}\cap \text{cvx } D_{\rhd}=D_{\rhd}$. An analogous argument also shows that $v\in D_{\rhd'}$, which proves that $\{\rhd,\rhd'\}\subseteq \hat g(v)$.

    Now, let $v'$ denote a vector such that $\hat g(v')=\{\rhd\}$. Such a vector exists as $f$ is non-imposing. By quasi-reinforcement, it follows that $\hat g(\epsilon v')=\{\rhd\}$ for every $\epsilon\in (0,\infty)\cap \mathbb{Q}$. Thus, $\hat g(\epsilon v')\subset \hat g(v)$ and, using again quasi-reinforcement, we derive that $\hat g(v+\epsilon v')=\{\rhd\}$ for all $\epsilon\in (0,\infty)\cap \mathbb{Q}$. However, since $v\in \text{int } \bar D_{\rhd'}$, there is $\lambda\in (0,\infty)\cap \mathbb{Q}$ such that $v+\lambda v'\in \text{int }\bar D_{\rhd'}$. Because $v+\lambda v'\in\mathbb{Q}^{k!}$, we can use the same arguments as before to show that this means that $v+\lambda v'\in D_{\rhd'}$ and thus ${\rhd'}\in \hat g(v+\lambda v')$. This contradicts our previous insight, so $\text{int } \bar D_{\rhd}\cap \text{int } \bar D_{\rhd'}= \emptyset$. 

    We can now use the separating hyperplane theorem for convex sets to find a non-zero vector $u^{\rhd,\rhd'}\in\mathbb{R}^{k!}$ and a constant $c$ such that $vu^{\rhd,\rhd'}>c$ if $v\in \text{int } \bar D_{\rhd}$ and $vu^{\rhd,\rhd'}<c$ if $v\in \text{int } \bar D_{\rhd'}$. By taking the closure of our sets, this implies that $vu^{\rhd,\rhd'}\geq c$ if $v\in \bar D_{\rhd}$ and $vu^{\rhd,\rhd'}\leq c$ if $v\in \bar D_{\rhd'}$. Finally, we note that both $\bar D_{\rhd}$ and $\bar D_{\rhd'}$ are cones, i.e. these sets are closed under multiplication with a positive scalar. Hence, if $c>0$, we can choose any vector $v\in \bar D_{\rhd}$. Clearly, there is a sufficiently small $\epsilon>0$ such that $\epsilon v u^{\rhd,\rhd'}<c$, but $\epsilon v\in\bar D_{\rhd}$. This contradicts the choice of $c$, so $c\leq 0$. By repeating this argument for $D_{\rhd'}$ when $c<0$, it follows that $c=0$, thus completing the proof. 
\end{proof}

Motivated by \Cref{lem:hyperplanes}, we subsequently define by $u^{\rhd,\rhd'}$ the non-zero vectors that separates $\bar D_{\rhd}$ from $\bar D_{\rhd'}$ for all pairs of rankings $\rhd,{\rhd'}\in\mathcal{R}(X)$, i.e., it holds that $vu^{\rhd,\rhd'}\geq 0$ for all $v\in\bar D_{\rhd}$ and $vu^{\rhd,\rhd'}\leq 0$ for all $v\in\bar D_{\rhd'}$. We next show that these vectors fully specify the sets $\bar D_{\rhd}$.

\begin{lemma}\label{lem:repD}
It holds for every ranking $\rhd\in\mathcal{R}(X)$ that $\bar D_{\rhd}=\{v\in\mathbb{R}^{k!}\colon \forall \rhd'\in\mathcal{R}(X)\setminus \{\rhd\}\colon vu^{\rhd,\rhd'}\geq 0\}$.
\end{lemma}
\begin{proof}
    Fix a ranking $\rhd$ and the corresponding set $\bar D_{\rhd}$. For easier notation, we define $S=\{v\in\mathbb{R}^{k!}\colon \forall \rhd'\in\mathcal{R}(X)\setminus \{\rhd\} \colon vu^{\rhd,\rhd'}\geq 0\}$. Our goal is to show that $\bar D_{\rhd}=S$. To this end, we first observe that, by definition, if $v\in \bar D_{\rhd}$, then $vu^{\rhd,\rhd'}\geq 0$ for all $\rhd'\in\mathcal{R}(X)\setminus \{\rhd\}$. This proves $\bar D_{\rhd}\subseteq S$. For the other direction, we observe that $\text{int } S\neq\emptyset$ since $\text{int } \bar D_{\rhd}\neq\emptyset$ and $\text{int } \bar D_{\rhd}\subseteq \text{int } S$. Hence, let $v\in \text{int }S$, which means that $vu^{\rhd,\rhd'}>0$ for all $\rhd'\in\mathcal{R}(X)\setminus \{\rhd\}$. By the definition of $u^{\rhd,\rhd'}$, it follows that $v\not\in \bar D_{\rhd'}$ for every ranking $\rhd'\in\mathcal{R}(X)\setminus \{\rhd\}$. Since $\bigcup_{\rhd'\in\mathcal{R}(X)} \bar D_{\rhd'}=\mathbb{R}^{k!}$, this proves that $v\in \bar D_{\rhd}$. Thus, $\text{int } S\subseteq \bar D_{\rhd}$. Finally, by taking the closure of both sets, we derive that $S\subseteq \bar D_{\rhd}$, because $\bar D_{\rhd}$ is already a closed set. 
\end{proof}

We note that $f$ fully specifies $\hat g$, which, in turn, specifies the sets $D_{\rhd}$. Hence, if $\rhd\in \hat g(v)$ for some vector $v\in\mathbb{Q}^{k!}$, then $v\in\bar D_{\rhd}$. We will next show that this is an equivalence, which means that the sets $\bar D_{\rhd}$ fully describes $\hat g$ and thus $f$. 

\begin{lemma}\label{lem:hatgtoD}
    The following claims hold for every vector $v\in\mathbb{Q}^{k!}$ and ranking $\rhd\in\mathcal{R}(X)$.
    \begin{enumerate}[label=(\arabic*), leftmargin = *]
        \item If $\hat g(v)\!=\!\{\rhd\}$, then $v u^{\rhd,\rhd'}\!>0$ for all $\rhd'\in\!\mathcal{R}(X)\setminus \{\rhd\}$.
        \item $\rhd\in \hat g(v)$ if and only if $v\in \bar D_{\rhd}$. 
    \end{enumerate}
\end{lemma}
\begin{proof}
    Fix a vector $v\in\mathbb{Q}^{k!}$ and a ranking $\rhd\in\mathcal{R}(X)$. We will show the claims of the lemma separately.\medskip

    \textbf{Claim (1):} First, assume that $\hat g(v)=\{\rhd\}$. By definition, this means that $v\in D_{\rhd}$ and thus also in $\bar D_{\rhd}$. In turn, by the definition of the vectors $u^{\rhd,\rhd'}$, we have that $vu^{\rhd,\rhd'}\geq 0$ for all $\rhd'\in\mathcal{R}(X)\setminus \{\rhd\}$. Now, assume for contradiction that $vu^{\rhd,\rhd'}=0$ for some ranking $\rhd'$. Since $u^{\rhd,\rhd'}$ is a non-zero vector, there is $v'\in\mathbb{Q}^{k!}$ such that $v'u^{\rhd,\rhd'}<0$. Now, let $v^*$ denote the vector corresponding to the profile where every ranking ${\succ}\in\mathcal{R}(X)$ is reported by one voter, and note that $\hat g(v^*)=\mathcal{R}(X)$. Further, let $\lambda, \lambda'\in\mathbb{N}_0$ and $\eta\in\mathbb{N}$ such that $\eta v+ \lambda v^*\in\mathbb{N}_0^{k!}\setminus \{0\}$ and $\eta v'+ \lambda' v^*\in\mathbb{N}_0^{k!}\setminus \{0\}$. By the quasi-reinforcement of $\hat g$, it holds that $\hat g(v)=\hat g(\eta v+ \lambda v^*)$ and $\hat g(v')=\hat g(\eta v'+ \lambda' v^*)$. Next, there are profiles $R$ and $R'$ such that $v(R)=\eta v+ \lambda v^*$ and $v(R')=\eta v'+ \lambda' v^*$. Further, by condition (i) in \Cref{lem:domainextension}, it holds that $f(R)=\hat g(\eta v+ \lambda v^*)=\hat g(v)=\{\rhd\}$ and $f(R')=\hat g(\eta v'+ \lambda' v^*)=\hat g(v')$.
    Finally, we recall that $f$ is continuous, so there is $\lambda^*\in\mathbb{N}$ such that $f(\lambda^* R+R')\subseteq f(R)$. Using quasi-reinforcement, this means that $\hat g(\lambda^*v +v')=\hat g(\lambda^*\cdot\eta v+ \eta v' + (\lambda^*\lambda +\lambda')v^*)=\hat g(\lambda^* v(R)+v(R'))=\{\rhd\}$, too. By definition, this requires that $\lambda^* v + v'\in\bar D_{\rhd}$. However, we have that $(\lambda^* v+v')u^{\rhd,\rhd'}<0$ because $vu^{\rhd,\rhd'}=0$ and $v'u^{\rhd,\rhd'}<0$. This contradicts that $\lambda^* v + v'\in\bar D_{\rhd}$, so the assumption that $vu^{\rhd,\rhd'}=0$ must have been wrong.\medskip

    \textbf{Claim (2):} For the next claim, we assume that $\rhd\in \hat g(v)$. By definition, this implies that $v\in D_{\rhd}\subseteq \bar D_{\rhd}$, thus proving the direction from left to right. For the converse, assume for contradiction that $v\in\bar D_{\rhd}$ but $\rhd\not\in \hat g(v)$. It holds for all $\rhd'\in \hat g(v)$ that $v\in \bar D_{\rhd'}$, so we get that $vu^{\rhd,\rhd'}=0$ for all these rankings. 
    Now, let $R'$ be a profile such that $f(R')=\{\rhd\}$ and let $v'=v(R')$ be the corresponding vector. By the insights of the last claim, it holds that $v'u^{\rhd,\rhd'}>0$ for all $\rhd'\in\mathcal{R}(X)\setminus \{\rhd\}$. Further, just as in the last case, let $\lambda$ and $\eta$ such that $\eta v+\lambda v^*\in\mathbb{N}^{k!}_0\setminus \{0\}$. There is again a profile $R$ such that $v(R)=\eta v+\lambda v^*$. By continuity, there must be $\lambda^*\in\mathbb{N}$ such that $f(\lambda^* R+R')\subseteq f(R)$. This also means that $\hat g(\lambda^* \eta v + v')\subseteq \hat g(\eta v)$. However, we note that, for every $\rhd'\in \hat g(\eta v)=\hat g(v)$, it holds that $(\lambda^* \eta v + v') u^{\rhd,\rhd'}>0$ because $vu^{\rhd,\rhd'}=0$ and $v'u^{\rhd,\rhd'}>0$. This contradicts that $\lambda^* \eta v + v'\in\bar D_{\rhd'}$ for any $\rhd'\in\hat g(v)$. Hence, our assumption must be wrong and $v\in\bar D_{\rhd}$ implies that $\rhd \in \hat g(v)$.
\end{proof}

\subsection{Proof of \Cref{thm:seqPL}}\label{app:seqPL}

We now turn to the proof of \Cref{thm:seqPL}. Since we have shown in the main body that Sequential Plurality satisfies all given properties, we focus here on the converse. Thus, let $f$ denote an SPF that satisfies standardness, quasi-reinforcement, top IIA, faithfulness, and prefix-stability. We aim to show that $f$ is Sequential Plurality, which we denote by $f_\mathtt{SeqPL}$. To this end, we fix an agenda $X\in\mathcal{F}(C)$ of size $k=|X|\geq 3$ and analyze the behavior of $f$ for profiles over~$X$. 

First, we note that faithfulness implies non-imposition, so we can use all results of \Cref{app:Young}. In particular, this means that $f$ is inclusion-reinforcing. Further, given a set of rankings $Z\subseteq \mathcal{R}(X)$, we let $W(Z)=\{x\in X\colon \exists{\rhd}\in Z\colon t(\rhd)=x\}$ denote the set of candidates that are first-ranked by some ranking in $Z$. We will next show that $f$ satisfies inclusion-reinforcement for the set of top-ranked candidates. 

\begin{lemma}\label{lem:tir}
    It holds for all profiles $R,R'\in\mathcal{R}^*$ with $N_R\cap N_{R'}=\emptyset$ and $C_R=C_{R'}=X$ that $W(f(R))\cap W(f(R'))\subseteq W(f(R+R'))$.
\end{lemma}
\begin{proof}
    Fix a candidate $x\in X$ and two voter-disjoint profiles $R, R'\in\mathcal{R}^*$ such that $x\in W(f(R))\cap W(f(R'))$. Further, let $\rhd\in f(R)$ and $\rhd'\in f(R')$ denote the corresponding rankings that top-rank $x$. We need to show that there is a ranking $\rhd''\in f(R+R')$ that also top-ranks $x$. First, if ${\rhd}={\rhd'}$, this follows directly since \Cref{lem:increinforcement} shows that $f$ satisfies inclusion-reinforcement. Hence, assume that ${\rhd}\neq {\rhd'}$. In this case, we let $R^*$ denote the profile where every ranking ${\succ}\in\mathcal{R}(X)$ is reported once. By anonymity and neutrality, we have that $f(R^*)=\mathcal{R}(X)$. This means that $f(R+\lambda R^*)=f(R)$ for every $\lambda\in\mathbb{N}$ by quasi-reinforcement. 

    Next, since $f$ is faithful and quasi-reinforcing, there is a profile $\hat R$ over $X\setminus \{x\}$ such that $f(\hat R)=\{\rhd'|_{X\setminus \{x\}}\}$. Further, let $\hat\lambda\in\mathbb{N}$ be an integer such that the number of voters in $\hat\lambda \hat R$ is a multiple of $(k-1)!$. That is, there is $\lambda\in\mathbb{N}$ such that $\lambda (k-1)!=\hat\lambda |N_{\hat R}|$. By quasi-reinforcement, it holds that $f(\hat \lambda\hat R)=\{\rhd'|_{X\setminus \{x\}}\}$. 
    Lastly, let $\hat R^*$ denote the following profile on $X$: first, for every candidate $y\in X\setminus \{x\}$, each ranking that top-ranks $y$ is reported by $\lambda$ voters. Secondly, we add $\lambda (k-1)!$ voters that top-rank $x$ and order the remaining candidates as in $\hat \lambda \hat R$. 
    We claim that $f(\hat R^*|_{X\setminus \{x\}})=\{\rhd'|_{X\setminus \{x\}}\}$. To see this, let $R^y$ denote the profile where every ranking ${\succ}\in \mathcal{R}(X)$ that top-ranks $y$ is reported once. It holds that $\hat R^*|_{X\setminus \{x\}} = \hat\lambda\hat R+\lambda\sum_{y\in X\setminus \{x\}} R^y|_{X\setminus \{x\}}$. 
    Further, in $\lambda \sum_{y\in X\setminus \{x\}} R^y|_{X\setminus \{x\}}$, each ranking ${\succ}\in\mathcal{R}(X\setminus \{x\})$ is reported by the same number of voters. By anonymity and neutrality, we hence conclude that $f(\lambda\sum_{y\in X\setminus \{x\}} R^y|_{X\setminus \{x\}})=\mathcal{R}(X\setminus \{x\})$. In turn, quasi-reinforcement implies that $f(\hat R^*|_{X\setminus \{x\}})=f(\hat\lambda\hat R|_{X\setminus \{x\}})=\{\rhd'|_{X\setminus \{x\}}\}$.

    Finally, by continuity, there is $\lambda'\in\mathbb{N}$ such that $f(R|_{X\setminus \{x\}}+\lambda'\hat R^*|_{X\setminus \{x\}})=\{\rhd'|_{X\setminus \{x\}}\}$. Further, we note that $R+\lambda'\hat R^*$ only differs from $R+\lambda' \cdot\lambda R^*$ in the rankings of the voters in $\lambda'\hat R^*$ that top-rank $x$. 
    Since these voters top-rank $x$ in both $R+\lambda'\hat R^*$ and $R+\lambda' \cdot\lambda R^*$ and $f(R+\lambda' \cdot\lambda R^*)=f(R)$ contains a ranking that top-ranks $x$, prefix-stability shows that there must also be a ranking $\hat\rhd$ that top-ranks $x$ in $f(R+\lambda'\hat R^*)$. In turn, top IIA requires that $\hat \rhd|_{X\setminus \{x\}}\in f((R+\lambda'\hat R^*)|_{X\setminus \{x\}})$. This means $\hat\rhd|_{X\setminus \{x\}}={\rhd'|_{X\setminus \{x\}}}$. We thus conclude that ${\hat\rhd}={\rhd'}$ and ${\rhd'}\in f(R+\lambda'\hat R^*)$. 
    
    Next, by inclusion-reinforcement, it follows that $\rhd'\in f(R+R'+\lambda'\hat R^*)$. By prefix-stability, it further follows that there is a ranking $\rhd''\in f(R+R'+\lambda'\cdot\lambda R^*)$ that top-ranks $x$ because such a ranking is in $f(R+R'+\lambda'\hat R^*)$ and we derive $R+R'+\lambda'\cdot\lambda R^*$ from $R+R'+\lambda'\hat R^*$ by only reordering the preferences of voters below $x$. Lastly, by quasi-reinforcement, it holds that $f(R+R'+\lambda'\cdot\lambda R^*)=f(R+R')$ because $f(\lambda'\cdot\lambda R^*)=\mathcal{R}(X)$. Thus, there is a ranking $\rhd''\in f(R+R')$ that top-ranks $x$.
\end{proof}

Next, since $f$ satisfies all premises of \Cref{app:Young}, we can apply the hyperplane framework to $f$. In particular, we recall that we can represent profiles as vectors $v\in\mathbb{N}^{k!}_0\setminus\{0\}$ such $v_i$ states how often the ranking $\succ_i$ is reported in $R$. The vector corresponding to a profile $R$ is typically denoted by $v(R)$. Then, we have shown the following insights: 
\begin{enumerate}[label=(\arabic*)]
    \item There is a function $\hat g:\mathbb{Q}^{k!}\rightarrow\mathcal{F}(\mathcal{R}(X))$ that is neutral, quasi-reinforcing, inclusion-reinforcing and satisfies that $f(R)=\hat g(v(R))$ for all profiles $R$ over $X$. 
    \item This function induces the sets $D_\rhd=\{v\in\mathbb{Q}^{k!}\colon \rhd\in \hat g(v)\}$ for all $\rhd\in \mathcal{R}(X)$. Further, the closure of these sets with respect to $\mathbb{R}^{k!}$ is denoted by $\bar D_{\rhd}$. These sets are convex, symmetric to each other (i.e., $\tau(v)\in \bar D_{\tau(\rhd)}$ for every permutation $\tau:X\rightarrow X$ and vector $v\in \bar D_{\rhd}$) and satisfy that $\bigcup_{\rhd\in\mathcal{R}(X)}\bar D_{\rhd}=\mathbb{R}^{k!}$.  
    \item For any two distinct rankings $\rhd,\rhd'\in\mathcal{R}(X)$, there is a non-zero vector $u^{\rhd,\rhd'}\in\mathbb{R}^{k!}$ such that $vu^{\rhd,\rhd'}\geq 0$ for all $v\in\bar D_{\rhd}$ and $vu^{\rhd,\rhd'}\leq 0$ for all $v\in \bar D_{\rhd'}$. Further, it holds for every ranking $\rhd\in\mathcal{R}(X)$ that $\bar D_{\rhd}=\{v\in\mathbb{R}^{k!}\colon \forall \rhd'\in\mathcal{R}(X)\setminus \{\rhd\}\colon vu^{\rhd,\rhd'}\geq 0\}$.
\end{enumerate}

We will next aim to replicate these results for the top-ranked candidates in the rankings chosen by $\hat g$. Specifically, for every $x\in X$, we let $D_x=\{v\in\mathbb{Q}^{k!}\colon x\in W(\hat g(v))\}$. Since \Cref{lem:tir} extends to $\hat g$, the sets $D_x$ are $\mathbb{Q}$-convex. This means that the closures of these sets, denoted by $\bar D_x$, are convex. Further, it holds by definition that $D_x=\bigcup_{\rhd\in\mathcal{R}(X)\colon t(\rhd)=x} D_{\rhd}$. Since this is a finite union, we have also that $\bar D_x=\bigcup_{\rhd\in\mathcal{R}(X)\colon t(\rhd)=x} \bar D_{\rhd}$. This means that $\bigcup_{x\in X} \bar D_x=\mathbb{R}^{k!}$. We will next show that, for any two candidates $x,y\in X$, there is a non-zero vector $u^{x,y}\in\mathbb{R}^{k!}$ such that $vu^{x,y}\geq 0$ for all $v\in \bar D_{x}$ and $vu^{x,y}\leq 0$ for all $v\in \bar D_{y}$. 

\begin{lemma}\label{lem:candidatehyperplane}
    For all distinct candidates $x,y\in X$, there is a non-zero vector $u^{x,y}\in\mathbb{R}^{k!}$ such that $vu^{x,y}\geq 0$ for all $v\in \bar D_{x}$ and $vu^{x,y}\leq 0$ for all $v\in \bar D_{y}$.
\end{lemma}
\begin{proof}
    Fix two candidates $x,y\in X$. By our previous discussion, the sets $\bar D_{x}$ and $\bar D_y$ are convex. Hence, we aim to show that the intersection of their interior, $I=\text{int }\bar D_x\cap \text{int }\bar D_y$, is empty, because this allows us to use the separating hyperplane theorem for convex sets. To this end, we first note that $\text{int } \bar D_x\neq\emptyset$ and $\text{int }\bar D_y\neq\emptyset$. The reason for this is that $\bar D_{x}=\bigcup_{\rhd\in \mathcal{R}(X)\colon t(\rhd)=x} \bar D_\rhd$ and $\bar D_{y}=\bigcup_{\rhd\in \mathcal{R}(X)\colon t(\rhd)=y} \bar D_\rhd$, and all sets $\bar D_\rhd$ have non-empty interior.

    Now, assume for contradiction that $I\neq \emptyset$. Since $\text{int }\bar D_x$ and $\text{int }\bar D_y$ are convex and open sets, the same holds for~$I$. Because $I\subseteq\bar D_x =\bigcup_{\rhd\in \mathcal{R}(X)\colon t(\rhd)=x}\bar D_{\rhd}$, it holds that $I\cap \bar D_{\rhd}\neq\emptyset$ for some ranking $\rhd\in\mathcal{R}(X)$ that top-ranks $x$. Moreover, since $I$ is open and thus fully dimensional, there must be a ranking $\rhd\in\mathcal{R}(X)$ that top-ranks $x$ such that $\text{int } (I\cap \bar D_{\rhd})\neq\emptyset$. Otherwise, $I$ would be the union of a finite number of boundary sets and could thus not be open (as it would not even be fully dimensional). Similarly, we have that $\text{int } (I\cap \bar D_{\rhd})\subseteq \bar D_y=\bigcup_{\rhd'\in \mathcal{R}(X)\colon t(\rhd')=y}\bar D_{\rhd'}$ because $I$ is a subset of $\bar D_y$. Since $\text{int } (I\cap \bar D_{\rhd})$ is an open set, we can again find a ranking $\rhd'\in\mathcal{R}(X)$ such that $t(\rhd')=y$ and $\text{int } (I\cap \bar D_{\rhd}\cap\bar D_{\rhd'})\neq \emptyset$. However, this means that $\text{int } \bar D_{\rhd}\cap \text{int } \bar D_{\rhd'}\neq \emptyset$ as we have found a common subset of the two. This contradicts the central insight of the proof of \Cref{lem:hyperplanes}, where we showed that $\text{int } \bar D_{\rhd}\cap \text{int } \bar D_{\rhd'}= \emptyset$ for all distinct $\rhd,\rhd'\in\mathcal{R}(X)$. Thus, our assumption that $I\neq \emptyset$ must have been wrong. 

    Now, by the separating hyperplane theorem for convex sets, there is a non-zero vector $u^{x,y}$ and a constant $c\in\mathbb{R}$ such that $vu^{x,y}>c$ if $v\in \text{int }\bar D_x$ and $vu^{x,y}<c$ if $v\in \text{int }\bar D_y$. By using the same arguments as for \Cref{lem:hyperplanes}, this implies that $vu^{x,y}\geq 0$ if $v\in \bar D_x$ and and $vu^{x,y}\leq 0$ if $v\in \bar D_y$. 
\end{proof}

We will infer from the hyperplanes $u^{x,y}$ a score representation that defines when a candidate can be top-ranked in a ranking chosen by $f$. We note that the proof of the subsequent lemma closely follows the work of \citet{Youn75a}. Since we subsequently only consider our fixed agenda $X$, we omit the second parameter of the score function $s$. Further, we note that the score function that we derive in the next paragraph is not yet guaranteed to be monotone decreasing.

\begin{lemma}\label{lem:scoringrepSeqPL}
    There is a score function $s:\{1,\dots, k\}\!\rightarrow \mathbb{R}$ such that $x\in W(f(R))$ if and only if $x\in \arg\max_{y\in X} s(R,y)$ for all profiles $R$ with $C_R=X$ and candidates $x\in X$.
\end{lemma}
\begin{proof}
    Let $u^{x,y}$ denote the vectors derived in \Cref{lem:candidatehyperplane} for all distinct $x,y\in X$. We will prove this lemma in multiple steps. First, we will show that there is a bivariate score function $\hat s:\{1,\dots, k\}\times\{1,\dots,k\}\rightarrow \mathbb{R}$ such that \emph{(i)} $\hat s(i,j)\neq 0$ for at least one pair of distinct indices $i,j\in \{1,\dots, k\}$, \emph{(ii)} $\hat s(i,j)=-\hat s(j,i)$ for all distinct indices $i,j\in \{1,\dots, k\}$, and \emph{(iii)} for all distinct $x,y\in X$ and vectors $v\in\mathbb{R}^{k!}$, it holds that $\sum_{i=1}^{k!} v_i \hat s(r({\succ_i},x), r({\succ_i}, y))\geq 0$ if $v\in \bar D_x$ and $\sum_{i=1}^{k!} v_i \hat s(r({\succ_i},x), r({\succ_i}, y))\leq 0$ if $v\in \bar D_y$. The existence of $\hat s$ effectively follows from the symmetry of the sets $\bar D_x$. Next, we infer from $\hat s$ a non-constant score function $s:\{1,\dots,k\}\rightarrow \mathbb{R}$ and show for all $x,y\in X$ and $v\in \mathbb{R}^{k!}$ that $\sum_{i=1}^{k!} v_is(r({\succ_i},x))\geq \sum_{i=1}^{k!} v_i s(r({\succ_i},y))$ if $v\in \bar D_x$ and $\sum_{i=1}^{k!} v_i  s(r({\succ_i},x))\leq \sum_{i=1}^{k!} v_i s(r({\succ_i},y))$ if $v\in \bar D_y$. Based on these insights, we prove the lemma in the last step.\medskip

    \textbf{Step 1:} First, we will show that there is a function $\hat s:\{1,\dots,k\}\times\{1,\dots,k\}\rightarrow \mathbb{R}$ such that \emph{(i)} $\hat s(i,j)\neq 0$ for at least one pair of distinct indices $i,j\in \{1,\dots, k\}$, \emph{(ii)} $\hat s(i,j)=-\hat s(j,i)$ for all distinct indices $i,j\in \{1,\dots, k\}$, and \emph{(iii)} for all distinct $x,y\in X$ and vectors $v\in\mathbb{R}^{k!}$, it holds that $\sum_{i=1}^{k!} v_i\hat s(r({\succ_i},x), r({\succ_i},y))\geq 0$ if $v\in \bar D_x$ and $\sum_{i=1}^{k!} v_i \hat s(r({\succ_i},x), r({\succ_i},y))\leq 0$ if $v\in \bar D_y$. The main observation for this is that the sets $\bar D_x$ are symmetric to each other. In more detail, for every permutation $\tau:X\rightarrow X$, it holds that $\tau(v)\in \bar D_{\tau(x)}$ if $v\in \bar D_x$. To see this, we recall that $v\in \bar D_x$ implies that $v\in \bar D_{\rhd}$ for some ranking $\rhd$ that top-ranks $x$. Now, the sets $\bar D_\rhd$ are symmetric to each other as $\hat g$ is neutral. This means that $\tau(v)\in \bar D_{\tau(\rhd)}$. Since $\tau(\rhd)$ top-ranks $\tau(x)$, this shows that $\tau(v)\in \bar D_{\tau(x)}$. 

    Now, we fix two candidates $x,y\in X$ and consider the non-zero vector $u^{x,y}$ given by \Cref{lem:candidatehyperplane}. In particular, this vector satisfies that $vu^{x,y}\geq 0$ for all $v\in \bar D_x$, $vu^{x,y}>0$ for all $v\in \text{int }\bar D_x$, $vu^{x,y}\leq 0$ for all $v\in \bar D_y$, and $vu^{x,y}<0$ for all $v\in \text{int } \bar D_y$. We claim that, for every permutation $\tau:X\rightarrow X$, the vector $\tau(u^{x,y})$ satisfies that $v\tau(u^{x,y})\geq 0$ for all $v\in \bar D_{\tau(x)}$ and $v\tau(u^{x,y})\leq 0$ for all $v\in \bar D_{\tau(y)}$. To see this, fix such a permutation $\tau$ and let $v\in \bar D_{\tau(x)}$. By the symmetry of our sets, this means that $\tau^{-1}(v)\in \bar D_x$, where $\tau^{-1}$ is the inverse permutation of $\tau$. By definition of $u^{x,y}$, this means that $\tau^{-1}(v)u^{x,y}\geq 0$. Since the scalar product is invariant under permuting both vectors, it holds that $v\tau(u^{x,y})=\tau^{-1}(v)u^{x,y}$. By combining these insights, we derive that $v\tau(u^{x,y})\geq 0$ for all $v\in \bar D_{\tau(x)}$ and a symmetric argument shows that $v\tau(u^{x,y})\leq 0$ for all $v\in \bar D_{\tau(y)}$. Further, analogous reasoning also shows that $v\tau(u^{x,y})>0$ for all $v\in \text{int }\bar D_{\tau(x)}$ and $v\tau(u^{x,y})<0$ for all $v\in \text{int }\bar D_{\tau(y)}$.

    Next, we let $\mathcal{T}$ denote the set of permutations on $X$ with $\tau(x)=x$ and $\tau(y)=y$. Further, we define $\hat u^{x,y}=\sum_{\tau\in\mathcal{T}} \tau(u^{x,y})$. By the definition of $\mathcal{T}$ and our previous insights, it holds for all $\tau\in\mathcal{T}$ that $v\tau(u^{x,y})\geq 0$ for all $v\in \bar D_{x}$, $v\tau(u^{x,y})\leq 0$ for all $v\in \bar D_{y}$, and $v\tau(u^{x,y})>0$ for all $v\in \text{int } \bar D_{x}$. This implies that $v\hat u^{x,y}\geq 0$ for all $v\in \bar D_{x}$, $v\hat u^{x,y}\leq 0$ for all $v\in \bar D_{y}$, and $v\hat u^{x,y}> 0$ for all $v\in \text{int }\bar D_{x}$. Put differently, $\hat u^{x,y}$ is a non-zero vector that separates $\bar D_x$ from $\bar D_y$. Moreover, it holds by definition that $\hat u^{x,y}_\succ=\hat u^{x,y}_{\tau(\succ)}$ for all $\tau\in\mathcal{T}$.
    
    Next, let $\tilde \tau$ be the permutation with $\tilde\tau(x)=y$, $
    \tilde \tau(y)=x$, and $\tilde \tau(z)=z$ for all $z\in X\setminus \{x,y\}$. The vector $\tilde\tau(\hat u^{x,y})$ satisfies that $v\tilde\tau(\hat u^{x,y})\geq 0$ for all $v\in \bar D_y$, $v\tilde\tau(\hat u^{x,y})
    \leq 0$ for all $v\in \bar D_x$, and $v\tilde\tau(\hat u^{x,y})
    < 0$ for all $v\in\text{int } \bar D_x$. This implies for the vector $\tilde u^{x,y}=\hat u^{x,y}-\tilde\tau(\hat u^{x,y})$ that $v\tilde u^{x,y}\geq 0$ for all $v\in \bar D_x$, $v\tilde u^{x,y}
    \leq 0$ for all $v\in \bar D_y$, and $v\tilde u^{x,y}
    > 0$ for all $v\in\text{int } \bar D_x$. Hence, $\tilde u^{x,y}$ is again a non-zero vector separating $\bar D_x$ from $\bar D_y$. Moreover, this vector preserves that $\tilde u^{x,y}_\succ=\tilde u^{x,y}_{\tau(\succ)}$ for all $\tau\in\mathcal{T}$ and additionally satisfies that $\tilde\tau(\tilde u^{x,y})=\tilde \tau(\hat u^{x,y}-\tilde\tau(\hat u^{x,y}))=\tilde\tau(\hat u^{x,y})-\hat u^{x,y}=-\tilde u^{x,y}$. In particular, this means that $\tilde  u^{x,y}_{i}=\tilde\tau(\tilde  u^{x,y})_{j}=-\tilde u^{x,y}_j$ for all $i,j\in \{1,\dots, k!\}$ such that ${\succ_i}=\tilde\tau(\succ_j)$.

    We next claim that the vector $\tilde u^{x,y}$ induces a bivariate score function $\hat s\colon \{1,\dots, k\}\times \{1,\dots, k\}\rightarrow \mathbb{R}$ that satisfies our requirements for $x,y$. In more detail, for all distinct $i,j$, we define $\hat s$ by $\hat s(i,j)=\tilde u^{x,y}_\ell$, where $\ell$ is an arbitrary index such that $r(\succ_\ell, x)=i$ and $r(\succ_\ell, y)=j$. Moreover, we set $\hat s(i,i)=0$ for all $i\in \{1,\dots, k\}$ and note that these entries will not matter. Now, we will first prove that the choice of the ranking $\succ_\ell$ does not matter. To this end, we observe that, for any two rankings $\succ_\ell,{\succ_{\ell'}}\in\mathcal{R}(X)$ with $r(\succ_\ell,x)=r({\succ_{\ell'}},x)=i$ and $r({\succ_\ell},y)=r({\succ_{\ell'}},y)=j$, there is a permutation $\tau$ with $\tau(x)=x$ and $\tau(y)=y$ such that $\tau(\succ_\ell)={\succ_{\ell'}}$. This means that $\tilde u^{x,y}_\ell = \tilde u^{x,y}_{\ell'}$ by our previous analysis. Put differently, this shows that $\tilde u^{x,y}_\ell=\hat s(r(\succ_\ell,x), r(\succ_\ell, y))$ for all $\ell\in \{1,\dots, k!\}$. Thus, $\hat s$ is not always $0$ since $\tilde u^{x,y}$ is a non-zero vector. Lastly, we note for all $\ell\in \{1,\dots, k!\}$ that $\hat s(r({\succ_\ell},x), r({\succ_\ell},y))=\tilde u^{x,y}_\ell=-\tilde u^{x,y}_{\tilde \tau(\ell)}=-\hat s(r(\tilde\tau({\succ_\ell}),x), r(\tilde\tau({\succ_\ell}), y))=- \hat s(r({\succ_\ell}, y), r({\succ_\ell},  x))$. This proves that $\hat s(i,j)=-\hat s(j,i)$ for all distinct $i,j\in \{1,\dots, k\}$. Hence, $\hat s$ satisfies Conditions \emph{(i)} and \emph{(ii)}.
    
    Finally, we need to show for all candidates $w,z\in X$ that $\sum_{i=1}^{k!} v_i\hat s(r({\succ_i}, w), r({\succ_i}, z))\geq 0$ for all $v\in \bar D_w$ and $\sum_{i=1}^{k!} v_i \hat s(r({\succ_i}, w), r({\succ_i}, z))\leq 0$ for all $v\in\bar D_z$. To ease notation, let $\hat s(v,w,z)=\sum_{i=1}^{k!} v_i \hat s(r({\succ_i}, w), r({\succ_i}, z))$ for all $v\in\mathbb{R}^{k!}$ and $w,z\in X$. Now, let $\tau:X\rightarrow X$ denote a permutation such that $\tau(x)=w$ and $\tau(y)=z$, and let $v\in\bar D_w$. This means that $\tau^{-1}(v)\in \bar D_x$, so $\hat s(\tau^{-1}(v), x,y)\geq 0$. Further, for every ranking ${\succ}\in\mathcal{R}(X)$, it holds that $r(\tau^{-1}({\succ}), x)=r({\succ}, w)$ and $r(\tau^{-1}(\succ), y)=r(\succ, z)$. This means that $\hat s(r(\tau^{-1}(\succ), x), r(\tau^{-1}(\succ), y))=\hat s(r(\succ, w), r(\succ, z))$ for all ${\succ}\in\mathcal{R}(X)$. Thus, we conclude that $\hat s(\tau^{-1}(v),x,y)=\hat s(v, w,z)$. Lastly, if $v\in \ \bar D_w$, then $\tau^{-1}(v)\in \bar D_x$ and so $\hat s(v, w,z)=\hat s(\tau^{-1}(v),x,y)\geq 0$. A symmetric argument between $z$ and $y$ also shows that $\hat s(v,w,z)\leq 0$ if $v\in\bar D_z$. Consequently, $\hat s$ satisfies all properties required by this step.
    \medskip

    \textbf{Step 2:} We will next show that there is a non-constant score function $s:\{1,\dots, |X|\}\rightarrow \mathbb{R}$ such that, for all $x,y\in X$ and $v\in \mathbb{R}^{k!}$, it holds $\sum_{i=1}^{k!} v_i s(r({\succ_i}, x))\geq \sum_{i=1}^{k!} v_i s(r({\succ_i}, y))$ if $v\in \bar D_x$ and $\sum_{i=1}^{k!} v_i s(r({\succ_i}, x))\leq\sum_{i=1}^{k!} v_i s(r({\succ_i}, y))$ if $v\in \bar D_y$. We recall that $\hat s(v,x,y)=\sum_{i=1}^{k!} v_i \hat s(r(\succ_i,x), r(\succ_i,y))$ for all candidates $x,y\in X$ and $v\in\mathbb{R}^{k!}$. 
    For defining $s$, we show that $\hat s(r_1, r_2)+\hat s(r_2,r_3)=\hat s(r_1,r_3)$ for all ranks $r_1, r_2, r_3\in \{1,\dots, k\}$. To this end, we need to construct several auxiliary profiles. 
    
    First, consider the profile $R^1$ that consists of a single voter reporting a ranking ${\succ}\in\mathcal{R}(X)$ where $x$ is top-ranked. By faithfulness, we have that $f(R^1)=\{{\succ}\}$, so $v(R^1)\in \bar D_x$. Moreover, we claim that $\hat s(r({\succ}, x), r({\succ}, y))>0$ for all $y\in X\setminus \{x\}$. Assume for contradiction that this is not true. Since $v(R^1)\in \bar D_x$, it holds that $\hat s(r({\succ}, x), r({\succ}, y))\geq 0$ for all $y\in X\setminus \{x\}$ by the analysis of Step 1. Hence, there is a candidate $y\in X\setminus \{x\}$ with $\hat s(r({\succ}, x), r({\succ}, y))=0$. Now, let $v\in\mathbb{N}^{k!}_{0}\setminus \{0\}$ denote a vector such that $\hat s(v,x,y)<0$. Such a vector must exist since $\bar D_y$ is a fully dimensional cone that is closed under addition with the all-$1$ vector $v^*$ given by $v^*_i=1$ for all $i\in \{1,\dots, k!\}$. Let $R^2$ be a profile such that $v(R^2)=v$. This means that $f(R^2)$ does not contain a ranking that top-ranks $x$ because this would entail that $\hat s(v,x,y)\geq 0$. Next, by continuity, there is $\lambda\in\mathbb{N}$ such that $f(\lambda R^1+R^2)\subseteq f(R^1)$ and thus $v(\lambda R^1+R^2)\in \bar D_x$. However, for every $\lambda$, it holds that $\hat s(v(\lambda R^1+R^2), x,y)=\hat s(v(R^2),x,y)<0$ because $\hat s(v(R^1),x,y)=0$. This contradicts the definition of $\hat s$ and thus proves that $\hat s(r({\succ}, x), r({\succ}, y))>0$ for all $y\in X\setminus \{x\}$.

    Now, let $R^x$ denote the profile where every ranking ${\succ}\in\mathcal{R}(X)$ that top-ranks $x$ is reported once. By the previous discussion, we have that $\hat s(r({\succ}, x), r({\succ}, y))>0$ for each ranking $\succ$ in $R^x$ and candidate $y\in X\setminus \{x\}$, so $\hat s(v(R^x), x,y)>0$ for all $y\in X\setminus \{x\}$. On the other hand, it holds that $\hat s(v(R^x), y,z)=0$ for all $y,z\in X\setminus \{x\}$ since the profile is symmetric regarding $y$ and $z$. That is, for each ranking $\succ$ in $R^x$, there is also the ranking that swapped the position of $y$ and $z$ in $R^x$. Since $\hat s(i,j)=-\hat s(j,i)$ for all $i,j\in \{1,\dots, k\}$, this implies our claim. 

    Finally, fix three alternatives $x,y,z$ and let $R^*$ denote the profile consisting of $R^x$, $R^y$, and $R^z$. By our previous observation, it holds for all $w\in X\setminus \{x,y,z\}$ that $\hat s(v(R^*), x,w)=\hat s(v(R^x),x,w)+\hat s(v(R^y),x,w)+\hat s(v(R^z),x,w)>0$, so $f$ can only top-rank $x$, $y$, or $z$. Further, we note that $x$, $y$, and $z$ are symmetric in $R^*$, so anonymity and neutrality require that if $f(R^*)$ contains a ranking that top-ranks a candidate in $\{x,y,z\}$, it must also contain rankings that top-rank the other two candidates. This means that $v(R^*)\in \bar D_x\cap \bar D_y\cap \bar D_z$, so $\hat s(v(R^*),x,y)=\hat s(v(R^*),y,z)=\hat s(v(R^*),x,z)=0$. 

    Now, assume for contradiction that there are three indices $r_1,r_2,r_3$ such that $\hat s(r_1,r_2)+\hat s(r_2,r_3)\neq \hat s(r_1,r_3)$. Let $R$ be a profile on $3$ voters such that $r(\succ_1,x)=r(\succ_2,y)=r(\succ_3,z)=r_1$, $r(\succ_1,y)=r(\succ_2,z)=r(\succ_3,x)=r_2$, and $r(\succ_1,z)=r(\succ_2,x)=r(\succ_3,y)=r_3$. It holds that $\hat s(v(R), x, y)=\hat s(v(R), y,z)=\hat s(v(R), z,x)=\hat s(r_1,r_2)+\hat s(r_2,r_3)+\hat s(r_3,r_1)=\hat s(r_1,r_2)+\hat s(r_2,r_3)-\hat s(r_1,r_3)\neq 0$. This proves that $v(R)\not\in D_w$ for $w\in \{x,y,z\}$. Finally, let $\lambda\in\mathbb{N}$ such that $\hat s(\lambda v(R^*)+v(R),x,w)>0$ for all $w\not\in \{x,y,z\}$. Hence, $\lambda v(R^*)+v(R)\not\in \bar D_w$ for all $w\in X\setminus \{x,y,z\}$. On the other hand, $\hat s(\lambda v(R^*)+v(R),x,y)=\hat s(v(R),x,y)$, $\hat s(\lambda v(R^*)+v(R),y,z)=\hat s(v(R),y,z)$, and $\hat s(\lambda v(R^*)+v(R),z,x)=\hat s(v(R),z,x)$, so we also have that $\lambda v(R^*)+v(R)\not\in \bar D_w$ for $w\in \{x,y,z\}$. However, this means that $\lambda v(R^*)+v(R)\not\in \bar D_w$ for all $w\in X$, which implies that  $f(\lambda R^*+R)=\emptyset$. This contradicts the definition of an SPF, so our assumption that $\hat s(r_1,r_2)+\hat s(r_2,r_3)\neq \hat s(r_1,r_3)$ must have been wrong. 

    Based on the insight of Step 2, we now define the score function $s$ by $s(i)=\hat s(i,k)$ for all $i\in \{1,\dots, k-1\}$ and $s(k)=0$. By our previous insight, it holds for all $i,j\in \{1,\dots, k-1\}$ with $i\neq j$, that $\hat s(i,j)=\hat s(i,k)+\hat s(k,j)=\hat s(i,k)-\hat s(j,k)=s(i)-s(j)$. Further, if $j=k$, then $\hat s(i,j)=s(i)=s(i)-s(j)$ by definition, and an analogous argument holds if $i=k$. Therefore, we conclude that $\hat s(v,x,y)\geq 0$ if and only if $\sum_{i=1}^{k!} v_i (s(r({\succ_i}, x))-s(r({\succ_i}, y)))\geq 0$ for all vectors $v\in\mathbb{R}^{k!}$ and candidates $x,y\in X$. Moreover, since $\hat s(i,j)=0$ is not true for all $i,j\in \{1,\dots,k\}$, $s$ is not constant. This proves our claim. 
    \medskip

    \textbf{Step 3:} We are now ready to prove this lemma. To this end, let $s$ be the score function defined in Step 2 and let $s(R,x)=\sum_{i\in N_R} s(r(\succ_i, x))$ for every profile $R$ with $C_R=X$ and candidate $x\in X$. Further, we denote by $f_s$ the social choice function given by $f_s(R)=\arg\max_{x\in X} s(R,x)$. We will show that $W(f(R))=f_s(R)$ for all profiles $R$ with $C_R=X$, which proves the lemma. To this end, we first note that for every profile $R$ with $x\in W(f(R))$, it holds that $v(R)\in \bar D_x$. By Step 2, this means that $s(R,x)\geq s(R,y)$ for all $y\in X\setminus \{x\}$. Hence, $x\in f_s(R)$. This proves that $W(f(R))\subseteq f_s(R)$ for all profiles $R$ over $X$. 

    For the converse set inclusion, assume for contradiction that there is a profile $R$ and a candidate $x$ such that $x\in f_s(R)\setminus W(f(R))$. Let $R^x$ be the profile where every ranking ${\succ}\in\mathcal{R}(X)$ that top-ranks $x$ is reported once. In Step 2, we have shown that $\hat s(v(R^x),x,y)>0$ for all $y\in X\setminus \{x\}$, which means that $\arg\max_{y\in X} s(R^x,y)=\{x\}$. By continuity, there must be $\lambda$ such that $f(\lambda R+R^x)\subseteq f(R)$, which means also that $W(f(\lambda R+R^x))\subseteq W(f(R))$. On the other hand, it holds that $W(f(\lambda R+R^x))\subseteq f_s(\lambda R+R^x)=\{x\}$. The final equation here follows since $x$ uniquely maximizes $s(R^x,\cdot)$ and it maximizes $s(R,\cdot)$, possibly among other candidates. However, this contradicts that $W(f(\lambda R+R^x))\subseteq W(f(R))$ because $x\not\in W(f(R))$. This contradiction shows that $f_s(R)\subseteq W(f(R))$ for all profiles $R\in\mathcal{R}^*$ with $C_R=X$, which completes the proof of this lemma.
\end{proof}

Based on \Cref{lem:scoringrepSeqPL}, we now prove our characterization of Sequential Plurality.

\SeqPL*
\begin{proof}
    Since we have shown in the main body that Sequential Plurality satisfies all our conditions, we focus here on the converse. Hence, suppose that $f$ satisfies all axioms listed in the theorem. To show that $f$ is Sequential Plurality, we proceed inductively over the size of the considered agenda. First, if $|X|=2$, it follows from anonymity, neutrality, quasi-reinforcement, and faithfulness that $f$ is Sequential Plurality. In more detail, let $X=\{x,y\}$ and define $n_{xy}(R)$ (resp. $n_{yx}(R)$) as the number of voters that prefer $x$ to $y$ (resp. $y$ to $x$) in $R$. By anonymity and neutrality, it holds that $f(R)=\{xy, yx\}$ for all profiles $R$ with $C_R=\{x,y\}$ and $n_{xy}(R)=n_{yx}(R)$. Further, if $n_{xy}(R)>n_{yx}(R)$, we can decompose $R$ into a profile $R^1$ where all voters prefer $x$ to $y$, and a profile $R^2$ with $n_{xy}(R^2)=n_{yx}(R^2)$. By our previous insight, we have that $f(R^2)=\{xy,yx\}$. Further, faithfulness and quasi-reinforcement require that $f(R^1)=\{xy\}$. Hence, $f(R)=f(R^1+R^2)=\{xy\}$ by quasi-reinforcement, so $f$ also agrees with sequential Plurality in this case. This concludes the induction basis. 

    Next, fix an agenda $X$ with $|X|\geq 3$ and suppose that $f(R)=f_\mathtt{SeqPL}(R)$ for all profiles $R$ with $C_R\subsetneq  X$. By \Cref{lem:scoringrepSeqPL}, there is a score function $s$ such that $W(f(R))=\arg\max_{x\in X} \sum_{i\in N_R} s(r(\succ_i,x))$ for all profiles $R$ with $C_R=X$. We will show that $s$ is equivalent to the Plurality score function $s_\mathtt{PL}$ given by $s_\mathtt{PL}(1)=1$ and $s_\mathtt{PL}(i)=0$ for all $i\in \{2,\dots,k\}$. To this end, we first note that $s(1)>s(j)$ for all $j\in \{2,\dots, |X|\}$. In more detail, if $s(1) \leq s(j)$ for some $j\in\{2,\dots, |X|\}$, then faithfulness would be violated because $W(f(R))\neq \{x\}$ for the profile that consists of one input ranking ${\succ}\in\mathcal{R}(X)$ that top-ranks $x$. Now, let $R^x$ be the profile where every ranking on $X$ that top-ranks $x$ is reported once. It holds that $\sum_{i\in N_{R^x}} s(r(\succ_i,x))>\sum_{i\in N_{R^x}} s(r({\succ_i},y))$ for all $y\in X\setminus \{x\}$ because $x$ is top-ranked by every voter. Further, by the symmetry of the profile, $\sum_{i\in N_{R^x}} s(r({\succ_i},y))=\sum_{i\in N_{R^x}} s(r({\succ_i},z))$ for all $y,z\in X\setminus \{x\}$. Next let $\hat R=R^x+R^y$ be the profile that concatenates two of these profiles for distinct candidates $x,y\in X$. It is easy to see that $W(f(\hat R))=\arg\max_{z\in X} \sum_{i\in N_{\hat R}} s(r(\succ_i,z))=\{x,y\}$. 

    Now, assume for contradiction that there are two ranks $r_1,r_2\in \{2,\dots, |X|\}$ such that $s(r_1)\neq s(r_2)$. Without loss of generality, we assume that $s(r_1)<s(r_2)$. Since $\hat R$ contains every ranking that top-ranks $x$, there is a voter who prefers $x$ the most and puts $y$ at rank $r_1$. Let $\hat R'$ be the profile where this voter moves $y$ to position $r_2$. This means that $\sum_{i\in N_{\hat R'}} s(r(\succ_i,y))>\sum_{i\in N_{\hat R}} s(r(\succ_i,y))$, but $\sum_{i\in N_{\hat R'}} s(r(\succ_i,x))=\sum_{i\in N_{\hat R}} s(r(\succ_i,x))$. Thus, $x\not\in W(f(\hat R'))$ anymore. However, prefix-stability requires that such a ranking is chosen, because $x$ was a prefix in a chosen ranking and the voter only changes her preferences below $x$. This is the desired contradiction, proving that $s(r_1)=s(r_2)$ for all $r_1,r_2\in \{2,\dots, |X|\}$. Finally, since $f$ is invariant under additive shifts to $s$, this means we can assume that $s(2)=\dots =s(|X|)=0$. Moreover, since $s(1)>s(2)$ and $f$ is invariant under multiplying $s$ with a positive scalar, we can further assume that $s(1)=1$. This means that $s$ is the Plurality score function. 

    So far, we have that $W(f(R))= W(f_\mathtt{SeqPL}(R))$ for all profiles $R$ with $C_R=X$. By top IIA, it holds for every $\rhd \in f(R)$ that $\rhd|_{X\setminus\{t(\rhd)\}}\in f(R|_{X\setminus\{t(\rhd)\}})$. Further, by our induction hypothesis, $f(R|_{X\setminus\{t(\rhd)\}})=f_{\mathtt{SeqPL}}(R|_{X\setminus\{t(\rhd)\}})$ for all profiles $R$ with $C_R=X$ and rankings $\rhd\in f(R)$. This means that $f(R)\subseteq f_\mathtt{SeqPL}(R)$ for all profiles $R$ on $X$. Finally, assume that this is a strict inclusion for some profile $R$ with $C_R=X$, so there is a ranking $\rhd\in f_\mathtt{SeqPL}(R)\setminus f(R)$. Let $R'$ be a profile where a single voter reports $\rhd$. By faithfulness, $f(R')=\{\rhd\}$. Since Sequential Plurality satisfies quasi-reinforcement, we have that $f_\mathtt{SeqPL}(\lambda R+R')=\{\rhd\}$ for all $\lambda\in\mathbb{N}$. Further, because $f$ always picks a non-empty subset of sequential Plurality, this means that $f(\lambda R+R')=\{\rhd\}$ for all $\lambda\in\mathbb{N}$. However, this contradicts the continuity of $f$, which postulates that there is $\lambda \in\mathbb{N}$ such that $f(\lambda R+R')\subseteq f(R)$ and thus $\rhd\not\in f(\lambda R+R')$. This is the desired contradiction, so $f(R)=f_\mathtt{SeqPL}(R)$ for all $R$ with $C_R=X$. This completes the induction step and thus proves the theorem.
\end{proof}

\subsection{Proof of \Cref{thm:IR}}\label{app:IR}

In this section, we turn to our characterization of Instant Runoff, denoted by $f_\mathtt{IR}$. Since we have shown that Instant Runoff satisfies all axioms listed in \Cref{thm:IR}, we focus on the converse and let $f$ denote an SPF that satisfies standardness, quasi-reinforcement, bottom IIA, and minority protection. 
For showing that $f$ is Instant Runoff, we first prove that $f$ is non-imposing, which allows us to use the insights of \Cref{app:Young}. We recall here that $s_\mathit{PL}(R,x)=|\{i\in N_R\colon r(\succ_i,x)=1\}|$ denotes the Plurality score of a candidate $x$ in a profile $R$. 

\begin{lemma}\label{lem:IRnonimposition}
    $f$ is non-imposing.
\end{lemma}
\begin{proof}
    Fix an agenda $X=\{x_1,\dots,x_k\}\in\mathcal{F}(C)$ and a ranking ${\rhd}=x_k\dots x_1\in\mathcal{R}(X)$. We will construct a profile~$R$ with $C_R=X$ such that $f(R)=\{\rhd\}$. To this end, let ${\succ^*}=x_1\dots x_k$ be the ranking that sorts the candidates in $X$ exactly inverse to $\rhd$. Further, let $R$ denote a profile on $k!-1$ voters where every ranking in $\mathcal{R}(X)\setminus \{\succ^*\}$ is reported once. Lastly, let $X_i=\{x_i,\dots, x_k\}$ for all $i\in \{1,\dots, k\}$. 
    We will inductively show that $f(R|_{X_i})=\{x_k\dots x_i\}$ for all $i\in \{1,\dots, k\}$. This proves our lemma when $i=1$.  
    
    First, the base case $i=k$ is trivial since there is only a single candidate and thus only single ranking. Next, we inductively assume that our statement holds for some $i\in \{2,\dots, k\}$ and aim to show that $f(R|_{X_{i-1}})=\{x_k\dots x_{i-1}\}$. To this end, let $R^*$ denote the profile where every ranking in $\mathcal{R}(X)$ is reported by one voter. By the symmetry of $R^*$, it follows that each candidate $x\in X_{i-1}$ is top-ranked by the same number of voters. This holds even when restricting $R^*$ to $X_{i-1}$, i.e., $s_\mathit{PL}(R^*|_{X_{i-1}}, x)=\frac{k!}{|X_{i-1}|}$ for all $x\in X_{i-1}$. Further, $R$ arises from $R^*$ by deleting the voter reporting $\succ^*$. Since $t({\succ^*}|_{X_{i-1}})=x_{i-1}$, this means that $s_{\mathit{PL}}(R|_{X_{i-1}},x)=\frac{k!}{|X_{i-1}|}$ for all $x\in X_{i-1}\setminus \{x_{i-1}\}$ and $s_{\mathit{PL}}(R|_{X_{i-1}},x_{i-1})=\frac{k!}{|X_{i-1}|}-1$. Because $\frac{k!}{|X_{i-1}|}>\frac{k!-1}{|X_{i-1}|}=\frac{|N_R|}{|X_{i-1}|}$, minority protection requires that no candidate $x\in X_{i-1}\setminus \{x_{i-1}\}$ is bottom-ranked by a ranking in $f(R|_{X_{i-1}})$. Put differently, ${\rhd}\in f(R|_{X_{i-1}})$ implies that $\rhd$ bottom-ranks $x_{i-1}$. Next, bottom IIA requires that, if ${\rhd}\in f(R|_{X_{i-1}})$, then $\rhd|_{X_{i-1}\setminus \{b(\rhd)\}} \in f(R|_{X_{i-1}\setminus \{b(\rhd)\}})$. By the induction hypothesis and the fact that $b(\rhd)=x_{i-1}$, we know that $f(R|_{X_{i-1}\setminus \{b(\rhd)\}})=f(R|_{X_i})=\{x_k\dots x_i\}$. Hence, we derive that $f(R|_{X_{i-1}})=\{x_k\dots x_{i-1}\}$, which proves the induction step.
\end{proof}

Based on \Cref{lem:IRnonimposition}, we can now invoke the results from \Cref{app:Young} as $f$ satisfies all necessary properties. To recall these results, we fix an agenda $X\in\mathcal{F}(C)$ with $|X|\geq 2$, denote by $\succ_1,\dots, \succ_{|X|!}$ the rankings in $\mathcal{R}(X)$, and let $v(R)$ be the vector such that $v_i$ states how often the ranking ${\succ_i}\in\mathcal{R}(X)$ is reported in $R$. Then, the following claims are true
\begin{enumerate}[label=(\arabic*)]
    \item For every ranking ${\rhd}\in\mathcal{R}(X)$, there is a convex set $\bar D_{\rhd}\subseteq \mathbb{R}^{|X|!}$ such that $\{R\in\mathcal{R}^*\colon {\rhd}\in f(R)\}=\{R\in\mathcal{R}^*\colon v(R)\in \bar D_{\rhd}\}$. 
    \item For every two distinct rankings $\rhd,\rhd'\in\mathcal{R}(X)$, there are non-zero vectors $u^{\rhd,\rhd'}\in\mathbb{R}^{|X|!}$ such that $vu^{\rhd,\rhd'}\geq 0$ for all $v\in \bar D_{\rhd}$ and $vu^{\rhd,\rhd'}\leq 0$ for all $v\in \bar D_{\rhd'}$.
    \item For every ranking ${\rhd}\in\mathcal{R}(X)$, it holds that $\bar D_{\rhd}=\{v\in\mathbb{R}^{|X|!}\colon \forall \rhd'\in\mathcal{R}(X)\setminus \{\rhd\}\colon vu^{\rhd,\rhd'}\geq 0\}$.  
\end{enumerate}

We emphasize that the sets $\bar D_{\rhd}$ and vectors $u^{\rhd,\rhd'}$ for different agendas have different dimensions and are defined with respect to different input rankings. Thus, it is not immediately possible to compare two such sets. To address this issue, we define a projection for vectors from higher-dimensional spaces to lower-dimensional ones. In more detail, fix two agendas $X,Y\in\mathcal{F}(C)$ with $Y\subseteq X$, and let $\succ_1,\dots, \succ_{|X|!}$ and $\succ_1',\dots, \succ_{|Y|!}'$ denote the corresponding enumerations of all rankings in $\mathcal{R}(X)$ and $\mathcal{R}(Y)$, respectively. Given a vector $v\in \mathbb{R}^{|X|!}$, we define by $v^{X\rightarrow Y}$ the vector in $\mathbb{R}^{|Y|!}$ such that $v^{X\rightarrow Y}_i =\sum_{j\in\{1,\dots, |X|!\}\colon {\succ_j}|_Y={\succ_i'}} v_j$. To make this definition more intuitive, we consider a profile $R$ over the candidates in $X$ with corresponding vector $v=v(R)$. Then, it holds that $v^{X\rightarrow Y}=v(R|_Y)$, i.e., our operation simply maps a profile to the restricted set of input rankings.

In the following, we will analyze the vectors $u^{\rhd,\rhd'}$ for rankings on a given agenda $X$ in depth. To this end, we will first discuss an alternative representation of the sets $\bar D_{\rhd}$ for $\rhd\in\mathcal{R}(X)$. In particular, while \Cref{lem:repD} shows that $\bar D_{\rhd}=\{v\in\mathbb{R}^{|X|!}\colon \forall \rhd'\in\mathcal{R}(X)\setminus \{\rhd\}\colon vu^{\rhd,\rhd'}\geq 0\}$, not all vectors $u^{\rhd,\rhd'}$ will be necessary to define $\bar D_{\rhd}$. To see this, we recall that, by bottom IIA, $\rhd\in f(R)$ implies that $\rhd|_{C_R\setminus \{b(\rhd)\}}\in f(R|_{C_R\setminus \{b(\rhd)\}})$. As we will show, this means that if $v\in \bar D_{\rhd}$, then $v^{X\rightarrow \top(\rhd,|X|-1)}\in \bar D_{\prefix(\rhd, |X|-1)}$. This insight can be used to remove some vectors $u^{\rhd,\rhd'}$ from the hyperplane representation of $\bar D_{\rhd}$. 

To make this more formal, we say two ranking $\rhd,\rhd'\in\mathcal{R}(X)$ are \emph{prefix-consistent} if $\top(\rhd, \ell)= \top(\rhd',\ell)$ implies $\prefix(\rhd,\ell)=\prefix(\rhd',\ell)$ for all $\ell\in \{2,\dots, |X|-1\}$. Put differently, for two rankings to be prefix-consistent, it is not possible that both rankings put all candidates in a set $Y$ (with $2\leq |Y|\leq |X|-1$) ahead of all candidates in $X\setminus Y$ but disagree on the order of the candidates in $Y$. For example, the rankings $x_2x_4x_1x_3$ and $x_2x_4x_3x_1$ are prefix-consistent, whereas $x_2x_4x_1x_3$ and $x_4x_2x_1x_3$ are not. 
For notational convenience, given a ranking $\rhd$ in $\mathcal{R}(X)$, we denote by $PC(\rhd)=\{\rhd'\in\mathcal{R}(X)\setminus \{\rhd\}\colon \text{$\rhd$ and $\rhd'$ are prefix-consistent}\}$ the set of rankings that are prefix-consistent with $\rhd$.
Based on this notation, we will derive an alternative description of $\bar D_{\rhd}$.

\begin{lemma}\label{lem:repDfancy}
    For every agenda $X\in\mathcal{F}(C)$ with $k=|X|\geq 3$ and ranking $\rhd\in\mathcal{R}(X)$, it holds that 
    \begin{align*}
        \bar D_{\rhd}=\{&v\in \mathbb{R}^{k!}\colon \forall \rhd'\in PC(\rhd)\colon vu^{\rhd,\rhd'}\geq 0\text{ and } \\
        &\forall \ell\in \{2,\dots, k-1\}\colon v^{X\rightarrow \top(\rhd,\ell)}\in\bar D_{\prefix(\rhd,\ell)}\}.
    \end{align*}
\end{lemma}
\begin{proof}
    Fix an agenda $X\in\mathcal{F}(C)$ with $|X|\geq 3$, let $k=|X|$, and consider a ranking $\rhd\in\mathcal{R}(X)$. Further, for easier notation, we let $S=\{v\in \mathbb{R}^{k!}\colon \forall \rhd'\in PC(\rhd)\colon vu^{\rhd,\rhd'}\geq 0\text{ and } 
        \forall \ell\in \{2,\dots, k-1\}\colon v^{X\rightarrow \top(\rhd,\ell)}\in\bar D_{\prefix(\rhd,\ell)}\}$. Our goal is to show that $\bar D_{\rhd}=S$.
        
    The key idea of this lemma is that $v\in \bar D_{\rhd}$ implies that $v^{X\rightarrow \top(\rhd, \ell)}\in \bar D_{\prefix(\rhd, \ell)}$ for every integer $\ell\in \{2,\dots, k-1\}$, and vector $v\in \mathbb{R}^{k!}$. To see this, let $\hat g_X$ and $\hat g_{\top(\rhd, \ell)}$ denote the extension of $f$ defined in \Cref{lem:domainextension} for the agendas $X$ and $\top(\rhd, \ell)$. Further, let $\hat v\in\mathbb{R}^{k!}$ denote the vector with $\hat v_i=1$ for all $i\in \{1,\dots, k!\}$. For every vector $v\in\mathbb{Q}^{k!}$, there are scalars $\lambda\in\mathbb{N}$ and $\eta\in\mathbb{N}_0$ such that $\lambda v +\eta \hat v\in\mathbb{N}_0^{k!}\setminus \{0\}$. Moreover, it holds that $\hat g_X(v)=\hat g_X(\lambda v+\eta \hat v)$ by construction. Next, since $\lambda v +\eta \hat v\in\mathbb{N}_0^{k!}\setminus \{0\}$, there is a profile $R$ such that $C_R=X$ and $v(R)=\lambda v +\eta \hat v$. By \Cref{lem:domainextension}, this means that $\hat g(v)=\hat g(\lambda v+\eta \hat v)=f(R)$. Hence, if ${\rhd}\in \hat g(v)$, then $\rhd\in f(R)$. In turn, by applying bottom IIA $k-\ell$ times, it follows that $\prefix(\rhd, \ell)\in f(R|_{\top(\rhd,\ell)})$. Because $v(R|_{\top(\rhd,\ell)})=(\lambda v+\eta \hat v)^{X\rightarrow \top(\rhd,\ell)}$, this implies that $\prefix(\rhd, \ell)\in \hat g_{\top(\rhd,\ell)}((\lambda v+\eta \hat v)^{X\rightarrow \top(\rhd,\ell)})$. Finally, we note that $(\lambda v+\eta \hat v)^{X\rightarrow \top(\rhd,\ell)}=\lambda v^{X\rightarrow \top(\rhd,\ell)} + \eta \hat v^{X\rightarrow \top(\rhd,\ell)}$. Since $\hat v^{X\rightarrow \top(\rhd,\ell)}$ takes the same value at every entry, it holds that $\hat g_{\top(\rhd,\ell)}(v^{X\rightarrow \top(\rhd,\ell)})=\hat g_{\top(\rhd,\ell)}(\lambda v^{X\rightarrow \top(\rhd,\ell)} + \eta \hat v^{X\rightarrow \top(\rhd,\ell)})$. Thus, $\rhd\in \hat g_{X}(v)$ implies that $\prefix(\rhd,\ell)\in \hat g_{\top(\rhd,\ell)}(v^{X\rightarrow \top(\rhd,\ell)})$. This means that, if $v\in D_{\rhd}$, then $v^{X\rightarrow \top(\rhd,\ell)}\in D_{\prefix(\rhd,\ell)}$. Finally, our claim follows since this insight is preserved when taking the closure.

    Now, let $v\in\bar D_{\rhd}$. By our discussion so far, this means $v^{X\rightarrow \top(\rhd,\ell)}\in\bar D_{\prefix(\rhd,\ell)}$ for all $\ell\in \{2,\dots, k-1\}$. Further, \Cref{lem:repD} shows that $vu^{\rhd,\rhd'}\geq 0$ for all $\rhd'\in\mathcal{R}(X)\setminus\{\rhd\}$. This means that $v\in S$ and thus $\bar D_{\rhd}\subseteq S$. 

    For the other set inclusion, we will show that the interior of $S$ is a subset of $\bar D_{\rhd}$. We hence observe that $\text{int } S\neq \emptyset$ because $\bar D_{\rhd}\subseteq S$ and $\text{int }\bar D_{\rhd}\neq \emptyset$ (see \Cref{app:Young}). 
    Now, let $v\in \text{int }S$ and assume for contradiction that $v\not\in \bar D_{\rhd}$. Because $\bigcup_{\rhd'\in\mathcal{R}(X)} \bar D_{\rhd'}=\mathbb{R}^{k!}$, there is a ranking $\rhd^*\in \mathcal{R}(X)$ such that $v\in \bar D_{\rhd^*}$. Further, $\rhd^*\not\in PC(\rhd)$ because $v\in \text{int }S$ implies that $vu^{\rhd,\rhd'}>0$ for all rankings $\rhd'\in PC(\rhd)$. Hence, $\rhd^*$ is not prefix-consistent with $\rhd$, so there is an integer $\ell\in \{2,\dots, k-1\}$ such that $\top(\rhd,\ell)=\top(\rhd^*,\ell)$ but $\prefix(\rhd,\ell)\neq\prefix(\rhd^*,\ell)$. Just as for $\bar D_{\rhd}$, $v\in \bar D_{\rhd^*}$ implies that $v^{X\rightarrow \top(\rhd^*,\ell)} \in \bar D_{\prefix(\rhd^*,\ell)}$. However, since $v\in \text{int S}$, it must also hold that $v^{X\rightarrow \top(\rhd,\ell)}\in \text{int } \bar D_{\prefix(\rhd,\ell)}$. Using this insight in combination with \Cref{lem:repD}, we derive that $v^{X\rightarrow\top(\rhd,\ell)}u^{\prefix(\rhd,\ell), \prefix(\rhd^*,\ell)}>0$. However, this contradicts that $v^{X\rightarrow\top(\rhd,\ell)}\in \bar D_{\prefix(\rhd^*,\ell)}$. Hence, we conclude that $\text{int } S\subseteq \bar D_{\rhd}$ and therefore also $S\subseteq \bar D_{\rhd}$. 
\end{proof}

Motivated by \Cref{lem:repDfancy}, we next aim to understand the vectors $u^{\rhd,\rhd'}$ for prefix-consistent rankings $\rhd,\rhd'$. For this, it will be helpful to have profiles where two arbitrary prefix-consistent rankings are chosen. Indeed, such profiles immediately give constraints on the corresponding vector $u^{\rhd,\rhd'}$. As an intermediate step for this, we will analyze the outcome of $f$ for profiles where each candidate in the considered agenda is top-ranked by the same number of voters. In particular, we will show that, in such profiles, every candidate in the agenda must be bottom-ranked by some output ranking. 

\begin{lemma}\label{lem:equaltops}
    Let $R\in\mathcal{R}^*$ be a profile such that $s_\mathit{PL}(R,x)=s_\mathit{PL}(R,y)$ for all $x,y\in C_R$. For every candidate $x\in C_R$, there is a ranking $\rhd\in f(R)$ such that $b({\rhd})=x$.
\end{lemma}
\begin{proof}
    Let $R$ denote a profile that satisfies the conditions of the lemma. We assume for contradiction that there is an candidate $x\in C_R$ such that no ranking in $f(R)$ bottom-ranks~$x$. In this case, let $R'$ denote a profile with $|C_R|-1$ voters and $C_{R'}=C_R$ such that, for each candidate $y\in C_R\setminus \{x\}$, there is one voter $i$ who top-ranks $y$. By continuity, there is $\lambda\in\mathbb{N}$ such that $f(\lambda R + R')\subseteq f(R)$. However, for every $\lambda\in\mathbb{N}$ and $y\in C_R\setminus \{x\}$, it holds that $s_\mathit{PL}(\lambda R+ R', y)=\lambda \cdot s_\mathit{PL}(R,y) +1>\frac{|C_R|\cdot \lambda \cdot s_\mathit{PL}(R,y)+|C_R|-1}{|C_R|}=\frac{|N_{\lambda R+R'}|}{|C_R|}$. Hence, minority protection requires that no candidate $y\in C_R\setminus \{x\}$ is bottom-ranked by a ranking in $f(\lambda R+R')$. Or, conversely, each ranking in $f(\lambda R+R')$ has to bottom-rank $x$. However, this contradicts that $f(\lambda R+R')\subseteq f(R)$ because no ranking in $f(R)$ bottom-ranks $x$. This is the desired contradiction, which proves the lemma.  
\end{proof}

We note that \Cref{lem:equaltops} makes no assumption on the order of the lower ranked candidates in the profile. Moreover, this lemma, together with minority protection, implies that $f$ is Instant Runoff for agendas of size $2$. In more detail, minority protection immediately postulates that $f(R)=\{xy\}$ for every profile $R$ with $C_R=\{x,y\}$ where more than half of the voters prefer $x$ to $y$. Further, in the case of a majority tie between $x$ and $y$, \Cref{lem:equaltops} implies that each candidate needs to be bottom-ranked in one output ranking, so $f(R)=\{xy,yx\}$. 

Motivated by this insight, we fix an agenda $X\in\mathcal{F}(C)$ with $|X|\geq 3$ and inductively assume that $f$ is Instant Runoff for every profile $R$ with $C_R\subsetneq X$. Moreover, let $k=|X|$. For showing that $f$ also coincides with Instant Runoff for the agenda $X$, we will investigate prefix-consistent rankings in more depth. Specifically, we will show that, for any two prefix-consistent rankings $\rhd,\rhd'\in\mathcal{R}(X)$, there is a profile $R$ such that both of these rankings are chosen and no other chosen ranking bottom-ranks the same candidate as $\rhd$ or $\rhd'$. For the subsequent lemma, we note that prefix-consistent rankings must have a distinct bottom-ranked candidate; otherwise, prefix-consistency for a prefix of size $|X|-1$ cannot be satisfied by two distinct rankings.

\begin{lemma}\label{lem:herewego}
    Suppose that $f(R)=f_\mathtt{IR}(R)$ for every profile $R$ with $C_R\subsetneq X$. For all prefix-consistent rankings $\rhd,\rhd'\in\mathcal{R}(X)$, there is a profile $R\in\mathcal{R}^*$ with $C_R=X$ such that 
    \begin{enumerate}[label=(\arabic*)]
        \item $\rhd\in f(R)$ and $b(\rhd)\neq b(\rhd'')$ for all $ {\rhd''}\in f(R)\setminus \{\rhd\}$,
        \item $\rhd'\in f(R)$ and $b(\rhd')\neq b(\rhd'')$ for all $ {\rhd''}\in f(R)\setminus \{\rhd'\}$,
        \item $s_\mathit{PL}(R,x)=s_\mathit{PL}(R,y)$ for all $x,y\in X$. 
    \end{enumerate}
\end{lemma}
\begin{proof}
    Fix two rankings $\rhd,\rhd'\in\mathcal{R}(X)$ that are prefix-consistent. For easier notation, we let $\rhd=x_k\dots x_1$ and $\rhd'=y_k\dots y_1$. Now, let $\hat R$ denote the profile where every ranking in $\mathcal{R}(X)$ is reported by three voters. We split $\hat R$ into three voter-disjoint profiles $R^1, R^2, R^3$ such that each ranking in $\mathcal{R}(X)$ is reported once in each of these profiles. 
    We will derive our final profile $R$ by modifying $\hat R$ as follows: 
    \begin{itemize}
        \item In $R^1$, we replace the ranking $x_1x_{2}\dots x_k$ with $x_1x_{k}\dots x_2$ and the ranking $y_1 y_2\dots y_k$ with $y_1 y_k\dots y_2$. Note that prefix-consistency requires that $x_1\neq y_1$, so the two modified rankings are distinct from each other.
        \item For each $\ell\in \{2,\dots, k-2\}$, let $B_\ell^\rhd$ denote the set of rankings $\succ$ such that \emph{(i)} $\top({\succ},\ell)=\{x_1,\dots, x_\ell\}$, \emph{(ii)} $\top({\succ},\ell')\neq\{x_1,\dots, x_{\ell'}\}$ for all $\ell'\in \{2,\dots \ell-1\}$, and \emph{(iii)} ${\succ}|_{\{x_{\ell+1},\dots, x_k\}}=x_{\ell+1}\dots x_k$. For all $\ell\in \{2,\dots, k-2\}$, we replace in $R^2$ every ranking ${\succ}\in B_\ell^\rhd$ with the ranking ${\succ'}\in \mathcal{R}(X)$ such that $\prefix({\succ'},\ell)=\prefix({\succ},\ell)$ and 
        ${\succ'}|_{\{x_{\ell+1},\dots, x_{k}\}}=x_k\dots x_{\ell+1}$. Less formally, $\succ'$ is derived from $\succ$ by reversing the suffix $x_{\ell+1}\dots x_k$ to $x_k\dots x_{\ell+1}$.
        \item Just as for $R^2$, we let $B_\ell^{\rhd'}$ denote set of the rankings $\succ$ such that \emph{(i)} $\top({\succ},\ell)=\{y_1,\dots , y_\ell\}$, \emph{(ii)} $\top({\succ},\ell')\neq\{y_1,\dots , y_{\ell'}\}$ for all $\ell'\in \{2,\dots \ell-1\}$, and \emph{(iii)} ${\succ}|_{\{y_{\ell+1},\dots, y_k\}}=y_{\ell+1}\dots y_k$. For each $\ell\in \{2,\dots, k-2\}$, we replace in $R^3$ every ranking ${\succ}\in B_\ell^{\rhd'}$ with the ranking ${\succ'}\in \mathcal{R}(X)$ such that $\prefix({\succ'},\ell)=\prefix({\succ},\ell)$ and ${\succ'}|_{\{y_{\ell+1},\dots, y_{k}\}}=y_k\dots y_{\ell+1}$. Less formally, $\succ'$ is derived from $\succ$ by reversing the suffix $y_{\ell+1}\dots y_k$ to $y_k\dots y_{\ell+1}$.
    \end{itemize}

    To illustrate these changes, let $\rhd=abcde$. First, in $R^1$, we replace the ranking $edcba$ with the ranking $eabcd$. Further, in $R^2$, we replace $edcba$ with $edabc$ and $decba$ with $deabc$ (due to $B^\rhd_2)$, and $cdeba$ with $cdeab$, $cedba$ with $cedab$, $dceba$ with $dceab$, and $ecdba$ with $ecdab$ (due to $B^{\rhd}_3$). Analogous modifications are performed for the second ranking $\rhd'$. 

    By the construction of $R$, we do not change the top-ranked candidate of any input ranking in $\hat R$. Hence, every candidate is top-ranked by $3(k-1)!$ voters in $R$, which means that our profile satisfies Condition (3). By \Cref{lem:equaltops}, this also implies that, for each candidate $x\in X$, there is a ranking ${\rhd}\in f(R)$ that bottom-ranks $x$. Let ${\blacktriangleright}\in f(R)$ be a ranking that bottom-ranks $x_1$. We aim to show that ${\blacktriangleright}={\rhd}$, which proves that is the only ranking in $f(R)$ that bottom-ranks $x_1$. To this end, we note that, by bottom IIA, we have that ${\blacktriangleright}|_{X\setminus \{x_1\}}\in f(R|_{X\setminus \{x_1\}})$. Further, by our induction hypothesis, $f$ is Instant Runoff for every strict subset of $X$, so $f(R|_{X\setminus \{x_1\}})=f_\texttt{IR}(R|_{X\setminus \{x_1\}})$. Hence, it suffices to show that $f_\texttt{IR}(R|_{X\setminus \{x_1\}})=\{x_k\dots x_2\}$. 

    For this, let $X_i=\{x_i,\dots x_k\}$ for all $i\in \{2,\dots,k-1\}$. We will show that, for each $i\in \{2,\dots, k-1\}$, candidate $x_i$ is top-ranked by the fewest voters in $R|_{X_i}$. This implies our claim because instant runoff always eliminates the candidate that is top-ranked by the fewest voters. Now, recall that we derived $R$ from $\hat R$. Further, every candidate is top-ranked by the same number of voters in $\hat R|_{X_i}$, because, after deleting a candidate from a profile where each ranking is reported once, we simply get several copies of the profile where each ranking over the remaining candidates is reported once. Hence, it suffices to analyze how our changes to $\hat R$ modify the Plurality scores of the candidates to understand which candidate will be deleted in $R|_{X_i}$. For this, we fix a round $X_i$ and let $y^+$ and $y^-$ denote 
the top-ranked and bottom-ranked candidates in $\rhd'|_{X_i}$, respectively. Then, we make the following observations when comparing $\hat R|_{X_i}$ and $R|_{X_i}$. 
    \begin{enumerate}[label=(\arabic*)]
        \item In $R^1$, we replace ${\succ_1}=x_1\dots x_k$ with ${\bar\succ_1}=x_1 x_k\dots x_2$ and ${\succ_2}=y_1\dots y_k$ with $\bar\succ_2 = y_1 y_k\dots y_2$. Hence, the best candidate in ${\succ_1}|_{X_i}$ is $x_i$ and best one in ${\bar\succ_1}|_{X_i}$ is $x_k$. Further, if $y_1\in X_i$, the best candidate in both ${\succ_2}|_{X_i}$ and ${\bar \succ_2}|_{X_i}$ is $y_1$. Otherwise, the highest ranked candidates in ${\succ_2}|_{X_i}$ is $y^-$ and the highest ranked one in ${\bar\succ_2}|_{X_i}$ is $y^+$.
        \item In $R^2$, for each $\ell\in\{2,\dots, k-2\}$, we replace each ranking ${\succ}\in B_\ell^\rhd$ with the ranking $\succ'$ that reverses the order of the suffix $x_{\ell+1}\dots x_k$. For all $\ell\geq i$ and ${\succ}\in B^\rhd_\ell$, it holds that $X\setminus X_i\subsetneq \top({\succ},\ell)$ because $X\setminus X_i=\{x_1,\dots, x_{i-1}\}$. Since $\succ$ and its replacement $\succ'$ agree on the order of the candidates in $\top({\succ},\ell)$, this means that ${\succ}|_{X_i}$ and ${\succ'}|_{X_i}$ top-rank the same candidate. 
        On the other hand, for all $\ell<i$ and ${\succ}\in B_\ell^\rhd$, it holds that $\top({\succ},\ell)\subseteq X\setminus X_i$. Thus, in ${\succ'}|_{X_i}$, $x_k$ is top-ranked as all higher-ranked candidates were deleted. By contrast, the top-ranked candidate in ${\succ}|_{X_i}$ is $x_i$ since ${\succ}|_{\{x_{\ell+1},\dots,x_k\}}=x_{\ell+1}\dots x_k$.         
        \item Finally, in $R^3$, for each $\ell\in \{2,\dots, k-2\}$, we replace each ranking ${\succ}\in B_\ell^{\rhd'}$ with the ranking $\succ'$ that reverses the order of the suffix $y_{\ell+1}\dots y_k$. In particular, this means that ${{\succ}|_{\top({\succ},\ell)}}={{\succ'}|_{\top({\succ'},\ell)}}$. Thus, if $\{y_1,\dots, y_\ell\}\not\subseteq X\setminus X_i$, the rankings ${\succ}|_{X_i}$ and ${\succ'}|_{X_i}$ agree on the top-ranked candidate. On the other hand, if $\{y_1,\dots, y_\ell\} \subseteq X\setminus X_i$, we delete the common prefix of $\succ$ and $\succ'$. Since ${\succ}|_{\{y_{\ell+1},\dots, y_k\}}=y_{\ell+1}\dots y_k$ and ${\succ'}|_{\{y_{\ell+1},\dots, y_k\}}=y_{k}\dots y_{\ell+1}$, this means that $y^-$ is top-ranked by ${\succ}|_{X_i}$ and $y^+$ by ${\succ'}|_{X_i}$. 
    \end{enumerate}

    It remains to count how much we increase and decrease the Plurality scores of particular candidates. First, if $i=2$ and thus $X_i=\{x_2,\dots, x_k\}$, it holds that $y_1\in X_i$ since $y_1\neq x_1$. Thus, in $R^1$, we only increase the score of $x_k$ by $1$ and decrease the score of $x_2$ by $1$. Further, since we only modify rankings in the sets $B_\ell^\rhd$ and $B_\ell^{\rhd'}$ with $\ell\geq 2$ in $R^2$ and $R^3$, respectively, we cannot delete the full prefix. Hence, all modifications made in these profiles do not affect the Plurality scores of the candidates. This proves that $x_2$ indeed minimizes the Plurality score in $R|_{X_2}$. 

    Next, for $i\geq 3$, we have again that, in $R^1$, we increase the Plurality score of $x_k$ by $1$ and decrease the Plurality score of $x_i$ by $1$. Moreover, possibly, we increase the score of $y^+$ by $1$ and decrease the score of $y^-$ by $1$. Next, in $R^2$, for each ${\ell}\in \{2\dots, i-1\}$, the rankings ${\succ}\in B^\rhd_\ell$ decrease the score of $x_i$ by $1$ and increase the score of $x_k$ by $1$. To count how many rankings we modified, we observe that, if $\top({\succ},\ell)=\{x_1,\dots, x_\ell\}$ and ${\succ}|_{\{x_{\ell+1},\dots,x_k\}}=x_{\ell+1}\dots x_k$ for some ranking $\succ$ and integer $\ell\geq 2$, $\succ$ must be in $B_j^\rhd$ for $j\leq \ell$. Moreover, because each ranking in $B_\ell^\rhd$ orders the candidates $x_{\ell+1},\dots, x_k$ by their index, it holds that ${\succ}\not\in B_j^\rhd$ for any $j\leq \ell$ if $\top({\succ},\ell)\neq \{x_1,\dots,x_\ell\}$ or ${\succ}|_{\{x_{\ell+1},\dots, x_k\}} \neq x_{\ell+1}\dots x_k$. These two insights imply that $\bigcup_{j\in \{2,\dots,i-1\}} B_j^\rhd$ is the set of rankings $\succ$ with $\top({\succ},i-1)=\{x_1,\dots,x_{i-1}\}$ and ${\succ}|_{\{x_{i},\dots x_k\}}=x_{i}\dots x_k$. Since the sets $B_j^\rhd$ are disjoint by definition, we increase the score of $x_k$ by $(i-1)!$ in $R^2$ and decrease the score of $x_i$ by $(i-1)!$.

    Finally, we turn to $R^3$. First, if $\top(\rhd,k-i+1)=X_i=\top(\rhd',k-i+1)$, it must hold that $x_\ell=y_\ell$ for all $\ell\in \{i,\dots, k\}$ because $\rhd$ and $\rhd'$ are prefix-consistent. In particular, this implies that $y^-=y_i=x_i$ and $y^+=y_k=x_k$. Hence, any modifications of the score in $R^3$ only further decrease the score of $x_i$ and further increase the score of $x_k$. Since $x_i$ is the only candidate whose score was reduced, this shows that it has the minimal Plurality score in this case. 
    
    Next, assume that $X_i\neq \top(\rhd',k-i+1)$. Equivalently, this means that $\{x_1,\dots, x_{i-1}\}\neq \{y_1,\dots, y_{i-1}\}$. By our analysis in (3), it holds for all ${\succ}\in B^{\rhd'}_\ell$ with $\ell\geq i$ that our modifications in $R^3$ do not affect the best candidate in ${\succ}|_{X_i}$. Further, for each ranking in ${\succ}\in B^{\rhd'}_{i-1}$, we have that $\top({\succ}, i-1)=\{y_1,\dots, y_{i-1}\}$. Since at least one of these candidates is in $X_i$, these rankings contribute to the Plurality score of the same candidates in $\hat R|_{X_i}$ and $R|_{X_i}$. Thus, only the rankings in $B_\ell^{\rhd'}$ with $\ell\in \{2\dots, i-2\}$ can affect the Plurality score. If $i=3$, this means that the modifications in $R^3$ do not affect any Plurality scores, so $x_i$ is top-ranked by the fewest voters. On the other hand, if $i\geq 4$, we increase the Plurality score of $y^+$ by at most $(i-2)!$ and decrease the Plurality score of $y^-$ by at most $(i-2)!$. In the worst case (if $x_i=y^+$), this means that we decrease the Plurality score of $x_i$ by at least $1+(i-1)!-(1+(i-2)!)=(i-2)(i-2)!$. By contrast, we decrease the score of $y^-$ by at most $1+(i-2)!< (i-2)(i-2)!$ if $i\geq 4$. Hence, $x_i$ has the lowest Plurality score in $R|_{X_i}$.
    
    By our analysis, we conclude now that, for all $i\in \{2,\dots, {k-1}\}$, $x_i$ uniquely minimizes the Plurality score in $R|_{X_i}$, so $f_{\mathtt{IR}}(R|_{X\setminus \{x_1\}})=\{x_k\dots x_2\}$. This means that the only ranking in $f(R)$ that bottom-ranks $x_1$ is $\rhd$, thus proving Condition (1). Further, we note that the construction of $R$ is completely symmetric for $\rhd$ and $\rhd'$, so an analogous argument as for $\rhd$ shows Condition (2). 
\end{proof}

Based on \Cref{lem:herewego}, we will now analyze the vector $u^{\rhd,\rhd'}$ that separates two prefix-consistent rankings $\rhd,\rhd'\in\mathcal{R}(X)$. To ease notation, we will write $u^{\rhd,\rhd'}_\succ$ to mean the index of $u^{\rhd,\rhd'}$ corresponding to the ranking $\succ$. Specifically, we will next show that $u^{\rhd,\rhd'}$ only depends on the top-ranked candidate of the input rankings.

\begin{lemma}\label{lem:topsonly}
    Fix two prefix-consistent rankings $\rhd,{\rhd'}\in\mathcal{R}(X)$ and let $u^{\rhd,\rhd'}$ denote a non-zero vector such that $vu^{\rhd,\rhd'}\geq 0$ for all $v\in \bar D_\rhd$ and $vu^{\rhd,\rhd'}\leq 0$ for all $v\in \bar D_{\rhd'}$. It holds for all ${\succ},{\succ'}\in\mathcal{R}(X)$ with $t({\succ})=t({\succ'})$ that $u^{\rhd,\rhd'}_{\succ}=u^{\rhd,\rhd'}_{\succ'}$.
\end{lemma}
\begin{proof}
    Fix two prefix-consistent rankings $\rhd,\rhd'\in\mathcal{R}(X)$ and let $x$ and $y$ be the bottom-ranked candidates of these rankings. Further, let $u^{\rhd,\rhd'}$ be a non-zero vector that separates $\bar D_{\rhd}$ from $\bar D_{\rhd'}$, and let $R$ the profile given by \Cref{lem:herewego}. In particular, this means that each candidate $z\in X$ has the same Plurality score $s_\mathit{PL}(R,z)$, $\rhd$ is the only ranking in $f(R)$ that bottom-ranks $x$, and $\rhd'$ is the only ranking in $f(R)$ that bottom-ranks $y$. Next, by quasi-reinforcement and continuity, there is a value $\lambda$ such that $f(\lambda R+R')\subseteq f(R) $ for each profile $R'$ with $k=|X|$ voters.

    Now, consider two rankings $\succ_1$ and $\succ_2$ that top-rank the same candidate $z$. Let $R^1$ and $R^2$ denote two profiles on $k$ voters such that each candidate $x\in X$ is top-ranked by one voter in both $R^1$ and $R^2$. Moreover, we suppose that $R^1$ and $R^2$ only differ in the ranking of the voter who top-ranks $z$: in $R^1$, this voter reports $\succ_1$ and in $R^2$, she reports $\succ_2$. By the choice of $\lambda$, it holds that $f(\lambda R+R^1)\subseteq f(R)$ and $f(\lambda R+R^2)\subseteq f(R)$. Further, for all candidates $x_1,x_2\in X$, it holds that $s_{\mathit{PL}}(R,x_1)=s_{\mathit{PL}}(R,x_2)$, $s_{\mathit{PL}}(R^1,x_1)=s_{\mathit{PL}}(R^1,x_2)$, and $s_{\mathit{PL}}(R^2,x_1)=s_{\mathit{PL}}(R^2,x_2)$. Thus, the same also holds for $\lambda R+R^1$ and $\lambda R+R^2$. By \Cref{lem:equaltops}, this means that, for every candidate $w$, there are rankings $\rhd_1\in f(\lambda R+R^1)$ and $\rhd_2\in f(\lambda R+R^2)$ such that $\rhd_1$ and $\rhd_2$ bottom-rank $w$. On the other hand, because $f(\lambda R+R^1)\subseteq f(R)$ (resp., $f(\lambda R+R^2)\subseteq f(R)$), the only possible ranking that bottom-ranks $x$ in $f(\lambda R+R^1)$ (resp. $f(\lambda R+R^2)$) is $\rhd$. Similarly, the only ranking in $f(\lambda R+R^1)$ (resp. $f(\lambda R+R^2)$) that can bottom-rank $y$ is $\rhd'$. This implies that $\{\rhd,\rhd'\}\subseteq f(\lambda R+R^1)$ and $\{\rhd,\rhd'\}\subseteq f(\lambda R+R^2)$.

    Next, let $v^1=v(\lambda R+R^1)$ and $v^2=v(\lambda R+R^2)$. Using the connection between $f$, $\hat g$, $D_{\rhd}$, and $D_{\rhd'}$, it follows that $v^1,v^2\in D_{\rhd}\subseteq\bar D_{\rhd}$ and $v^1,v^2\in D_{\rhd'}\subseteq\bar D_{\rhd'}$. This implies that $v^1 u^{\rhd,\rhd'}=0$ and $v^2 u^{\rhd,\rhd'}=0$ and hence also $v^1 u^{\rhd,\rhd'}-v^2 u^{\rhd,\rhd'}=0$. Finally, we note that $\lambda R+R^1$ and $\lambda R+R^2$ only differ in the ranking of a single voter, who reports $\succ_1$ in $R^1$ and $\succ_2$ in $R^2$. Hence, $v^1 u^{\rhd,\rhd'}-v^2 u^{\rhd,\rhd'}=u^{\rhd,\rhd'}_{\succ_1}-u^{\rhd,\rhd'}_{\succ_2}$. Chaining our equalities shows that $u^{\rhd,\rhd'}_{\succ_1}-u^{\rhd,\rhd'}_{\succ_2}=0$, thus completing the proof of this lemma.
\end{proof}

Based on \Cref{lem:topsonly}, we will fully determine the vectors $u^{\rhd,\rhd'}$ for prefix-consistent rankings $\rhd$ and $\rhd'$. 

\begin{lemma}\label{lem:fullvectors}
    Assume that $f$ agrees with Instant Runoff for every profile $R$ with $C_R\subsetneq X$, and fix two prefix-consistent rankings $\rhd,\rhd'\in\mathcal{R}(X)$. Further, let $u\in\mathbb{R}^{k!}$ be the vector such that $u_\succ=-1$ if $t({\succ})=b(\rhd)$, $u_\succ=1$ if $t({\succ})=b(\rhd')$, and $u_\succ=0$ otherwise. It holds that $vu\geq 0$ for all $v\in \bar D_{\rhd}$ and $vu\leq 0$ for all $v\in \bar D_{\rhd'}$.
\end{lemma}
\begin{proof}
    Fix two prefix-consistent rankings $\rhd, \rhd'\in\mathcal{R}(X)$, and let $x$ and $y$ denote the bottom-ranked candidates of $\rhd$ and $\rhd'$ respectively. Further, let $u^{\rhd,\rhd'}\in\mathbb{R}^{k!}$ be a non-zero vector such that $vu^{\rhd,\rhd'}\geq 0$ for all $v\in \bar D_{\rhd}$ and $vu^{\rhd,\rhd'}\leq 0$ for all $v\in \bar D_{\rhd'}$. By \Cref{lem:topsonly}, it holds that $u^{\rhd,\rhd'}_\succ = u^{\rhd,\rhd'}_{\succ'}$ for all ${\succ},{\succ'}\in\mathcal{R}(X)$ with $t({\succ})=t({\succ'})$. We aim to show that \emph{(i)} $u^{\rhd,\rhd'}_\succ=-u^{\rhd,\rhd'}_{\succ'}<0$ for all ${\succ},{\succ'}\in\mathcal{R}(X)$ with $t({\succ})=b(\rhd)$ and $t({\succ'})=b(\rhd')$ and \emph{(ii)} $u^{\rhd,\rhd'}_\succ=0$ for all remaining ${\succ}\in\mathcal{R}(X)$. This implies our lemma, because we can scale $u^{\rhd,\rhd'}$ by some positive scalar to obtain $u$. 

    To ease notation, we will write $u^{\rhd,\rhd'}_z$ for the value that $u^{\rhd,\rhd'}$ assigns to every ranking $\succ$ with $t({\succ})=z$. Then, we proceed in three steps. We will first show that $u^{\rhd,\rhd'}_x=-u^{\rhd,\rhd'}_y$ and $\sum_{z\in X\setminus \{x,y\}} u^{\rhd,\rhd'}_z=0$. Secondly, we will prove that $u^{\rhd,\rhd'}_x<0$. In the last step, we will prove that $\sum_{z\in X\setminus \{x,y\}} u^{\rhd,\rhd'}_z=0$ implies that $u^{\rhd,\rhd'}_z=0$ for all $z\in X\setminus \{x,y\}$. For each of our claims, we will consider a specific profile $R$ and reason about $f(R)$.\medskip
    
    \textbf{Step 1:} As our first step, we will aim to show that $u^{\rhd,\rhd'}_x=-u^{\rhd,\rhd'}_y$ and $\sum_{z\in X\setminus \{x,y\}} u^{\rhd,\rhd'}_z=0$. To this end, we define a profile $R$, which consists of two subprofiles $R^1$ and $R^2$. Now, $R^1$ is the profile such that $R^1|_{X\setminus \{x\}}$ contains every ranking in $\mathcal{R}(X \setminus \{x\})$ once and every ranking in $R^1$ puts $x$ directly below $y$. Similarly, $R^2$ is the profile such that $R^2|_{X\setminus \{y\}}$ contains every ranking in $\mathcal{R}(X \setminus \{y\})$ once and every ranking in $R^2$ puts $y$ directly below $x$. Finally, $R$ is the concatenation of $R^1$ and $R^2$. We claim that $\rhd,\rhd'\in f(R)$. 

    Before proving this claim, we will explain why $\rhd,\rhd'\in f(R)$ implies that $u^{\rhd,\rhd'}_x=-u^{\rhd,\rhd'}_y$ and $\sum_{z\in X\setminus \{x,y\}} u^{\rhd,\rhd'}_z=0$. To this end, let $R^*$ denote the profile constructed in \Cref{lem:herewego} for $\rhd$ and $\rhd'$. In particular, this means that $\rhd,\rhd'\in f(R^*)$. Further, let $v=v(R)$ and $v^*=v(R^*)$. Because $\rhd,\rhd'\in f(R)$ and $\rhd,\rhd'\in f(R^*)$, it follows that $v,v^*\in \bar D_{\rhd}$ and $v,v^*\in \bar D_{\rhd'}$. This, in turn, means that $vu^{\rhd,\rhd'}=0$ and $v^*u^{\rhd,\rhd'}=0$. Next, we note that, in $R^*$, every alternative is top-ranked by the same number of voters. This means that there is $\lambda^*$ such that $v^*u^{\rhd,\rhd'}=\lambda^* \sum_{z\in X} u^{\rhd,\rhd'}_z$. On the other hand, in $R$, $x$ and $y$ are top-ranked by the same number of voters, but all other candidates are top-ranked by twice as many voters. This holds because no voter in $R^1$ top-ranks $x$ and no voter in $R^2$ top-ranks $y$. Hence, there is $\lambda$ such that $vu^{\rhd,\rhd'}=\lambda u^{\rhd,\rhd'}_x+\lambda u^{\rhd,\rhd'}_y+2\lambda\sum_{z\in X\setminus \{x,y\}} u^{\rhd,\rhd'}_z$. Finally, we note that 
    \begin{align*}
    0&=2\lambda\cdot v^*u^{\rhd,\rhd'}-\lambda^*\cdot vu^{\rhd,\rhd'}\\
    &=2\lambda\cdot\lambda^* \sum_{z\in X} u^{\rhd,\rhd'}_z\\
    &\qquad-\lambda\cdot\lambda^*\left( u^{\rhd,\rhd'}_x+ u^{\rhd,\rhd'}_y+2 \sum_{z\in X\setminus \{x,y\}} u^{\rhd,\rhd'}_z\right)\\
    &=\lambda\cdot\lambda^*\cdot u^{\rhd,\rhd'}_x+\lambda\cdot\lambda^*\cdot u^{\rhd,\rhd'}_y
    \end{align*}

    This implies that $u^{\rhd,\rhd'}_x=-u^{\rhd,\rhd'}_y$. Moreover, by substituting this into $v^*u^{\rhd,\rhd'}=0$, it then also follows that $\sum_{z\in X\setminus \{x,y\}} u^{\rhd,\rhd'}_z=0$.

    It remains to show that $\rhd,\rhd'\in f(R)$. Assume for contradiction that this is not the case and assume without loss of generality that $\rhd\not\in f(R)$. Further, let $\rhd^*$ denote the ranking derived from $\rhd$ by swapping the positions of $x$ and $y$. Since $R$ is symmetric with respect to $x$ and $y$, anonymity and neutrality show that $\rhd^*\in f(R)$ if and only if $\rhd\in f(R)$, so we get that $\rhd^*\not\in f(R)$. By Claim (2) of \Cref{lem:hatgtoD}, this means that $v(R)\not\in \bar D_{\rhd}$ and $v(R)\not\in \bar D_{\rhd^*}$. Using \Cref{lem:repD}, this means, in turn, that there are two rankings $\blacktriangleright$ and $\blacktriangleright^*$ such that $vu^{\rhd,\blacktriangleright}<0$ and $vu^{\rhd^*,\blacktriangleright^*}<0$. Further, by minority protection, it holds for all $\rhd\in f(R)$ that $\rhd$ bottom-ranks $x$ or $y$. Indeed, every alternative $z\in X\setminus \{x,y\}$ is top-ranked by more than $|N_R|/k$ voters and can thus not be bottom-ranked. Thus, as for $\rhd$ and $\rhd^*$, we get for each ranking $\rhd^+$ that does not bottom-rank $x$ or $y$ that there is another ranking $\blacktriangleright^+$ such that $vu^{\rhd^+,\blacktriangleright^+}<0$. 

    Lastly, we note that, by assumption, $f$ behaves on $R|_{X\setminus \{x\}}$ and $R|_{X\setminus \{y\}}$ like Instant Runoff. Hence, we aim to compute this SPF for these profiles. To this end, we observe that, in $R^1$ and $R^2$, each voter ranks $x$ and $y$ consecutively. Hence, by construction of these profiles, both $R^1|_{X\setminus \{x\}}$ and $R^2|_{X\setminus \{x\}}$ correspond to the profile where each ranking in $\mathcal{R}(X\setminus \{x\})$ is reported once. This means that Instant Runoff chooses every ranking for $R|_{X\setminus \{x\}}$, i.e., $f_{\mathtt{IR}}(R|_{X\setminus \{x\}})=\mathcal{R}(X\setminus \{x\})$. Analogously, it follows that $f_\mathtt{IR}(R|_{X\setminus \{y\}})=\mathcal{R}(X\setminus \{y\})$. This implies that $v(R|_{X\setminus\{x\}})\in\bar D_{\rhd_x}$ for all $\rhd_x\in\mathcal{R}(X\setminus\{x\})$ and $v(R|_{X\setminus\{y\}})\in\bar D_{\rhd_y}$ for all $\rhd_y\in\mathcal{R}(X\setminus\{y\})$. Hence, $v(R|_{X\setminus\{x\}})u^{\rhd_x,\rhd_x'}=0$ and $v(R|_{X\setminus \{y\}})u^{\rhd_y,\rhd_y'}=0$ for all corresponding rankings. 

    Finally, let $R'$ denote the profile constructed in \Cref{lem:herewego} for the rankings $\rhd$ and $\rhd^*$. 
    We note that $R'$ exists since $\rhd$ and $\rhd^*$ are prefix-consistent. 
    To see this, let $\ell$ be the position such that $r(\rhd,y)=\ell$ and  $r(\rhd^*,x)=\ell$. 
    For all $j<\ell$, it holds that $\prefix(\rhd,j)=\prefix(\rhd^*,j)$ because these two rankings only differ by permuting $x$ and $y$. 
    On the other hand, for all $j\in \{\ell,\dots, |X|-1\}$, we have that $\top(\rhd,j)\neq\top(\rhd^*,j)$ because $y\in \top(\rhd,j)$ but $y\not\in \top(\rhd^*,j)$. 
    Further, we have reasoned in the proof of \Cref{lem:herewego} that $f(R'|_{X\setminus \{x\}})=\{\prefix({\rhd},|X|-1)\}$ and $f(R'|_{X\setminus \{y\}})=\{\prefix({\rhd^*},|X|-1)\}$. 
    By Claim (1) of \Cref{lem:hatgtoD}, this means that $v(R'|_{X\setminus \{x\}})u^{\prefix({\rhd},|X|-1), \rhd_x}>0$ for all $\rhd_x\in\mathcal{R}(X\setminus \{x\})\setminus \{\prefix(\rhd,|X|-1)\}$ and $v(R'|_{X\setminus \{y\}})u^{\prefix({\rhd^*},|X|-1), \rhd_y}>0$ for all $\rhd_y\in\mathcal{R}(X\setminus \{y\})\setminus \{\prefix(\rhd^*,|X|-1)\}$.

    Finally, let $v=v(R)$, $v'=v(R')$, and $\epsilon>0$ such that $vu^{\rhd_1,\rhd_2}<0$ implies $(v+\epsilon v')u^{\rhd_1,\rhd_2}<0$ for all $\rhd_1,\rhd_2\in\mathcal{R}(X)$. 
    By our previous observation, this means that $v+\epsilon v'\not\in \bar{D}_{\rhd^+}$ for any $\rhd^+$ with $b(\rhd^+)\not\in \{x,y\}$, $v+\epsilon v'\not\in \bar{D}_{\rhd}$, and $v+\epsilon v'\not\in \bar{D}_{\rhd^*}$. 
    Further, we note that $(v+\epsilon v')^{X\rightarrow X\setminus \{x\}}\not\in \bar D_{\rhd_x}$ for any $\rhd_x\in\mathcal{R}(X\setminus \{x\})\setminus \{\prefix(\rhd,|X|-1)\}$. 
    To see this, we recall that $v^{X\rightarrow X\setminus \{x\}}u^{\rhd_x,\rhd_x'}=v(R|_{X\setminus \{x\}}) u^{\rhd_x,\rhd_x'}=0$ for all $\rhd_x,\rhd_x'\in \mathcal{R}(X\setminus\{x\})$ and $(v')^{X\rightarrow X\setminus \{x\}}u^{\prefix(\rhd,|X|-1), \rhd_x}=v(R'|_{X\setminus \{x\}})u^{\prefix(\rhd,|X|-1), \rhd_x}>0$ for all $\rhd_x\in\mathcal{R}(X\setminus \{x\})\setminus \{\prefix(\rhd,|X|-1)\}$. 
    By \Cref{lem:repDfancy}, this means that $v+\epsilon v'\not \in \bar D_{\rhd_1}$ for any ranking $\rhd_1\in\mathcal{R}(X)\setminus \{\rhd\}$ that bottom-ranks $x$. 
    Moreover, an analogous argument shows that, among the rankings that bottom rank $y$, $v+\epsilon v'$ can only be element of $\bar D_{\rhd^*}$. 
    However, we have that $v+\epsilon v'\not\in \bar D_{\rhd}$ and $v+\epsilon v'\not\in \bar D_{\rhd^*}$, so it follows that $v+\epsilon v'\not\in \bar D_{\rhd''}$ for any ranking $\rhd''\in\mathcal{R}(X)$. 
    This contradicts the basic observation that $\bigcup_{\blacktriangleright\in \mathcal{R}(X)} \bar D_{\blacktriangleright}=\mathbb{R}^{|X|!}$. 
    This is the desired contradiction, which proves that $\rhd\in f(R)$.\medskip

    \textbf{Step 2:} As the next step, we aim to show that $u^{\rhd,\rhd'}_x<0$. To this end, consider the profile $R^1$ where all rankings in $\mathcal{R}(X)$ except the inverse of $\rhd$ are reported once. As shown in \Cref{lem:IRnonimposition}, it holds that $f(R^1)=\{\rhd\}$. Using Claim (1) of \Cref{lem:hatgtoD}, this means that $v(R^1)u^{\rhd,\rhd'}>0$. Further, for the profile $\hat R$ where every input ranking is present once, it holds that $f(\hat R)=\mathcal{R}(X)$ due to anonymity and neutrality. This implies that $v(\hat R)\in \bar D_{\rhd}$ and $v(\hat R)\in \bar D_{\rhd'}$, so $v(\hat R)u^{\rhd,\rhd'}=0$. Finally, we note that $\hat R$ arises from $R^1$ by adding the voter who reports the inverse of $\rhd$. Since this voter top-ranks $x$, we get that $0<v(R^1)u^{\rhd,\rhd'}-v(\hat R)u^{\rhd,\rhd'}=-u^{\rhd,\rhd'}_x$. By multiplying both sides with $-1$, our claim follows.\medskip

    \textbf{Step 3:} Finally, we will show that $u^{\rhd,\rhd'}_z=0$ for all $z\in X\setminus \{x,y\}$. First, if $|X|=3$, this follows from Step 1 because $\sum_{z\in X\setminus \{x,y\}} u^{\rhd,\rhd'}_z=u^{\rhd,\rhd'}_z$ for the single candidate $z\in X\setminus \{x,y\}$. Hence, assume that $|X|\geq 4$ and recall that $k=|X|$. Further, we fix a candidate $c\in X\setminus \{x,y\}$. We will consider again a profile to prove this claim. To define this profile, we denote by $R^w$, $R^{wz}$, etc. the profiles where each ranking with prefix $w$, $wz$, etc. is reported once. Then, we define the profile $\hat R$ as follows: \begin{itemize}
        \item For the fixed candidate $c\in X\setminus \{x,y\}$, $\hat R$ contains $2(k+1)$ copies of $R^{c}$. This subprofile consists of $2(k+1)(k-1)!$ voters.
        \item For every candidate $z\in X\setminus \{x,y,c\}$, $\hat R$ contains $2k$ copies of $R^{z}$. In total, this subprofile consists of $(k-3)\cdot 2k(k-1)!$ voters. 
        \item $\hat R$ contains $2(k-1)$ copies $R^{xz}$ for $z\in X\setminus \{x,y,c\}$, $3(k-1)$ copies of $R^{xy}$, and $(k-1)(k-2)$ copies of $R^{xyc}$. In total, this subprofile consists of $(k-3)\cdot 2(k-1)(k-2)!+3(k-1)(k-2)!+(k-1)(k-2)(k-3)!=2(k-1)(k-1)!$ voters
        \item $\hat R$ contains $2(k-1)$ copies $R^{yz}$ for $z\in X\setminus \{x,y,c\}$, $3(k-1)$ copies of $R^{yx}$, and $(k-1)(k-2)$ copies of $R^{yxc}$. This subprofile again consists of $2(k-1)(k-1)!$ voters.
    \end{itemize}

    By definition, there is a total of $2k\cdot k!-2(k-1)!$ voters. Since every candidate $z\in X\setminus \{x,y\}$ is top-ranked by at least $2k!$ voters, minority protection implies that $x$ or $y$ must be bottom-ranked by every ranking in $f(\hat R)$. Just as in Step 1, we will show that $f(\hat R)$ must contain all such rankings. To this end, we will first consider the outcome for the set $X\setminus \{x\}$. Since $f$ agrees with Instant Runoff for this agenda, we will compute $f_\mathit{IR}$. For this, we note for every profile $R^{z}$, $R^{wz}$, etc. that after removing the common prefix, these profile breaks down into several copies of a completely symmetric profile. In particular, these profiles do not differentiate between the Plurality scores of the remaining candidates. Now, fix any subset $X'\subseteq X$ with $x\not\in X'$. We investigate the Plurality scores of the candidates $z\in X'$ in $\hat R|_{X'}$. For this, we use a case distinction with respect to whether $y\in X'$. 

    First, assume that $y\not\in X'$. In this case, every candidate $z\in X'$ with $z\neq c$ gets $4(k-1)!$ additional top-ranks from the voters corresponding to the subprofiles $R^{xz}$ and $R^{yz}$. Further, if $c\in X'$, it gets $2(k-1)!$ additional top-ranks from the voters corresponding to the profiles $R^{xyc}$ and $R^{yxc}$. The voters forming the profiles $R^{xy}$ and $R^{yx}$ can be ignored as they reduce to a profile containing each input ranking over the remaining candidates equally often. Similarly, for any $z\not\in X'$ with $z\not\in \{x,y\}$, the voters in $R^{z}|_{X'}$ top-rank each candidate equally often. Since $c$ is top-ranked by $2(k-1)!$ more votes than every candidate $z\in X\setminus \{x,y,c\}$ in $\hat R$, our analysis shows that every candidate $z\in X'$ has the same Plurality score in $\hat R|_{X'}$. 
    
    Secondly, assume that $y\in X'$. In this case, every candidate $z\in X'\setminus \{y,c\}$ gets $2(k-1)!$ additional top ranks from the voters corresponding to the subprofile $R^{xz}$. Further, $y$ gets $4(k-1)!$ additional top-ranks from the voters in $R^{xy}$ and $R^{xyc}$. For all candidates $z\not\in X'$ and $z\neq x$, the profile $R^z|_{X'}$ can be ignored as every candidate $z\in X'$ is top-ranked equally often. Hence, in $\hat R|_{X'}$, every candidate is top-ranked by the same number of voters. In summary, this means that $f_\mathtt{IR}(\hat R|_{X\setminus \{x\}})=\mathcal{R}(X\setminus\{x\})$ because, after deleting $x$, every candidate is always top-ranked by the same number of voters. Further, an analogous argument shows that $f_\mathtt{IR}(\hat R|_{X\setminus \{y\}})=\mathcal{R}(X\setminus\{y\})$.

    Based on this insight, we get again that $v(\hat R|_{X\setminus \{x\}})u^{\rhd_x,\rhd_x'}=0$ for all $\rhd_x,\rhd_x'\in\mathcal{R}(X\setminus \{x\})$ and $v(\hat R|_{X\setminus \{y\}})u^{\rhd_y,\rhd_y'}=0$ for all $\rhd_y,\rhd_y'\in\mathcal{R}(X\setminus \{y\})$. By using an analogous argument as in Step 1, we can now infer a contradiction if $f(\hat R)$ does not contain all rankings that bottom-rank $x$ or $y$. 

    As the last point, we will show that this implies that $u^{\rhd,\rhd'}_c=0$. To this end, we recall that $u^{\rhd,\rhd'}_x=-u^{\rhd,\rhd'}_y$ and $\sum_{z\in X\setminus \{x,y\}} u^{\rhd,\rhd'}_z=0$. Further, because $\rhd,\rhd'\in f(\hat R)$, we have that $v(\hat R)u^{\rhd,\rhd'}=0$. Hence, we conclude that 
    \begin{align*}
        0&=v(\hat R)u^{\rhd,\rhd'}\\
        &=2(k+1)(k-1)!\cdot u^{\rhd,\rhd'}_c +2k(k-1)!\!\!\!\sum_{z\in X\setminus \{x,y,c\}} \!\!u^{\rhd,\rhd'}_z \\
        &\quad+ 2(k-1)(k-1)!\cdot u^{\rhd,\rhd'}_x+2(k-1)(k-1)!\cdot u^{\rhd,\rhd'}_y\\
        &=2(k-1)! u^{\rhd,\rhd'}_c+2k(k-1)!\sum_{z\in X\setminus \{x,y\}} u^{\rhd,\rhd'}_z\\
        &=2(k-1)! u^{\rhd,\rhd'}_c.
    \end{align*}

    Since $c$ is chosen arbitrarily, this completes the proof of this lemma.
\end{proof}

We are now ready to show that $f$ is Instant Runoff.

\IR*
\begin{proof}
    Fix a profile $R$ over an agenda $X$. When $|X|=2$, $f$ is Instant Runoff by minority protection and \Cref{lem:equaltops}. We hence suppose that $|X|\geq 3$ and assume inductively that $f(R|_Y)=f_{\mathtt{IR}}(R|_Y)$ for every $Y\subsetneq X$. We will first show that $f(R|_X)\subseteq f_{\mathtt{IR}}(R|_X)$. By bottom IIA and our induction hypothesis, it suffices to prove that $f$ only bottom-ranks candidates that are top-ranked by the least voters. Thus, let $x$ denote a candidate with minimal Plurality score in $R$, and let $\rhd$ be a ranking that bottom-ranks a candidate $y$ that is top-ranked by strictly more voters than $x$. Let $\rhd'$ be the ranking derived from $\rhd$ by exchanging the positions of $x$ and $y$. We observe that $\rhd$ and $\rhd'$ are prefix-consistent. \Cref{lem:fullvectors} hence shows that $v(R)u^{\rhd,\rhd'}=-s_{\mathit{PL}}(R,y)+s_{\mathit{PL}}(R,x)<0$, so $v(R)\not\in \bar D_{\rhd}$. This suffices to prove that $\rhd\not\in f(R)$. By this argument, $f$ can only choose rankings that bottom-rank the candidate with the fewest first-place votes. By bottom IIA and our induction hypothesis, this implies that $f(R)\subseteq f_{\mathtt{IR}}(R)$. 

    Finally, suppose for contradiction that $f(R)\subsetneq f_{\mathtt{IR}}(R)$. Let $\rhd$ be a ranking in $f_{\mathtt{IR}}(R)\setminus f(R)$. Since Instant Runoff is non-imposing, there is a profile $R'$ such that $f_\mathtt{IR}(R')=\{\rhd\}$. By our previous set inclusion, this also means that $f(R')=\{\rhd\}$. Next, continuity requires that there is $\lambda\in\mathbb{N}$ such that $f(\lambda R+R')\subseteq f(R)$. However, by quasi-reinforcement, we know that $f_{\mathtt{IR}}(\lambda R+R')=\{\rhd\}$ for all $\lambda\in\mathbb{N}$. This contradicts that $f(R)\subseteq f_{\mathtt{IR}}(R)$ for all profiles $R$, so our assumption that $f(R)\subsetneq f_{\mathtt{IR}}(R)$ is wrong. Hence, $f(R)=f_{\mathtt{IR}}(R)$ and $f$ is indeed Instant Runoff. 
\end{proof}

\subsection{The Role of Anonymity in \Cref{thm:IR}}\label{app:anonymity}

As the last point, we will show that anonymity is not necessary for the proof of \Cref{thm:IR}. In more detail, we will prove that minority protection, bottom IIA, quasi-reinforcement, and continuity imply anonymity. To this end, we first note that the definition of continuity in the main body only works for anonymous SPFs, because it is otherwise unclear to which profile $\lambda R$ refers to. To address this issue, we present next a definition of continuity for non-anonymous SPFs.

\paragraph{Continuity.} An SPF $f$ is continuous if, for all profiles $R,R'\in\mathcal{R}^*$ with $N_R\cap N_{R'}=\emptyset$ and $C_R=C_{R'}$, there is $\lambda \in\mathbb{N}$ and another profile $R''\in\mathcal{R}^*$ such that 
\begin{enumerate}[label=(\arabic*), leftmargin = *]
    \item $C_{R''}=C_R$, $|N_{R''}|=\lambda |N_{R}|$, and $N_{R''}\cap N_{R'}=\emptyset$,
    \item there is a mapping $\phi$ from $N_{R''}$ to $N_R$ such that ${\succ_i''}={\succ_{\phi(i)}}$ for all $i\in N_{R''}$ and $|\{i\in N_{R''}\colon \phi(i)=j\}|=\lambda$ for each $j\in N_R$, 
    \item $f(R''+R')\subseteq f(R)$. 
\end{enumerate}
Less formally, this definition says that for every two profiles $R$ and $R'$, we can find a profile $R''$ that contains $\lambda$ copies of $R$ and is voter-disjoint with $R'$ such that $f(R''+R')$ is a subset of $f(R)$. When the SPF $f$ is anonymous, this condition is equivalent to the definition given in the main body.

As we will show, the conjunction of this non-anonymous definition of continuity, bottom IIA, quasi-reinforcement, and minority protection implies anonymity. The proof of this claim is inspired by Lemma 1 of \citet{Youn74a}. Moreover, Step 2 in our proof shows that an analogous result holds for all SPFs that satisfy quasi-reinforcement and return all rankings for the profile where every ranking is present. 

\begin{proposition}
    If an SPF $f$ satisfies minority protection, bottom IIA, quasi-reinforcement, and continuity, it is also anonymous.
\end{proposition}
\begin{proof}
    Fix an SPF $f$ that satisfies our conditions. We will prove our proposition in two steps. First, we show that $f(R)=\mathcal{R}(C_R)$ for all profiles $R$ where each input ranking in $\mathcal{R}(C_R)$ is reported once. Based on this insight, we show in the second step that $f$ is anonymous.\medskip

    \textbf{Step 1:} Fix an agenda $X$ with $k=|X|$ and let $R$ be a profile where every ranking in $\mathcal{R}(X)$ is reported once. We assume for contradiction that $f(R)\neq\mathcal{R}(X)$ and let $\rhd$ be a ranking in $\mathcal{R}(X)\setminus f(R)$. Further, let $\succ^*$ denote the reverse ranking of $\rhd$, and let $R'$ be a profile where every ranking in $\mathcal{R}(X)\setminus \{\succ^*\}$ is reported once. As reasoned in \Cref{lem:IRnonimposition}, it holds that $f(R')=\{\rhd\}$ by bottom IIA and minority protection. Finally, by continuity, there is $\lambda\in\mathbb{N}$ and a profile $R''$ that, intuitively, consists of $\lambda$ copies of $R$ such that $f(R''+R')\subseteq f(R)$. In particular, this means that $\rhd\not\in f(R''+R')$. However, for every agenda $Y\subseteq X$, it holds that each candidate but $b({\rhd}|_Y)=t({\succ^*}|_Y)$ is top-ranked by $\frac{(\lambda+1)\cdot k!}{|Y|}$ voters in $R''+R'$, whereas $b({\rhd}|_Y)$ is only top-ranked by $\frac{(\lambda+1)\cdot k!}{|Y|}-1$ voters. Since $\frac{(\lambda+1)\cdot k!}{|Y|}>\frac{(\lambda+1)\cdot k!-1}{|Y|}$, minority protection requires that every ranking in $f((R''+R')|_Y)$ bottom-ranks $b({\rhd}|_Y)$. Finally, by repeatedly applying this insight and pairing it with bottom IIA, it follows that $f(R''+R')=\{\rhd\}$, which contradicts our previous insight.\medskip

    \textbf{Step 2:} Fix two profiles $R$ and $R'$ over an agenda $X$, and a permutation $\pi:\mathbb{N}\rightarrow\mathbb{N}$ such that $R'=\pi(R)$. We will show that $f(R)=f(R')$. To this end, let $R''$ denote a profile that is voter-disjoint from both $R$ and $R'$ such that each ranking in $\mathcal{R}(X)$ is reported by the same number of voters in $R+R''$. Since $R'$ is merely a permutation of $R$, this means also that every ranking in $\mathcal{R}(X)$ is reported by the same number of voters in $R'+R''$. By Step 1 and quasi-reinforcement, it follows that $f(R+R'')=f(R'+R'')=\mathcal{R}(X)$. Now, if $R$ and $R'$ are voter disjoint, quasi-reinforcement shows that $f(R)=f(R+R'+R'')$ and $f(R')=f(R+R'+R'')$ because $f(R)\subseteq f(R'+R'')$ and $f(R')\subseteq f(R+R'')$. On the other hand, if $R$ and $R'$ are not voter disjoint, we can consider a fourth profile $\hat R$ that is voter-disjoint from $R$, $R'$, and $R''$ and a permutation of $R$. We can always find such a profile because we have infinitely many potential voters, whereas profiles are only defined for a finite number of voters. By repeating our previous argument for $\hat R$, we find that $f(R)=f(\hat R)$ and $f(\hat R)=f(R')$, so $f(R)=f(R')$ as desired. This proves that $f$ is indeed anonymous. 
\end{proof}

\end{document}